\documentclass[11pt,a4paper,final]{article}
\usepackage{jheppub}
\usepackage{lineno}

\usepackage[latin1]{inputenc}
\usepackage{bbm,bm}
\usepackage{graphicx}

\usepackage{tabularx}
\usepackage{amssymb}
\usepackage{amsmath}
\usepackage{amsbsy}
\usepackage{comment}
\usepackage{mathrsfs}
\usepackage{dsfont}
\usepackage{nicefrac}
\usepackage{wrapfig}
\usepackage{amsfonts}
\usepackage{url} 
\usepackage[nolist]{acronym}
\usepackage{lineno}
\usepackage{nicefrac}
\usepackage{subfigure}
\usepackage{epsf,color,colordvi,pifont}
\usepackage{showkeys}
\usepackage{esint}
\usepackage[normalem]{ulem}

\DeclareFontFamily{OT1}{pzc}{}
\DeclareFontShape{OT1}{pzc}{m}{it}{<-> s * [1.10] pzcmi7t}{}
\DeclareMathAlphabet{\mathpzc}{OT1}{pzc}{m}{it}
\def\dbar{{\mathchar'26\mkern-12mu \textrm{d}}}

\DeclareMathOperator{\arccot}{arccot}

\DeclareMathOperator*{\SumInt}{%
\mathchoice%
  {\ooalign{$\displaystyle\sum$\cr\hidewidth$\displaystyle\int$\hidewidth\cr}}
  {\ooalign{\raisebox{.14\height}{\scalebox{.7}{$\textstyle\sum$}}\cr\hidewidth$\textstyle\int$\hidewidth\cr}}
  {\ooalign{\raisebox{.2\height}{\scalebox{.6}{$\scriptstyle\sum$}}\cr$\scriptstyle\int$\cr}}
  {\ooalign{\raisebox{.2\height}{\scalebox{.6}{$\scriptstyle\sum$}}\cr$\scriptstyle\int$\cr}}
}

\usepackage{tikz}
\usepackage{hyperref}

\usepackage[numbers,sort&compress]{natbib} 
\usepackage{url}

\subheader{Prepared for submission to JHEP}

\title{Nonlocal quantum field theory approach to a blackbody-radiation  crossover in a magnetized pair-photon plasma}

\author[a]{S.  Villalba-Ch\'avez,}
\affiliation[a]{Institut f\"{u}r Theoretische Physik, Heinrich-Heine-Universit\"{a}t D\"{u}sseldorf,\\ Universit\"{a}tsstr.\,1, 40225 D\"{u}sseldorf, Germany}
\emailAdd{villalba@uni-duesseldorf.de}

\author[a]{L. Folkerts,}

\author[b]{R. Alkofer,}
\affiliation[b]{Institute of Physics, University of Graz, NAWI Graz,  Universit\"atsplatz 5, 8010, Graz, Austria}

\author[a]{R. Egger,}

\author[a]{and C. M\"{u}ller}

\abstract{In magnetic fields exceeding the characteristic scale of quantum electrodynamics, cyclotron resonances  substantially alter the properties of thermal radiation.  A nonlocal effective field theory framework is developed {for stable radiation modes in an intrinsically anisotropic magnetized medium}, consistent with the fundamental principles of stability, causality, unitarity, and local commutativity. {Together with photon transparency  and  monotonicity of the dispersion relation, we find that the latter flattens at large transverse  momenta  near but below the first pair-production threshold.} The corresponding partition function of the magnetized photon system  is  established, providing a basis for investigating thermal radiation phenomena under equilibrium conditions at low temperatures.   As a main phenomenological result, we show that  the resulting modified Planck radiation law   exhibits a resonance at the first pair production threshold which  competes with the Wien peak, producing a crossover in the low-energy-$\gamma$ region of the photons'  thermal spectrum. Above the crossover temperature,  thermal quanta pile up  forming  a macroscopic slow-light state of low dimensional motion  that resembles a many-body photon condensate. This unconventional radiation phase may exist in  the strongly magnetized pair-photon fireball of a magnetar flare,  significantly contributing to its heat capacity and leaving imprints on the  cooling evolution of the bursts. }

\arxivnumber{}
\begin{document}
\maketitle
\flushbottom

\section{Introduction}

The absence of a conventional photon Bose-Einstein condensate (BEC) is closely linked to the fundamental properties of the electromagnetic field. In the absence of a Brout-Englert-Higgs effect gauge and Lorentz invariance require photons to be massless, with a dispersion relation $\omega=c\vert \pmb{q}\vert$, whose minimum at $\pmb{q}=\pmb{0}$ corresponds to a spatially uniform, infinite-wavelength zero-mode rather than a typical propagating photon. As a result, it  does not provide a conventional, normalizable,  propagating photon ground state that can acquire a macroscopic occupation in the thermodynamic limit. Furthermore, the photon number is not conserved: during thermalization, photons can be readily created or annihilated through interactions with matter, preventing  the phase transition prior to the condensation when the system is cooled. However, condensing  photons into alternative states is theoretically plausible if quantum vacuum properties, such as Lorentz invariance, are modified, {e.g.}, by the presence of an external magnetic field $\pmb{B}$.   Under  these circumstances, quantum vacuum fluctuations of charged fields  are polarized, rendering  the vacuum akin to a dielectric material.  Modifications of this type---accounted for by the polarization tensor $\Pi_{\alpha\beta}$ \cite{Batalin,Wu,Baier,Urrutia,Hattori1,Hattori2,Felix}---are expected to be tiny unless the field strength is comparable to the Schwinger scale\footnote{Hereafter, the electron mass and  charge are denoted by $m$ and $e<0$, respectively. Throughout the manuscript,  the vacuum speed of light  $c$,   Planck's constant $\hbar$,  Boltzmann's constant $k_{\mathrm{B}}$  and the electric permittivity of the vacuum $\epsilon_0$ are set to unity [$c=\hbar=k_{\mathrm{B}} =\epsilon_0=1$]. The {convention for the}  metric tensor is  $\mathrm{diag}(\mathpzc{g}_{\alpha\beta})=(+++-)$.} $B_{\mathrm{cr}}=m^2/\vert e\vert=4.4\times 10^{13}\; \rm G$,  and the photon energy approaches any of the {polarization tensor's} singularities \cite{ShabadLett,Shabad,Baier}  {located}  at the creation thresholds of  electron-positron pairs, with each lepton occupying an independent Landau level.  This phenomenon---the cyclotron resonance in vacuum---is a longstanding prediction linked to the effectively nonlocal behavior of  strong-field   quantum electrodynamics (QED) by which  the photon dispersion laws  significantly deviate from the standard light cone shape  \cite{ShabadLett,Shabad,Witte,ShabadJETP}.  Physically, such a {change} is  a result of the photon's coexistence with a quasi-formed pair,  resembling  the behavior  in semiconductors when the radiation frequency approaches a crystal's absorption threshold and the formation of  an exciton-polariton becomes  {possible}.

A notable consequence of the cyclotron resonance is the strong vacuum birefringence it induces near the {first} threshold for  pair creation.  This birefringence  occurs because only one of the two polarization modes that comprise an electromagnetic wave is affected by the singularity. The associated  {modification}  of the photon dispersion relations is expected to have non-trivial consequences: photon splitting \cite{AdlerPRL1,Adler:1971wn,Baring,Baring:2000cr,Usov:2002df,Harding,Chistyakov:2012ms} and photon capture effects \cite{ShabadNature,ShabadAstroSpaSci,Herold,Bathia,Selym2}  as well as novel quantum states of light allowing for novel phase transitions. In the following we will investigate whether conditions for photon condensation can be met. To this end we will derive the respective changes  in the Planck radiation law.  Aside from  their  immediate  applicability  to pulsar phenomenology---where surface magnetic fields   \mbox{$B\sim 10^{12}-10^{15}\;\rm G$ }  are inferred \cite{Manchester,Kouveliotou,Alaa,Gnedin,Ibrahim,McGill,Kaspi}---these unconventional radiation properties may also play an essential role in peripheral heavy-ion collisions where  magnetic fields 
$B\gtrsim10^{15}\;\rm  G$ can be generated \cite{Kharzeev,Skokov,Zhong,Brandenburg}, and thermal photons emitted from the resulting  {``quark-gluon plasma''} are expected to dominate direct photon production, despite the persistent tension between theoretical predictions and experimental observations, commonly referred to as the \emph{direct photon puzzle}.  Moreover, they become significant in light of the plausible realization of even stronger magnetic fields, $B\sim 10^{24}\; \rm G$, during the electroweak phase transition \cite{Vashaspati,Enqvist,Baym,Grasso:2000wj,Vachaspati:2020blt}. These potential enrollments motivate a thorough and systematic examination of cyclotron resonances in  vacuum and their imprint on blackbody radiation.

Although the finite-temperature field-theory formalism, originally developed by Matsubara \cite{matsubara} and Fradkin \cite{ESfradkin,Fradkin} and subsequently extended by numerous authors \cite{Abrikosov,Martin,Bernard, Kislinger}, provides a natural framework for such investigations, the intricate analytical structure of the polarization tensor,  arising from the magnetized electron-positron plasma, makes studies based on this approach particularly challenging \cite{HugoPT,Hugo,Hugo1}. To circumvent this difficulty and provide a transparent description of the main phenomenological features of blackbody radiation in strong magnetic fields, we employ an effective thermal field theory   characterized by equilibrium conditions,  focusing  primarily on the contribution of stable photon states within the transparency region.  We further impose the hierarchy $T < m \ll \sqrt{\vert eB\vert}$, with which the dispersion relations of these modes are shown to reproduce established behavior: for $T \lesssim m$, they remain largely unaffected by plasma effects near the lowest electron-positron pair-production threshold \cite{Hugo1,Chistyakov:2012ms,Hattori11}. This renders the  zero-temperature vacuum polarization tensor a valuable  object  on which  the effective theory  relies. Its square-root singularity  induces a strong modification to the   {thermal} photon spectrum and thus  dominates the macroscopic features, while infrared thermal effects, due to the Debye mass and plasmon excitations {at temperature $T>m$}, remain negligible for the relevant thermodynamical observables.  This approach then captures the essential physics of photon  thermodynamics in strong magnetic fields without the technical overhead of the full thermal  field theory.   

Keeping locality in quantum field theory is of utmost importance to maintain fundamental principles  such as unitarity and causality. In view of the above-described advantages, we have nevertheless chosen  to proceed within an effective, nonlocal approach.  Therefore, by giving up locality, a central task is  to formulate a consistent path-integral quantization that preserves stability, causality, unitarity, and local commutativity. {This approach is developed here. We consider the  Hermitian limit for the polarization tensor while retaining its full  momentum dependence and employ a pole-controlled representation that preserves the nonperturbative  dispersion relations of the stable photon modes, with the pole residues absorbed into field redefinitions. This framework  thereby extends} a previous study based on the nonlinear but \emph{local}  QED effective Lagrangian \cite{ShabadLangrangian}.  Correspondingly, the nonlocal terms have to be consistent with formal invariance properties which then in turn allows  to define the fundamental parameters of the framework, and furthermore to derive quantities such as dressed wave functions, propagators, and vertices suitable to describe scattering processes within the above sketched environments. The incorporation of the aforementioned principles then constrains the structural form of the dielectric and magnetic permeability  tensors, leading to certain nonperturbative relations among the eigenvalues of the polarization tensor.   Moreover, attention has been paid to a non-covariant formulation relying on an anisotropic Coulomb gauge condition, since the resulting equations apply to dispersive yet non-absorptive uniaxial scenarios beyond those described by magnetized QED. This analysis is conducted using the Faddeev-Popov method \cite{Faddeev:1967fc},  which we also use to construct the anisotropic partition function in the Landau gauge for comparison.This then further clarifies how  the anisotropic nature of the problem renders the physical degrees of freedom dependent on  the direction of propagation. It is this anisotropy which underlies the physical effect we are going to describe in the following.

Although the treatments are substantially different in each gauge, they  both  produce the same results, confirming the gauge-invariant character of the partition function, which is  subsequently employed to derive the Helmholtz free energy and the equations of state for thermal radiation in a strongly magnetized plasma. This study is performed  at the one-loop level and within the lowest Landau-level (LLL) approximation. The procedure, however, requires a nonlocal-renormalization program that elucidates the particle content of the theory and facilitates the sum over the Matsubara frequencies. Once implemented, we  show that Planck's radiation law is modified by a magnetic-field-dependent density of states (DOS), which leads to a pronounced deviation from the standard blackbody spectrum near the first pair-production threshold, where a resonant enhancement reflects the accumulation of low-velocity photon modes.  Competition between this resonance and the Wien peak produces a crossover in the low-$\gamma$ region of the thermal {photon} spectrum, with the photon ensemble acquiring features characteristic of a many-body condensate at the temperature for which the former dominates. Insights into this previously unexplored thermodynamic property are obtained from the phase diagrams, and additional features, including the stability of the photon condensate against conventional dissipative channels, are discussed. We also investigate whether this slow-light state could  be realized in magnetar flares and examine its phenomenological implications.

The manuscript is organized as follows. In Sec.~\ref{generalities}, we introduce the nonlocal effective theory and {discuss the implications of imposing a classical causal propagation on the stable photon poles in Sec.~\ref{generalities1}.  In Sec.~\ref{HOTandCP} we argue that the Hamiltonian formulation of the theory does not generate Markovian time evolution, owing to memory effects that encode the system's dependence on its entire time history.}  Imposing the anisotropic Coulomb gauge in Sec.~\ref{GCGAPM}  allows us to identify the physical degrees of freedom, showing that the corresponding Hilbert space is spanned by canonical variables subject to transversality conditions defined with respect to  different directions. The corresponding Coulomb propagator and additional technical details are discussed in Sec.~\ref{projectorsandleftrightbases}. Next, in Sec.~\ref{TemperatureFieldTheory}, we elaborate on the thermal effective theory by first deriving the partition function in  Sec.~\ref{canonicalPFCGtt} which is used later on in Sec.~\ref{MatsubaraSumMDWrenormalization} to establish the  free energy and the anisotropic equations of states. There, two equivalent  paths for carrying out the  sum over the Matsubara modes are presented one of them requiring a momentum-dependent wave-function renormalization consistent with the underlying nonlocal nature of the framework under consideration. The results established in this section are later used in Sec.~\ref{MBBSEc} to compute thermodynamic observables numerically. Prior to this, Sec.~\ref{quantico} shows how the path-integral formulation leads naturally to the quantization of the system.  In Sec.~\ref{quanticoA}, we construct the density-matrix operator of the nonlocal framework and investigate its stability while in Sec.~\ref{quanticoB}, we use unitarity to derive constraints on the optical tensors.  {Then,  in Sec.~\ref{quanticoC}, we show that the residual invariance of the vacuum generally prevents microcausality from holding for all spacelike vectors. Requiring this fundamental principle therefore imposes additional functional constraints on the optical tensors. In Sec.~\ref{quanticoD}, we show that the controlled pole expansion employed to derive the system's free energy is equivalent to a local-in-time description in which dispersive effects are encoded in spatial nonlocalities. Afterwards, in Sec.~\ref{quanticoNONP}, we demonstrate  that the positivity of the derivative of the inverse propagator with respect to transverse momentum, together with causality and unitarity  constraints, ensures that the photon dispersion relation is a monotonically increasing function of the momentum. This condition is compatible with a flattening of the dispersion relation at large transverse momentum, whereby the energy of stable photons in the transparency domain may asymptotically approach the pair-production threshold. This behavior  is shown to persist at one-loop order in Sec~\ref{quanticoONELOOP} inducing a singularity in the thermal spectrum. In Sec.~\ref{quanticoCOHERENCE}, we develop a regularization scheme for the singularity and derive the corresponding asymptotic expressions for the modified Planck radiation law. The results are then used in Sec.~\ref{QCSPAR}  to demonstrate the emergence of a QED crossover at temperatures $T\sim 0.1\,m$ and very strong magnetic field $B\gg B_{\rm cr}$, with the high-temperature phase exhibiting a quasi-condensation of slow thermal photons.  We also discuss there a possible astrophysical application.}  Finally, conclusions and further discussions are presented in Sec.~\ref{conclusions}, while technical details are relegated to the Appendices.

\section{Nonlocal QED extension in a constant magnetic field \label{generalities}}

\subsection{Covariant photon propagator: stable poles and causality constraints \label{generalities1}}

The  generating functional of one-particle irreducible vertices \cite{Weinberg} provides evidence that quantum vacuum fluctuations are   {genuinely} nonlocal, even in those bilinear contributions that are supposed to describe ``free'' excitations. {In an effective nonlocal quantum field theory  correspondingly} additional terms consistent with Lorentz  and gauge symmetries are admitted. The nonlocal Maxwell theory driven by the vacuum polarization tensor $\Pi^{\mu\nu}(x,\tilde{x})$ \cite{Fradkin,Holger}  provides such a scenario, so that---in line with the discussion presented in the introduction---{the effective action} 
 \begin{equation}
\begin{split}
 \Gamma&=-\frac{1}{4}\int d^4x\, f_{\alpha\beta}f^{\alpha\beta}+\frac{1}{2}\int d^4x \int d^4\tilde{x}\,a^{\alpha}(x)\Pi_{\alpha\beta}(x,\tilde{x})a^\beta(\tilde{x})+\ldots.
\end{split}\label{initial}
\end{equation}{may} serve as the starting point of our investigation. Here $f_{\alpha\beta} = \partial_\alpha a_\beta-\partial_\beta a_\alpha$ {is the field strength tensor} with $e^i=f^{0i}$ and  $b^i=\frac{1}{2}\epsilon^{ijk}f^{jk}$  referring to  the corresponding  electric and  magnetic {quantum}  fields.  In the action above,  $\Pi_{\alpha\beta}(x,\tilde{x})$ is the vacuum polarization tensor. Higher order terms in $a$ that can be safely ignored. Gauge and vacuum invariances can be used to determine the tensorial structure of the polarization tensor. {First we note that}  the {background}  of a constant  homogeneous magnetic field $\pmb{B}$ {which is treated classically and}  characterized by the tensor $\mathscr{F}_{\alpha\beta}=\partial_\alpha \mathscr{A}_\beta-\partial_\beta \mathscr{A}_\alpha$  with $\mathscr{F}_{0i}=0$ and  {the invariant quantity}  $\mathfrak{F}=\frac{1}{2}B^2$, {breaks the Poincar\'e invariance $\rm ISO(3, 1)$ down to $\rm ISO(2) \times ISO(1, 1)$.}

The  polarization tensor's  covariant structure in  momentum  space 
\begin{eqnarray}\label{diapod}
\Pi_{\alpha\beta}(q,p) &=& 
\int d^4x d^4\tilde{x}\,\Pi_{\alpha\beta}(x,\tilde{x})\exp(-iqx+ip\tilde{x})
=(2\pi)^4\delta^4(p-q)\Pi_{\alpha\beta}(q)
\end{eqnarray}
 reads \cite{Batalin}:
\begin{equation}\label{diagonaldecomposition}
\begin{split}
\Pi_{\alpha\beta}(q)=\sum_{\lambda=1}^3\varkappa_\lambda\frac{\flat_{\alpha,\lambda} \flat_{\beta,\lambda}}{\flat_\lambda^2}.
\end{split} 
\end{equation}
Here $\varkappa_\lambda$  with $\lambda=1,2,3$ are the renormalized  $\Pi_{\alpha\beta}$-eigenvalues, which  are complex functions of the two invariants $q\tilde{\mathscr{F}}^2q/2\mathfrak{F}=q_\parallel^2-q_0^2=\mathpzc{z}_1$ and  $q\mathscr{F}^2q/2\mathfrak{F}=-q_\perp^2$ of the vacuum symmetry group $\rm ISO(2) \times ISO(1, 1)$. Here $q_\perp$ ($q_\parallel$) is the  momentum perpendicular (parallel) to $\pmb{B}$, whereas $\tilde{\mathscr{F}}^{\alpha\beta}=\frac{1}{2}\epsilon^{\alpha\beta\mu\nu}\mathscr{F}_{\mu\nu}$ is the dual tensor of $\mathscr{F}_{\alpha\beta}$.  The contribution associated with a fourth eigenvalue of $\Pi_{\alpha\beta}$ is absent from Eq.~\eqref{diagonaldecomposition} because the Ward identity $q^\alpha\Pi_{\alpha\beta}=0$ implies $\varkappa_4=0$. The associated  eigenvectors   
\begin{equation}\label{covariantbasis}
\flat_{\mu,1}=q^2\mathscr{F}_\mu^{\;\,\lambda}\mathscr{F}_{\lambda}^{\,\;\nu}q_\nu-(q\mathscr{F}^2q) q_\mu,\quad  \flat_{\mu,2}=\tilde{\mathscr{F}}_\mu^{\,\;\nu}q_\nu,\quad\mathrm{and}\quad \flat_{\mu,3}=\mathscr{F}_\mu^{\,\;\nu}q_\nu
\end{equation}  are transverse to $q_\mu$ and  mutually orthogonal  [$\flat_{\lambda}\flat_{\lambda^\prime}=\delta_{\lambda\lambda^\prime}\flat_\lambda^2$]. As a whole, they satisfy the completeness relation  
\begin{equation}\label{comprelacovariant}
\mathpzc{g}_{\mu\nu}-\frac{q_\mu q_\nu}{q^2}=\sum_{\lambda=1}^3 \frac{\flat_{\mu,\lambda}\flat_{\nu,\lambda}}{\flat_\lambda^2}. 
\end{equation}In this context,  the photon propagator derived from inverting the kernel of Eq.~\eqref{initial}  shares---up to an inessential longitudinal term---the tensorial structure of  $\Pi_{\alpha\beta}$:
\begin{equation}\label{diagonalpropagator1}
\begin{split}
&\mathrm{D}_{\alpha\beta}=\sum_{\lambda=1}^3 \mathrm{D}_\lambda(q)  \frac{\flat_{\alpha,\lambda}\flat_{\beta,\lambda}}{\flat_\lambda^2}\qquad \mathrm{with}\qquad\mathrm{D}_\lambda(q)=\frac{1}{q^2-\varkappa_\lambda}.
\end{split}
\end{equation} The propagator poles are determined by the dispersion equation $q^2=\varkappa_\lambda$.  Since the polarization eigenvalues $\varkappa_\lambda$  are generally complex, the propagator need not be Hermitian, reflecting the dispersive and dissipative properties of the vacuum, in analogy with anisotropic dielectric media \cite{Shabad}.  Consequently, the poles in the complex $q_0$-plane need not lie on the real axis.  

In the following, we restrict our attention to dispersion phenomena in the transparency region $q_0^2-q_\parallel^2<4m^2$, where  $\Pi_{\alpha\beta}$ is  real and the creation of electron-positron pairs is kinematically forbidden.  {In this region, real poles corresponding to stable photon modes may exist, provided suitable regularity conditions are satisfied. In particular, since  $\varkappa_\lambda$ depends on the Casimir  invariants $\mathpzc{z}_1=q_\parallel^2-q_0^2$ and $q_\perp^2$ of the residual symmetry group $\rm SO(2)\times SO(1,1)$,  the implicit function theorem guarantees local solvability for $q_0$ at a root of the dispersion equation, provided $1-\partial\varkappa_\lambda/\partial \mathpzc{z}_1\neq0$.  The resulting dispersion relation can then be written as}
\begin{equation}\label{DrelationMagvac}
\omega_{\lambda}^2=q_\parallel^2+f_{\lambda}(q_\perp^2).
\end{equation}Gauge invariance requires  $f_{\lambda}(0)=0$, while causality  imposes the bound $\vert \pmb{\mathpzc{v}}_\lambda\vert\leq 1$ for  the group velocity $\pmb{\mathpzc{v}}_\lambda=\pmb{\nabla}_{\pmb{q}}\omega_\lambda$ of the wave packet.  For the   dispersion relation above, this yields the constraint   $q_\perp^2\left[d f_\lambda(q_\perp^2)/dq_\perp^2\right]^2 \leq f_\lambda(q_\perp^2)$  \cite{ShabadLangrangian}. {Differentiating the dispersion equation   $q^2=\varkappa_\lambda$  implicitly and using $f_\lambda(q_\perp^2)=q_\perp^2-\varkappa_\lambda(\mathpzc{z}_1,q_\perp^2)$, on the dispersion surface  [$\mathpzc{z}_1=-f_\lambda(q_\perp^2)$], we obtain the equivalent constraint 
 \begin{equation}\label{kappacausalityconstarint}
 \left(\frac{1-\partial\varkappa_\lambda/\partial q_\perp^2}{1-\partial\varkappa_\lambda/\partial \mathpzc{z}_1}\right)^2\leq 1-\frac{\varkappa_\lambda}{q_\perp^2},
 \end{equation} where both the derivatives and the eigenvalue are evaluated on $\mathpzc{z}_1=-f_\lambda(q_\perp^2)$. Observe that the above  $f_\lambda-$based constraint}  implies a necessary---but not sufficient---condition for excitations to be causal:
\begin{equation}\label{causalimplication}
 0\leq f_\lambda(q_\perp^2)  \leq q_\perp^2\quad \Longleftrightarrow \quad {0\leq\varkappa_\lambda\vert_{\mathpzc{z}_1=-f_\lambda}\leq q_\perp^2.}
\end{equation}Indeed, Eq.~\eqref{causalimplication} ensures that the dispersion curves remain within the standard  light cone;  together with the transparency domain $f_\lambda(q_\perp^2)<4m^2$, it defines the region in the $q_\perp^2-(\omega^2-q_\parallel^2)$ plane where Eq.~\eqref{DrelationMagvac}  is fulfilled. 

\subsection{Hamiltonian formulation, optical tensors, and non-Markovian features \label{HOTandCP}}

Our approach to the problem under consideration parallels the theoretical treatment of anisotropic dispersive media. To this end,  the Fourier integral representation  of the small-amplitude waves $a_\mu(x)=\int \dbar^4 q\, a_\mu(q)\exp(iqx)$ with $\dbar^{\mathsf{D}} q\equiv \mathrm{d}^{\mathsf{D}} q/(2\pi)^{\mathsf{D}}$ will be inserted into Eq.~\eqref{initial}. As a result,  the  effective action acquires the form  $\Gamma = \int \dbar^4 q\, \mathpzc{L}$ with Lagrangian density 
\begin{equation}
\begin{split}
 \mathpzc{L}(q) = -\frac{1}{4}\Big(1-\frac{\varkappa_1}{q^2}\Big)f^{\mu\nu}f_{\mu\nu}^*+\frac{1}{8}\frac{\varkappa_1-\varkappa_2}{q\tilde{\mathscr{F}}^2q}\Big\vert f^{\mu\nu}\tilde{\mathscr{F}}_{\mu\nu}\Big\vert^2 +\frac{1}{8}\frac{\varkappa_1-\varkappa_3}{q\mathscr{F}^2q}\Big\vert f^{\mu\nu}\mathscr{F}_{\mu\nu}\Big\vert^2.
 \end{split}
\end{equation}In obtaining this expression, both the diagonal decomposition Eq.~\eqref{diagonaldecomposition}  and the completeness relation were used.  At this point, we express $f_{\alpha\beta}(q)=\int d^4x f_{\alpha\beta}(x)\exp(-iqx)$ and rearrange  $\Gamma$  so that 
\begin{equation}\label{actions12}
\begin{split}
\Gamma&= \int d^4x\Big\{-\frac{1}{4}f_{\alpha\beta}f^{\alpha\beta} + \frac{1}{4}f_{\alpha\beta}(x)\int d^4\bar x\, \Pi^{\alpha\beta\lambda\sigma}(x,\bar x)f_{\lambda\sigma}(\bar x)\Big\},
\end{split}
\end{equation}where the involved four-rank tensor
\begin{equation*}
\begin{split}
&\Pi^{\alpha\beta\lambda\sigma}(x,\tilde{x})=\frac{1}{2} \int \dbar^4 q\, \Big[\frac{\varkappa_1}{q^2}(\mathpzc{g}^{\alpha\lambda}\mathpzc{g}^{\beta\sigma}-\mathpzc{g}^{\beta\lambda}\mathpzc{g}^{\alpha\sigma})\\
&\qquad\qquad\qquad+ \frac{\varkappa_1-\varkappa_2}{q\tilde{ \mathscr{F}}^2q}\tilde{\mathscr{F}}^{\alpha\beta}\tilde{\mathscr{F}}^{\lambda\sigma} +\frac{\varkappa_1-\varkappa_3}{q \mathscr{F}^2q} \mathscr{F}^{\alpha\beta} \mathscr{F}^{\lambda\sigma}\Big] e^{-iq(x-\bar x)}
\end{split}
\end{equation*} is antisymmetric in $(\alpha, \beta)$ and $(\lambda, \sigma)$.   The action above is a functional of the electric and magnetic field of the small-amplitude waves. This feature enables us to introduce:
\begin{equation}
\begin{split}
\pi^\mu(x) &= \frac{\delta \Gamma}{\delta \partial_0 a_\mu(x)} = \int d^4\bar{x}\frac{\delta f_{\alpha\beta}(\bar{x})}{\delta(\partial_0 a_\mu(x))}\frac{\delta \Gamma}{\delta f_{\alpha\beta}(\bar{x})}\\
&=-f^{0\mu} + \int d^4\bar{x}\, \Pi^{0\mu\lambda\sigma}(x,\bar{x})f_{\lambda\sigma}(\bar{x}).
\end{split}
\end{equation}  Its  temporal component vanishes ($\pi^0=0$), whereas {the spatial components} $\pi_i(x)$  {being} the  canonical momentum  of $a_{i}(x)$ are  determined by the electric  displacement vector $d_i=\int d^4\tilde{x}\,\varepsilon_{ij}(x,\tilde{x})e_j(\tilde{x})$, i.e. $\pmb{\pi}(x)=-\pmb{d}(x)$  with  $\varepsilon_{ij}(x,\tilde{x})=\int \dbar^4 q\,\varepsilon_{ij}(q)\exp[-iq(x-\tilde{x})]$ denoting the dielectric tensor, the Fourier transform of which is
\begin{equation}\label{dielectrictensor}
\begin{split}
&\varepsilon_{ij}(q)=\left(1-\frac{\varkappa_1}{q^2}\right)\delta_{ij}+\frac{\varkappa_1-\varkappa_2}{q\tilde{\mathscr{F}}^2q}B_iB_j.
\end{split}
\end{equation}

Next, we  determine  the systems's  Hamiltonian  via  a Legendre transform $H (t)= \int d^3x\, ( \pmb{\pi}\cdot\partial_0\pmb{a}-\mathpzc{L})$ with
\begin{equation}
\begin{split}
& \mathpzc{L} =\frac{1}{2} \int d^4\bar{x} \Big[\pmb{e}(x)\cdot\pmb{\varepsilon}(x,\bar{x})\cdot\pmb{e}(\bar{x})-\pmb{b} (x)\cdot\pmb{\mu}^{-1}(x,\bar{x})\cdot\pmb{b}(\bar{x})\Big].
 \end{split}
 \label{LagrangianFullFreq}
\end{equation}  and  $\mu_{ij}^{-1}(x,\tilde{x})=\int \dbar^4 q\,\mu_{ij}^{-1}(q)\exp[-iq(x-\tilde{x})]$ denoting  the magnetic permeability tensor with 
\begin{equation}\label{susceptibilitytensor}
\begin{split}
&\mu_{ij}^{-1}(q)=\left(1-\frac{\varkappa_1}{q^2}\right)\delta_{ij}-\frac{\varkappa_1-\varkappa_3}{q\mathscr{F}^2q}B_iB_j.
\end{split}
\end{equation} With all this information available,  the canonical Hamiltonian of nonlocal electrodynamics resembles the one in dispersive and absorptive media \cite{Landau}: $H(t)=\int d^3x\,[\mathscr{H}(t)-a_0\pmb{\nabla}\cdot\pmb{\pi}]$ with 
\begin{equation}\label{Hamiltonian}
\begin{split}
\mathscr{H}(t)&=\int d^4\tilde{x}\left[\frac{1}{2}\pi_i(x)\varepsilon_{ij}^{-1}(x,\tilde{x})\pi_j(\tilde{x})+\frac{1}{2}b_i(x)\mu_{ij}^{-1}(x,\tilde{x})b_j(\tilde{x})\right].
\end{split}
\end{equation}Here  the inverse of the optical tensor $\varepsilon_{ij}^{-1}(x,x')$ is understood so that  
\[
\int d^4y \;\:\varepsilon_{ik}^{-1}(x,y)\varepsilon_{kj}(y,x') =\delta^4(x-x')\delta_{ij}.
\]

The nonlocal nature of the problem entails a significant departure from the conventional canonical  formalism of local theories, wherein the Hamiltonian induces temporal evolution and a classical state at time $t$  is entirely determined by canonical variables defined at that instant,  see, e.g., \cite{Villalba-Chavez:2008skv} and references therein. This  no longer holds in the case under consideration, because the Hamiltonian is---in general---a functional of the entire history of the system, and the memory effect entangles  canonical variables at different instants of time. The outlined feature  indicates that the canonical phase space is not closed under instantaneous variables and that the temporal evolution of a classical configuration is not described by the  local-in-time Hamiltonian $H(t)$.  Instead, the system's dynamics is  governed by a variational principle defined over all trajectories, encoded in the functional  $\mathcal{A}=\int d^4x\, \pmb{\pi}\cdot \partial_0\pmb{a}-\mathcal{H}[a,\pi]$ with $\mathcal{H}[a,\pi]=\int dt\; H(t)$, whose  extremalization $\delta\mathcal{A}=0$ yields the equations of motion:
\begin{equation}
\begin{split}
&\frac{da_{i}}{dt}=\frac{\delta \mathcal{H}}{\delta \pi_i(x)}=\int d^4\tilde{x}\;\varepsilon_{ij}^{-1}(x,\tilde{x})\hat{\pi}_{j}(\tilde{x})+\partial_i a_0(x),\\
&\frac{d\pi_{i}}{dt}=-\frac{\delta \mathcal{H}}{\delta a_i(x)}=\int d^4 \tilde{x}\,\mathsf{M}_{ij}(x,\tilde{x}) a_{j}(\tilde{x}),
\end{split}
\end{equation}where $\mathsf{M}_{ij}(x,\tilde{x})\equiv \epsilon_{ilk}\partial_l^{x}\mu_{kn}^{-1}(x,\tilde{x})\epsilon_{nmj}\partial_m^{\tilde{x}}$. Notice that the first line is nothing but  the electric field  $\pmb{e}=-\partial \pmb{a}/\partial t+\pmb{\nabla}a_0$, whereas the second reduces to the Amp\`ere's law $\partial\pmb{\pi}/\partial t=\pmb{\nabla}\times \pmb{h}$ with $h_i(x)=\int d^4\tilde{x}\,\mu_{ij}^{-1}(x,\tilde{x})b_j(\tilde{x})$.  Thus, the  time dependence of the Hamiltonian reflects its mismatch with the actual generator of time translations---$H(t)$ is not the generator of the full history-dependent dynamics---and  implies a lack of local energy conservation. Indeed, 
\begin{equation}\label{nonlocalviolationEC}
\begin{split}
\frac{dH}{dt}&=\frac{1}{2}\int d^3x\int d^4\tilde{x}\Big[\pi_j(x)\frac{\partial}{\partial t}\varepsilon_{ij}^{-1}(x-\tilde{x})\pi_i(\tilde{x})\\
&+b_i(x)\frac{\partial}{\partial t}\mu_{ij}^{-1}(x-\tilde{x})b_j(\tilde{x})-\pmb{\nabla}\cdot(\pmb{e}\times \pmb{h})\Big]\neq0,
\end{split}
\end{equation}where Amp\`ere's law and  Faraday's equation  $\pmb{\nabla}\times\pmb{e}=-\partial \pmb{b}/\partial t$  have been used.   This expression shows that energy conservation over finite time intervals requires that the electric and magnetic fields vanish at the temporal boundaries $t_i$ and $t_f$. Such an assumption is justified provided that $\Delta t=t_f-t_i$ exceeds  the longest  correlation time of quantum vacuum fluctuations, i.e., $\Delta t \gg  \mathrm{max}\{m^{-1},(eB)^{-1/2}\}$; otherwise, residual fluctuation-induced fields persist, spoiling the conservation argument. This apparent violation of energy conservation is, in fact, an indication that  treating on the aforementioned time and length scales the gauge sector by an effective nonlocal   Lagrangian describes it as an open subsystem onto which the quantum vacuum acts like a reservoir. Phrased otherwise, in the here presented effective field theory treatment of  strong-field QED it becomes evident that apparent violation of energy conservation happens because, on the one hand, the gauge sub-sector vacuum couples to the fermionic one and vice versa, and, on the other hand, short (observation) times imply large energy quantum fluctuations because of Heisenberg's uncertainty relation.

Last but not least, this effective field theory treatment unveils that the time evolution is non-Markovian, the system's state at a given time depends in general on its entire previous history.

\subsection{Anisotropic Coulomb gauge in a nonlocal QED framework \label{GCGAPM}}

In a next step we choose an anisotropic Coulomb gauge suitable to identify the physical degrees of freedom. 
The vanishing momentum of the temporal field component  ($\pi_0=0$) indicates that  $a_0$ does not represent a physical variable. Indeed, it occurs within the Hamiltonian as a Lagrange multiplier that imposes Gauss's law.   One is therefore tempted to use the  gauge freedom to entirely remove this and all other non-physical sectors from the list of canonical variables, focusing just on the theory's physical degrees of freedom.  This can be done systematically by first choosing  the gauge function $\chi(t,\pmb{x})=-\int^t d\tilde{t}\,a_0(\tilde{t},\pmb{x})$ so that $^\chi a_0=a_0+\partial_0\chi=0$. Under such a circumstance  the  Lagrangian density  $\mathpzc{L}$ remains invariant under a residual gauge transformation $^\xi\pmb{a}=\,  ^\chi\pmb{a}+\pmb{\nabla}\xi(\pmb{x})$ that preserves the temporal gauge.  However, we are permitted to use the previous relation to eliminate redundancy by imposing a supplementary ``gauge-fixing condition''  compatible with Gauss's law $\pmb{\nabla}\cdot\pmb{\pi}=0$, which leads to $\partial_i \int d^4\tilde{x}\,\varepsilon_{ij}(x,\tilde{x})\partial_{\tilde{t}}\,  ^\xi a_j(\tilde{t},\tilde{\pmb{x}})=0$. In this relation the integration over $\tilde{t}$ is conducted by parts, assuming no contribution from its integration limits. Moreover,  taking advantage of the relation  $\partial_{\tilde{t}}\varepsilon_{ij}(x,\tilde{x})=-\partial_{t}\varepsilon_{ij}(x,\tilde{x})$, we can rewrite  the condition above in the following form $
\partial_t \partial_i\int d^4\tilde{x}\,\varepsilon_{ij}(x,\tilde{x})\,  ^\xi a_j(\tilde{t},\tilde{\pmb{x}})=0$. This one, however, prevents us from uniquely determining the gauge function $\xi(\pmb{x})$. To avoid the described problem, a generalization of the Coulomb gauge is considered hereafter:
\begin{equation}\label{generalizedCoulombGauge}
\partial_i \int d^4\tilde{x}\,\varepsilon_{ij}(x,\tilde{x})\,  ^\xi a_j(\tilde{t},\tilde{\pmb{x}})=0.
\end{equation}Equation~\eqref{generalizedCoulombGauge} is the nonlocal extension of  the  gauge condition used  in Ref.~\cite{Villalba-Chavez:2012pmx}. It is attainable provided $\xi(\pmb{x})=\int d^4x^\prime \int d^4x^{\prime\prime}\,\mathpzc{G}(x,x^\prime)\partial_i^{x^\prime}\varepsilon_{ij}(x^\prime,x^{\prime\prime})\, ^\chi a_j(x^{\prime\prime})$, where $\mathpzc{G}(x,x^\prime)$ is the Green's function of  the problem
\begin{equation}\label{coulombgaugeconditionConfSpace}
\int d^4\tilde{x}\,[\partial_i^x\partial_j^{\tilde{x}} \varepsilon_{ij}(x,\tilde{x})]\mathpzc{G}(\tilde{x},x^\prime)=\delta^4(x-x^\prime).
\end{equation} 

Since the number of gauge fixing constraints remains unchanged with respect to the isotropic scenario ($B=0$), the number of physical degrees of freedom remains two. However, the presence of $\pmb{B}$ induces vacuum anisotropy, which in turn causes the physical polarizations to depend upon  the wave's direction of propagation. Thus, out  of the three characteristic modes in the covariant formulation discussed in the previous section, only two correspond to physical degrees of freedom. To determine which configurations are physically admissible, we examine whether they satisfy the Fourier-transformed anisotropic Coulomb gauge    [see Eq.~\eqref{generalizedCoulombGauge}]
\begin{equation}\label{generalCoulombGaugeImplication}
\varepsilon_\perp(q)\pmb{q}_\perp \cdot\pmb{a}_\perp(q)=-\varepsilon_\parallel(q) q_\parallel a_\parallel(q)
\end{equation} under conditions compatible with the additional requirement $a_0(q)=0$. Here, $\parallel$ and $\perp$  are understood with respect to the optical axis $\pmb{n}_\parallel=\pmb{B}/B$, whereas 
\begin{equation}\label{dielectrictensor1}
\varepsilon_{\perp}(q)=1-\frac{\varkappa_1}{q^2},\quad
\varepsilon_{\parallel}(q)=1-\frac{\varkappa_1}{q^2}+\frac{\varkappa_1-\varkappa_2}{q_\parallel^2-q_0^2},
\end{equation}are the eigenvalues of  $\varepsilon_{ij}(q)$.  Likewise, the $\mu_{ij}^{-1}(q)$-eigenvalues  read
\begin{equation}\label{dielectrictensor2}
\mu^{-1}_\perp(q)=\varepsilon_{\perp}(q),\quad\mu_{\parallel}^{-1}(q)=1-\frac{\varkappa_1}{q^2}+\frac{\varkappa_1-\varkappa_3}{q_\perp^2}.
\end{equation}

 When $q_\perp\neq 0$,  the analysis simplifies by exploiting the fact that the boost associated with the subgroup $\rm SO(1,1)$  defines a special reference frame along $\pmb{B}$ in which $q_\parallel=0$ while keeping $a_\parallel$ arbitrary.  In this frame, modes $2$ and $3$ have vanishing temporal components $\flat_{2,3}^0\vert_{q_\parallel=0}=0$, while mode 1 does not $\flat_{1}^0\vert_{q_\parallel=0}\propto q_\perp$.  Moreover, $\hat{\pmb{\flat}}_1\vert_{q_\parallel=0}\sim \pmb{n}_\perp$, $\hat{\pmb{\flat}}_2\vert_{q_\parallel=0}\sim \pmb{n}_\parallel$,  $\hat{\pmb{\flat}}_3=\pmb{n}_\perp\times \pmb{n}_\parallel$ with   $\hat{\pmb{\flat}}_i\equiv \pmb{\flat}_i/\sqrt{\flat_i^2}$  and  $\pmb{n}_\perp=\pmb{q}_\perp/q_\perp$. Hence,   as long as  $\varepsilon_\perp(q)\neq0$,  Eq.~\eqref{generalCoulombGaugeImplication}  with $q_\parallel=0$ requires that $\pmb{q}_\perp\cdot\pmb{a}_\perp=0$ with  $\pmb{a}_\perp(q)=a_1(q) \hat{\pmb{\flat}}_1\vert_{q_\parallel=0}+a_3(q)\hat{\pmb{\flat}}_3$.  The preceding condition is automatically satisfied by mode-3 ($\pmb{q}_\perp\cdot\hat{\pmb{\flat}}_3=0$); in contrast, mode-1 fails to meet this requirement  ($\pmb{q}_\perp\cdot\hat{\pmb{\flat}}_1\vert_{q_\parallel=0}\neq0$). Consistency therefore demands that $a_1=0$. We remark that, by gauging away this mode, the on-shell condition $q^2=\varkappa_1$  is avoided, thereby ensuring that the crucial requirement $\varepsilon_\perp\neq 0$ remains satisfied.  As a result, only the second ($\pmb{q}_\perp\cdot\hat{\pmb{\flat}}_2\vert_{q_\parallel=0}=0$) and third modes are physical waves when $q_\perp\neq0$.  In this configuration, the photon states are distinguished by their respective mass-shell conditions $q^2 = \varkappa_2$ and $q^2 = \varkappa_3$ with 
\begin{equation}\label{diffkappar}
\varkappa_2(q_0^2,q_\perp^2)\neq \varkappa_3(q_0^2,q_\perp^2),
\end{equation}  rendering the photon system birefringent. Notably, the  tensor structures of $\Pi_{\alpha\beta}$ and $\rm D_{\alpha\beta}$ in Eqs.~\eqref{diagonaldecomposition} and \eqref{diagonalpropagator1}  are linearly independent. As a result, the eigenvalue $\varkappa_1(q_0^2,q_\perp^2)$ is generally distinct from those associated with the physical quanta.    

The case $q_\perp=0$ is also of  interest because the anisotropic Coulomb gauge [see Eq.~\eqref{generalCoulombGaugeImplication}] forces the condition $a_\parallel=0$, provided that $\varepsilon_\parallel\neq0$. In this case $\flat_{1,3}^0\vert_{q_\perp=0}=0$ but $\flat_2^0\vert_{q_\perp=0}\sim q_\parallel$, whereas $\hat{\pmb{\flat}}_2\vert_{q_\perp=0}\sim \pmb{n}_\parallel$, $\hat{\pmb{\flat}}_1\vert_{q_\perp=0}= \pmb{n}_\perp$---chosen with $\pmb{n}_\perp\cdot\pmb{n}_\parallel=0$---and $\hat{\pmb{\flat}}_3=\pmb{n}_\perp\times \pmb{n}_\parallel$. Consequently,  $\pmb{a}_\perp(q)=a_1(q) \hat{\pmb{\flat}}_1\vert_{q_\perp=0}+a_3(q)\hat{\pmb{\flat}}_3$  encloses  the two physical degrees of freedom which are transverse to the direction of propagation $\pmb{n}_\parallel$ ($q_\parallel\neq0$) and between each other $\hat{\pmb{\flat}}_1\cdot\hat{\pmb{\flat}}_3\vert_{q_\perp=0}=0$.  As a result of the propagation geometry, these  polarization modes  turn out to be  indistinguishable and  form a degenerate doublet of  $\rm SO(2)$  with 
\begin{equation}\label{degeneracycase}
\varkappa_1(\mathpzc{z}_1,0)=\varkappa_3(\mathpzc{z}_1,0).
\end{equation} and $\mathpzc{z}_1\equiv q_\parallel^2-q_0^2$.  As for the requirement $\varepsilon_\parallel(\mathpzc{z}_1,0)=1-\varkappa_2(\mathpzc{z}_1,0)/\mathpzc{z}_1\neq0$, it is clearly satisfied because the dispersion equation $\mathpzc{z}_1=\varkappa_2(\mathpzc{z}_1,0)$ is prevented from being fulfilled once $a_\parallel$ is gauged away.  

\subsection{Projectors, biorthogonality and Coulomb propagator \label{projectorsandleftrightbases}}

In a generic reference frame with all $\pmb{q}$ components nonvanishing [$\flat_{1,2}^0\neq0$, $\flat_3^0=0$] , a manifestly noncovariant formalism that is compatible with the anisotropic Coulomb gauge  is beneficial. As  a first step toward a consistent implementation, one must recognize that, unlike in the pure vacuum case, the transversality condition for $\pmb{\pi}(x)$ differs from that associated with $\pmb{a}(x)$. In the Fourier space,  the one linked to the former is relative to the momentum $q_i$, whereas the one associated with the latter is pertinent to  $q_i\varepsilon_{ij}(q)$.  In this context, splitting each canonical variable---represented indistinctly by $\pmb{o}(x)$---into transverse $\pmb{o}_{\mathrm{tr}}$ and longitudinal $\pmb{o}_{\mathrm{long}}$ parts  ($\pmb{o}=\pmb{o}_{\mathrm{tr}}+\pmb{o}_{\mathrm{long}}$) can be carried out with the help of the transverse   and longitudinal  projectors:
\begin{equation}
\begin{split}
&\mathbb{T}_{ij}(x,\tilde{x})=\delta_{ij}\delta^4(x-\tilde{x})-\mathbb{L}_{ij}(x,\tilde{x})\\
&\mathbb{L}_{ij}(x,\tilde{x})=-\int d^4x^\prime\varepsilon_{kj}(x,x^\prime)\partial_i^{x^\prime}\partial_k^{x^\prime}\mathpzc{G}(x^\prime,\tilde{x}).
\end{split}
\end{equation} These  are idempotent: $
\int d^4\tilde{x}\,\mathbb{T}_{i\ell}(x,\tilde{x})\mathbb{T}_{\ell j}(\tilde{x},x^\prime)=\mathbb{T}_{ij}(x,x^\prime)$, $\int d^4\tilde{x}\,\mathbb{L}_{i\ell}(x,\tilde{x})\mathbb{L}_{\ell j}(\tilde{x},x^\prime)=\mathbb{L}_{ij}(x,x^\prime)$, and orthogonal $\int d^4\tilde{x}\,\mathbb{T}_{i\ell}(x,\tilde{x})\mathbb{L}_{\ell j}(\tilde{x},x^\prime)=0$.  Contrary to the standard Coulomb gauge, these objects are not symmetric, and depending on the canonical variable, one  will need to contract with the appropriate index. For instance, 
\begin{equation}\label{projectors}
\begin{split}
a_{\mathrm{tr},i}(x)=\int d^4\tilde{x}\,\mathbb{T}_{ij}(x,\tilde{x})a_j(\tilde{x}),\qquad \pi_{\mathrm{tr},i}(x)=\int d^4\tilde{x}\,\mathbb{T}_{ji}(x,\tilde{x})\pi_j(\tilde{x}).
\end{split}
\end{equation} Likewise, one finds  $a_{\mathrm{long},i}(x)=\int d^4\tilde{x}\,\mathbb{L}_{ij}(x,\tilde{x})a_j(\tilde{x})$, but $\pi_{\mathrm{long},i}(x)=\int d^4\tilde{x}\,\mathbb{L}_{ji}(x,\tilde{x})\pi_j(\tilde{x})$ 
{(note the transposition)}. On the gauge-fixing hypersurface, the longitudinal component of the field vanishes, so that the effective action $\Gamma=\int d^4x\;\mathpzc{L}$ [see Eq.~\eqref{LagrangianFullFreq}] acquires the following simple form
\begin{equation}
\begin{split}\label{columbgaugeaction}
&\Gamma=\int_{x,\tilde{x}} \;\Big\{\frac{1}{2}\partial_0 a_{\mathrm{tr},i}(x)\varepsilon_{ij}(x,\tilde{x})\partial_{\tilde{0}} a_{\mathrm{tr},j}(x)-\frac{1}{2}[\pmb{\nabla}\times\pmb{a}_{\mathrm{tr}}(x)]_i\mu_{ij}^{-1}(x,\tilde{x})[\pmb{\nabla}\times\pmb{a}_{\mathrm{tr}}(\tilde{x})]_j\Big\}
\end{split}
\end{equation} with the shorthand notation $\int_{x,\tilde{x}}\equiv \int d^4x\int d^4\tilde{x}$.

The distinction between the left and right contractions of the projectors results in representing the physical Hilbert space  $\mathfrak{H}_{\mathrm{phy}}$ as $\mathcal{T}_{\pmb{q}}$ in the $\pmb{\pi}_{\mathrm{tr}}$-sector and $\mathcal{T}_{\pmb{\varepsilon q}}$ in the $\pmb{a}_{\mathrm{tr}}$-sector with
\begin{equation}
\begin{split}
&\mathcal{T}_{\pmb{q}}=\{\pmb{v}\;\vert\;\pmb{q}\cdot\pmb{v}=0\}\;\,\mathrm{and}\;\;\mathcal{T}_{\pmb{\varepsilon q}}=\{\pmb{u}\;\vert\; \pmb{q}\cdot\pmb{\varepsilon}\cdot\pmb{u}=0\},
\end{split}
\end{equation} 
being two different geometrical but isomorphic realizations of the same two dimensional space of transverse physical modes.  Consequently, it is convenient to introduce two orthonormal and complete bases  
$\{\pmb{\mathpzc{s}}_1^{\mathrm{L}},\pmb{\mathpzc{s}}_2^{\mathrm{L}},\pmb{\mathpzc{s}}_3^{\mathrm{L}}\}\in \mathbb{R}^3$ and $  \{\pmb{\mathpzc{s}}_1^{\mathrm{R}},\pmb{\mathpzc{s}}_2^{\mathrm{R}},\pmb{\mathpzc{s}}_3^{\mathrm{R}}\}\in \mathbb{R}^3$ with 
\begin{equation}
\pmb{\mathpzc{s}}_{1}^{\mathrm{L}}=\frac{\pmb{q} \sqrt{\pmb{q}\cdot\pmb{\varepsilon}^2\cdot\pmb{q}}}{\pmb{q}\cdot\pmb{\varepsilon}\cdot\pmb{q}}\quad \mathrm{and}\quad \pmb{\mathpzc{s}}_{1}^{\mathrm{R}}=\frac{\pmb{\varepsilon}\cdot\pmb{q}}{\sqrt{\pmb{q}\cdot\pmb{\varepsilon}^2\cdot\pmb{q}}}\end{equation} denoting the respective longitudinal vectors.  The third basis element in each case is taken to be the third eigenmode of the covariant basis, i.e.  $\pmb{\mathpzc{s}}_3^{\mathrm{L}}=\pmb{\mathpzc{s}}_3^{\mathrm{R}}=\hat{\pmb{\flat}}_3$, which is transverse to  both $\pmb{q}$ and $\pmb{\varepsilon}\cdot\pmb{q}$, separately.   It lies  on the plane perpendicular to $\pmb{q}$ and $\pmb{B}$ and is odd under parity $\pmb{\mathpzc{s}}_3(-\pmb{q})=-\pmb{\mathpzc{s}}_3(\pmb{q})$.  Conversely, the remaining transverse pieces are built from the previous ones
\begin{equation}\label{secondnoncovariantmode}
\begin{split}
&\pmb{\mathpzc{s}}_{2}^{\mathrm{L}}= \pmb{\mathpzc{s}}_1^{\mathrm{L}}\times \pmb{\mathpzc{s}}_3^{\mathrm{L}}= \frac{\sqrt{\pmb{q}\cdot\pmb{\varepsilon}^2\cdot\pmb{q}}}{\pmb{q}\cdot\pmb{\varepsilon}\cdot\pmb{q}}\big(q_\parallel \pmb{n}_\perp-q_\perp\pmb{n}_\parallel\big),\\
&\pmb{\mathpzc{s}}_{2}^{\mathrm{R}}= \pmb{\mathpzc{s}}_1^{\mathrm{R}}\times \pmb{\mathpzc{s}}_3^{\mathrm{R}}=\frac{q_\parallel\varepsilon_\parallel\pmb{n}_{\perp}-q_\perp\varepsilon_\perp\pmb{n}_{\parallel}}{\sqrt{\pmb{q}\cdot\pmb{\varepsilon}^2\cdot\pmb{q}}}.
\end{split}
\end{equation} These are axial  vectors [$\pmb{\mathpzc{s}}_2^{\mathrm{L,R}}(-\pmb{q})=\pmb{\mathpzc{s}}_2^{\mathrm{L,R}}(\pmb{q})$] lying in the $(\pmb{q},\pmb{B})$-plane.  The elements of the two bases satisfy their respective orthogonality $\pmb{\mathpzc{s}}_{\lambda}^{\mathrm{A}}\cdot\pmb{\mathpzc{s}}_{\bar{\lambda}}^{\mathrm{A}}=\delta_{\lambda\bar{\lambda}}(\pmb{\mathpzc{s}}^{\mathrm{A}}_\lambda)^2$  and completeness $\sum_\lambda\mathpzc{s}_{i,\lambda}^{\mathrm{A}}\mathpzc{s}_{j,\lambda}^{\mathrm{A}}/\pmb{\mathpzc{s}}_{\lambda}^{\mathrm{A}\,2}=\delta_{ij}$ relations with $\mathrm{A}=\mathrm{R,L}$.     
These bases are particularly useful because the normalization of  the L-basis has been chosen such that the two-dimensional transverse  basis
$\{\pmb{\mathpzc{s}}_2^{\mathrm{L}},\pmb{\mathpzc{s}}_3^{\mathrm{L}}\}\in \mathcal{T}_{\pmb{q}}$ is biorthogonal to the corresponding two-dimensional transverse R-basis $\{\pmb{\mathpzc{s}}_2^{\mathrm{R}},\pmb{\mathpzc{s}}_3^{\mathrm{R}}\}\in \mathcal{T}_{\pmb{\varepsilon q}}$, i.e. $\pmb{\mathpzc{s}}_\lambda^\mathrm{L}\cdot \pmb{\mathpzc{s}}^\mathrm{R}_{\bar{\lambda}}=\delta_{\lambda\bar{\lambda}}$ with $\lambda,\bar{\lambda}=2,3$.   The connection between these two bases is established through the dielectric tensor:
\begin{equation}\label{connectionbasies}
\varepsilon_{ij}(q)\mathpzc{s}_{j,\lambda}^{\mathrm{R}}(q)=\varepsilon_{\mathrm{eff}}(q)\mathpzc{s}_{i,\lambda}^{\mathrm{L}}(q)\delta_{\lambda2}+\varepsilon_{\perp}(q)\mathpzc{s}_{i,\lambda}^{\mathrm{L}}(q)\delta_{\lambda3}.
\end{equation} In this formula,  the effective dielectric function reads
\begin{equation}\label{effectivedielectriconstant}
\varepsilon_{\mathrm{eff}}(q)=\varepsilon_\perp(q)\varepsilon_\parallel(q)\frac{\pmb{q}\cdot\pmb{\varepsilon}\cdot\pmb{q}}{\pmb{q}\cdot\pmb{\varepsilon}^2 \cdot\pmb{q}}=\left\{\begin{array}{cc}\varepsilon_\parallel&\mathrm{if}\;\, q_\parallel=0,\\\\
\varepsilon_\perp&\mathrm{if}\;\, q_\perp=0.
\end{array}\right.
\end{equation}Notably, the Fourier transform of the transverse projector is resolved by these bases
\begin{equation}\label{unityresolutionbobasies}
\begin{split}
\mathbb{T}_{ij}(q)=\delta_{ij}-\frac{q_i q_l\varepsilon_{lj}}{\pmb{q}\cdot\pmb{\varepsilon}\cdot\pmb{q}}=\mathpzc{s}_{i,2}^{\mathrm{R}}\mathpzc{s}_{j,2}^{\mathrm{L}}+\mathpzc{s}_{i,3}^{\mathrm{R}}\mathpzc{s}_{j,3}^{\mathrm{L}}.
\end{split}
\end{equation}In the isotropic limit [$B=0$], where  $\varepsilon_{ij}(q)=\varepsilon(q) \delta_{ij}$ and $\mu_{ij}(q)=\mu(q) \delta_{ij}$---equivalently $\varkappa_1=\varkappa_2=\varkappa_3=q^2\pi(q)^2$  with the condition $\pi(0)=0$  \cite{Weinberg}---the two spaces coalesce $\mathfrak{H}_{\mathrm{phy}}=\mathcal{T}_{\pmb{q}}=\mathcal{T}_{\pmb{\varepsilon q}}$, and no distinction is required.

In contrast to the covariant basis $\{\flat_i\}$, the second mode in the $\{\pmb{\mathpzc{s}}^{\mathrm{R,L}}\}\in \mathbb{R}^3$ basis interpolates between the covariant modes $1$ and $2$, whereas mode $3$ is unaffected.  {This feature is analogous to the case of  a charge-symmetric plasma, in which the medium induces mixing between $\flat_1$ and $\flat_2$, while mode 3 retains the third polarization eigenvector of the magnetized vacuum, although its eigenvalue is also modified by the medium  \cite{Hugo}.} {The impact of the interpolation in the present scenario is  primarily encoded in the bilinear kernel of the generalized transverse subspace $\mathbb{K}_{ij}^{\mathrm{tr}}(x,\tilde{x})=\int_{x^\prime,x^{\prime\prime}}\mathbb{T}_{il}^{\mathrm{T}}(x,x^\prime)\mathbb{D}_{lk}^{-1}(x^\prime,x^{\prime\prime})\mathbb{T}_{kj}(x^{\prime\prime},\tilde{x})$, which is built from the  unconstrained kernel of Eq.~\eqref{columbgaugeaction}: 
\[
\mathbb{D}_{ij}^{-1}(x,\tilde{x})=-\frac{\partial^2}{\partial x_0^2}\varepsilon_{ij}(x,\tilde{x})-\epsilon_{ilk}\frac{\partial^2}{\partial x_{l}\partial x_m}\mu_{kn}^{-1}(x,\tilde{x})\epsilon_{nmj}.
\]  The forthcoming analysis is better understood in the Fourier space. In this context,  the kernel acting on the transverse subspace can be written in a diagonal form
\begin{equation}\label{trasnversekernel}
\mathbb{K}_{ij}^{\mathrm{tr}}(q)=q_0^2\Big[\mathbb{T}^{\mathrm{T}}(q)\varepsilon(q)\mathbb{T}(q)\Big]_{ij}-\Big[\mathbb{T}^{\mathrm{T}}(q)\mathsf{m}^2(q)\mathbb{T}(q)\Big]_{ij}=\sum_{\lambda=2,3}\varepsilon_\lambda(q_0^2-w_\lambda^2)\mathpzc{s}_{i,\lambda}^{\mathrm{L}}\mathpzc{s}_{j,\lambda}^{\mathrm{L}},
\end{equation}where $\mathsf{m}^2_{ij}(q)\equiv\mu_{kn}^{-1}(q)\epsilon_{kli}\epsilon_{nmj}q_lq_m$ is determined by the susceptibility tensor given in  Eq.~\eqref{susceptibilitytensor}. In addition to the latter, the final form of this expression required the use of both Eq.~\eqref{dielectrictensor}  and \eqref{unityresolutionbobasies} with  $\varepsilon_2\equiv \varepsilon_{\mathrm{eff}}(q)$ and   $\varepsilon_3\equiv \varepsilon_{\perp}(q)$.}  Moreover, $w_2^2(q)$ and $w_3^2(q)$ are  $q$-dependent functions 
\begin{equation}\label{ws}
\begin{split}
w_2^2(q)=q_\parallel^2+q_\perp^2\frac{\varepsilon_\perp(q)}{\varepsilon_\parallel(q)}, \quad w_3^2(q)=q_\parallel^2+q_\perp^2\frac{\mu_\perp(q)}{\mu_\parallel(q)}.
\end{split}
\end{equation}

{The nonsymmetric feature   of the transverse projector $\mathbb{T}(q)$ requires a careful specification of the inversion prescription defining the Coulomb propagator $\mathbb D_{ij}(q)$. To this end, we introduce an external source $\pmb{j}(x)$ and write the effective action in the following form
\begin{equation}\label{sourcedeffectiveaction}
\Gamma[\pmb{ a}_{\rm tr};\pmb{j}_{\rm tr}] = \int \dbar^4q\,\left[ \frac{1}{2}\, a_{i,\rm tr}(q)\, \mathbb K_{ij}^{\rm tr}(q)\,a_{j,\rm tr}(-q)
-j_{i,\rm tr}(q)a_{i,\rm tr}(-q)\right],
\end{equation}
where it has been used that the projector  $\mathbb{T}(q)$ is even, $\mathbb{T}(q)= \mathbb{T}(-q)$. 
In the present context,  $j_{i,\rm tr}(q) = \mathbb{T}_{ij}^{\rm T}(q)\,j_j(q)$ which---in general---differs from $\mathbb{T}_{ij}(q)\,j_j(q)$.  The solution of the corresponding  equation of motion [$\mathbb{K}^{\rm tr}(q)\,\pmb{a}_{\rm tr}(q)=\pmb{j}_{\rm tr}(q)$] can then be expressed in terms of the Coulomb  propagator:
\begin{equation}
\pmb{a}_{\rm tr}(q) = -\mathbb{D}(q)\,\pmb{j}_{\rm tr}(q)\quad \Longleftrightarrow\quad \mathbb{K}^{\rm tr}(q)\,\pmb{a}_{\rm tr}(q)=-\mathbb{K}^{\rm tr}(q)\,\mathbb {D}(q)\,\pmb{j}_{\rm tr}(q).
\end{equation}Consistency with the equation of motion then requires 
\begin{equation}\label{gaidingformulaCoulombgaugepropagator}
\mathbb{K}^{\rm tr}(q)\mathbb{D}(q)=-\mathbb{T}^{\mathrm{T}}(q).
\end{equation}
 Indeed, the idempotency of  $\mathbb{T}^{\rm T}$ guarantees that  $\mathbb{T}^{\rm T}\pmb{j}_{\mathrm{tr}}(q)=\pmb{j}_{\mathrm{tr}}(q)$. Equation~\eqref{gaidingformulaCoulombgaugepropagator} enables  us to  obtain the Coulomb-gauge propagator:\footnote{{This prescription differs, in general, from the one obtained by  first inverting the unconstrained kernel and subsequently projecting the resulting propagator, since the latter operation can retain contributions induced by longitudinal-transverse mixing driven by  mode 1 and 2.}}}
\begin{equation}\label{Coulombpropagator}
\begin{split}
&\qquad\qquad\quad\mathbb{D}_{ij}(q)=\sum_{\lambda=2,3}\mathbb{D}_\lambda (q)\mathpzc{s}_{i,\lambda}^{\mathrm{R}}\mathpzc{s}_{j,\lambda}^{\mathrm{R}},\\
& \mathbb{D}_2=\frac{1}{\varepsilon_{\mathrm{eff}}(q)}\frac{1}{{w_2^2(q)-q_0^2}},\;\; \mathbb{D}_3=\frac{1}{\varepsilon_\perp(q)}\frac{1}{{w_3^2(q)-q_0^2}}
\end{split}
\end{equation}  which is   consistent with the Ward's identity $(q\varepsilon \mathbb{D})_i=(\mathbb{D}\varepsilon q)_i=0$. Observe that all the instantaneous terms are identically zero [$\mathbb{D}_{00}(x,\tilde{x})=\mathbb{D}_{0i}(x,\tilde{x})=\mathbb{D}_{i0}(x,\tilde{x})=0$]. Unlike Eq.~\eqref{diagonalpropagator1}, the anisotropic Coulomb  propagator is determined entirely by the physical transverse degrees of freedom. 

{To analyze the pole structure of Eq.~\eqref{Coulombpropagator}, we first note that the denominators obey the following identities:}\begin{equation}
\begin{split}
&\varepsilon_\parallel(q){(w_2^2-q_0^2)}=q^2-\varkappa_2 \qquad (q_\perp\neq0),\\ 
&\varepsilon_\perp(q){(w_3^2-q_0^2)}=q^2-\varkappa_3 \qquad (q_\perp=\mathrm{arbitrary}),
\end{split}
\end{equation}where Eq.~\eqref{ws} has been considered. This reveals that---despite the different description of polarization states compared to the covariant formulation---the two physical photon modes in the anisotropic Coulomb gauge are still governed by the dispersion relations in Eq.~\eqref{DrelationMagvac}. We remark that, in Eq.~\eqref{Coulombpropagator}, the effective dielectric function  [see Eq~\eqref{effectivedielectriconstant}]  controls the transition between two different representations within a single polarization state:  birefringent ($q_\perp\neq0$) and degenerate $(q_\perp=0)$. For this to occur in a continuous way, the condition 
\begin{equation}\label{continuittycons}
\lim_{\mathpzc{z}_1\to0}\varepsilon_\parallel(\mathpzc{z}_1,0)=1-\partial \varkappa_2(\mathpzc{z}_1,0)/\partial \mathpzc{z}_1\neq0 
\end{equation}must hold, which describes the infinitesimal behavior of the relation discussed below Eq.~\eqref{degeneracycase}.   Equation~\eqref{continuittycons} shows that, in the infrared limit, $\varepsilon_\parallel(\mathpzc{z}_1,0)$  is a magnetic-field-dependent constant, which can be written as a derivative of an effective Lagrangian  $\mathfrak{L}(\mathfrak{F},\mathfrak{G})$ according to the general arguments given in Ref.~\cite{ShabadLangrangian}: $\lim_{\mathpzc{z}_1\to0}\varepsilon_\parallel(\mathpzc{z}_1,0)=1-\mathfrak{L}_{\mathfrak{F}}+2\mathfrak{F}\mathfrak{L}_{\mathfrak{G}\mathfrak{G}}$ with $\mathfrak{L}_{\mathfrak{F}}=d\mathfrak{L}(\mathfrak{F},0)/d\mathfrak{F}$ and  $\mathfrak{L}_{\mathfrak{GG}}=d^2\mathfrak{L}(\mathfrak{F},\mathfrak{G})/d\mathfrak{G}^2\big\vert_{\mathfrak{G}=0}$. Here,
$\mathfrak{F}=\frac{1}{2}(\pmb{B}^2-\pmb{E}^2)$ and $\mathfrak{G}=\pmb{E}\cdot\pmb{B}$ are the fundamental Lorentz invariants of the field on which $\mathfrak{L}$ depends.
Observe that, owing to Eq.~\eqref{diffkappar}, the optical tensors in Eqs.~\eqref{dielectrictensor1}-\eqref{dielectrictensor2} must fulfill
\begin{equation}\label{identitiesforpoles1}
\begin{split}
&\varepsilon_\parallel(q)\vert_{q_0^2=\omega_2^2}=\frac{q_\perp^2}{\omega_2^2-q_\parallel^2}\varepsilon_\perp(q)\vert_{q_0^2=\omega_2^2}\neq 0,\\
&\mu_\parallel(q)\vert_{q_0^2=\omega_3^2}=\frac{q_\perp^2}{\omega_3^2-q_\parallel^2}\mu_\perp(q)\vert_{q_0^2=\omega_3^2}\neq 0,
\end{split}
\end{equation}  whenever $q_\perp\neq0$. This  indicates that each factor $[w_\lambda^2-q_0^2]^{-1}$ in Eq.~\eqref{Coulombpropagator}  by itself determines the location of a pole in the Coulomb propagator.  This statement is readily verified in the infrared [$q_\mu\ll m$], where the optical tensors reduce to  $q$-independent functions, i.e. $\varepsilon_{ij}(q)\to\varepsilon_{ij}(0)$ and  $\mu_{ij}(q)\to\mu_{ij}(0)$,  and Eq.~\eqref{ws} reproduces the known dispersion relations for this regime  \cite{ShabadLangrangian,Villalba-Chavez:2012pmx}. 

In this chapter we identified the physical quanta of the photons in the presence of a strong magnetic field. They are described by canonical variables which are, however, subject to transversality conditions depending on the different directions inherent to the background and to the photon's propagation.

\section{Effective  thermal field theory\label{TemperatureFieldTheory}}

We will adopt a thermodynamic approach, which calls for real $\Pi_{\alpha\beta}$-eigenvalues and thus energy and momentum lying within the domain of  transparency \cite{ShabadJETP}, i.e., where $q_0^2-q_\parallel^2 < 4m^2$ and  electron-positron pairs cannot be produced.  We assume that the thermal radiation is in equilibrium with a medium at rest---four-velocity  $u_\mu=(1,0,0,0)$---which has otherwise unspecified thermodynamic properties and is embedded within a constant magnetic field $\pmb{B}$. To establish the corresponding Helmholtz free energy $\Omega=-\beta^{-1}\ln\mathpzc{Z}$, the imaginary time formalism will be adopted, i.e.,  $t\to - i\tau$ with $0\leq \tau\leq \beta$ and $\beta=T^{-1}$. In this context,  $a_\mu(x)$ with $x_\mu=(\pmb{x},\tau)$ and $\mu=1,2,3,4$,  are promoted to  periodic functions in $\tau$ with period $\beta$. Likewise, the analytical continuation   $q_0\to iq_4$ with $q_4=2\pi n/\beta$ and $n\in\mathbb{Z}$ is carried out.  We shall  start with   considering  a naive  representation for $\mathpzc{Z}$:
\begin{equation}
\begin{split}
\mathpzc{Z}=\frac{\mathrm{det}[\varepsilon_{ij}^{\mathrm{E}}(x,\tilde{x})]^{1/2}}{
\int \mathpzc{D}\chi}\oint \mathpzc{D}a_\mu\exp[-\Gamma_{\mathrm{E}}]
\end{split}\label{genericPF}
\end{equation}where $\Gamma_{\mathrm{E}}$ is the Euclidean variant of Eq.~\eqref{initial}. The involvement of $\int \mathpzc{D}\chi$ within $\mathpzc{Z}$  prevents the infinite overcounting caused by the  integration over equivalent copies of each  gauge orbit  $^\chi a_\mu=a_\mu+\partial_\mu \chi$ that foliate the space of  $a_\mu(x)$.  The weight factor  $\mathrm{det}[\varepsilon_{ij}^{\mathrm{E}}(x,\tilde{x})]^{1/2}$  arises as a result of integrating over $\pmb{\pi}$ in the phase-space formulation of the problem \cite{Bordag} and is reminiscent of what happens in the path-integral formulation of the nonlinear  $\sigma$-model (see Sec.~9.3 in Ref.~\cite{Weinberg}). The $\int \mathpzc{D}\chi$-factor can be  removed by introducing the Faddeev-Popov ansatz \cite{Rivers,LeBellac}: 
\begin{equation}
1=\int \mathpzc{D} \chi\,\delta(\mathscr{G}[^\chi a_\mu])\mathrm{det}\left[ \delta \mathscr{G}[^\chi a_\mu]/\delta\chi\right]_{\chi=0},
\end{equation} where $\mathscr{G}[^\chi a_\mu]$ is the gauge-fixing function, and $\mathrm{det}\left[\delta \mathscr{G}[^{\chi}a_\mu]/\delta \chi\right]_{\chi=0}$ the corresponding  Faddeev-Popov determinant.  Upon adopting the transformed field $^\chi a_\mu$ as the integration variable,   
\begin{equation}\label{principalZ}
\begin{split}
\mathpzc{Z}=&\mathrm{det}[\varepsilon_{ij}^{\mathrm{E}}(x,\tilde{x})]^{1/2}\oint \mathpzc{D}a_\mu\,\delta(\mathscr{G}[a_\mu])\;\mathrm{det}\left[\delta \mathscr{G}[^\chi a_\mu]/\delta\chi\right]_{\chi=0}\exp[-\Gamma_{\mathrm{E}}].
\end{split}
\end{equation}

\begin{figure}
\begin{center}
\includegraphics[width=0.3\textwidth]{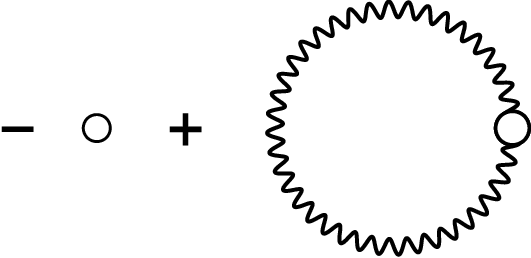}\hspace{.2 cm}
\includegraphics[width=0.2\textwidth]{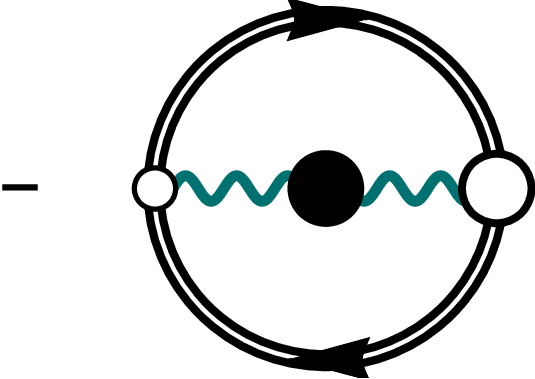}
\caption{Diagrammatic representation of the terms involved in $d\Omega/de^\prime$ [see  Eq.~\eqref{AbstractformOmega}]. A big (small) white blob indicates a dressed (bare) vertex. Here, the single white blob corresponds to the first term of its second line. The black wavy bubble is associated with the inverse $\pmb{\pi}$-field propagator, while in the last diagram  the internal cyan wavy element with the dark blob represents the dressed photon propagator.   Double-arrowed lines represent the electron-positron propagators interacting with the external field in full glory. }\label{fig:1}
\end{center}
\end{figure}

Although this expression serves as the starting point for the analysis that follows, we first examine the extent to which it  reproduces the thermodynamic potential resulting from using the Green's function approach to quantum statistics developed by Fradkin \cite{Fradkin}. To accomplish this, we insert  Eq.~\eqref{principalZ}  into    $\Omega=-\beta^{-1}\ln\mathpzc{Z}$.  Afterwards, we take advantage of the proportionality of $\Pi_{\alpha\beta}$ to the squared electric charge $e^{\prime 2}$, {the expansion parameter of}  the loop expansion. This dependence can be formally distinguished from the one  that couples the fermions to $\pmb{B}$, which is nonperturbatively captured by the corresponding propagator. Hence, upon  differentiating $\Omega$ with respect to $e^\prime$: 
\begin{equation}
\begin{split}
\frac{d\Omega}{de^\prime}=&-\frac{V}{\beta e^\prime}\int d^4x\int d^4\tilde{x}\,\Pi_{\alpha\beta}(x,\tilde{x})\mathrm{D}_{\alpha\beta}(x,\tilde{x})\\
&-\frac{V}{\beta e^\prime}\mathrm{Tr}\Big[\delta_{ij}\delta^4(x-\tilde{x})-(\varepsilon_{ij}^{\mathrm{E}})^{-1}(x,\tilde{x})\Big],
\end{split}\label{AbstractformOmega}
\end{equation}where  Jacobi's formula has been used to determine $\partial \mathrm{det}(\varepsilon^{\mathrm{E}}_{ij})/\partial e^\prime$.  The first line is represented by the  last vacuum bubble exhibited  in Fig.~\ref{fig:1}. The  content of the second one  follows directly from the inclusion of vacuum polarization effects in the theory's Hamiltonian, which in turn leads to the functional determinant  $\mathrm{det}[\varepsilon_{ij}^{\mathrm{E}}(x,\tilde{x})]$.  Physically,  it represents the energy stored by  polarization and screening effects and is therefore not associated with propagating excitations. While the $\mathrm{Tr}[\delta_{ij}\delta^4(x-\tilde{x})]$ can be represented by  a white blob,   $\mathrm{Tr}[(\varepsilon_{ij}^{\mathrm{E}})^{-1}(x,\tilde{x})]$ is a vacuum bubble  driven by the inverse of the auxiliary $\pmb{\pi}$-field propagator $\langle \pi_i(x)\pi_j(\tilde{x})\rangle=\varepsilon_{ij}^{\mathrm{E}}(x,\tilde{x})$. Its independence of  Euclidean coordinates guarantees  well-defined equilibrium thermodynamic observables, consistent with  $\mathpzc{Z}$ being determined by the action $\Gamma_{\mathrm{E}}$ which is a $(\pmb{x},\tau)$-integrated quantity. While the first-line contribution in Eq.~\eqref{AbstractformOmega} is standard in thermal field theory, the second {is inherent to the formalism implemented here.} Indeed,  by employing the Fourier decompositions given  in Eqs.~\eqref{diagonaldecomposition} and \eqref{diagonalpropagator1}  one can verify that  
\begin{equation}
\begin{split}
\Omega=&-\frac{V}{\beta}\sum_{q_4}\int \frac{d^3q}{(2\pi)^3}\int_0^e\frac{de^\prime}{e^\prime}\sum_{\lambda=1}^3\frac{\varkappa_\lambda}{q^2-\varkappa_\lambda}\\
&-\frac{V}{\beta}\sum_{q_4}\int \frac{d^3q}{(2\pi)^3}\int_0^e \frac{de^\prime}{e^\prime}\sum_{j={\perp,\parallel}}\mathcal{C}_j\frac{\varepsilon_j^{\mathrm{E}}(q)-1}{\varepsilon_j^{\mathrm{E}}(q)},
\end{split}\label{hugo+extra}
\end{equation} with the first  line's content matching  Eq.~(49) of Ref.~\cite{Hugo}. In this expression  $\mathcal{C}_j=2\delta_{\perp,j}+\delta_{\parallel,j}$. It should be emphasized that the second line ensures that only the two transverse modes contribute to the free energy. The longitudinal collective mode acquired by the electromagnetic field in a medium is not captured in our effective description. Consequently, our approach provides a partial characterization  of the $e^-e^+\gamma$ plasma, in general, and it is expected to produce reliable outcomes whenever the contribution of the longitudinal mode  is negligible compared to that of the transverse modes, as will be the case in the considered scenario.

\subsection{Partition function: noncovariant vs covariant treatment  \label{canonicalPFCGtt}}

This section focuses on heuristically developing the phase-space formulation of the partition function within the anisotropic  Coulomb gauge [see Eq.~\eqref{generalizedCoulombGauge}]. Our procedure is inspired by the procedure  used in  Coulomb gauge Yang-Mills theory \cite{zwanziger,Cucchieri}.   In this case, the application of  Eq.~\eqref{principalZ}  gives:
\begin{equation}\label{partitionfunctionCoulomb}
\begin{split}
\mathpzc{Z}=&\sqrt{\mathrm{det}[\varepsilon_{ij}^{\mathrm{E}}(x,\tilde{x})]}\oint\mathpzc{D}a_\mu\,\mathrm{det}\left[\partial_i^x\partial_j^{\tilde{x}}\varepsilon^{\mathrm{E}}_{ij}(x,\tilde{x})\right] \delta\left(\partial_i\int d^4\tilde{x}\,\varepsilon^{\mathrm{E}}_{ij}(x,\tilde{x})a_j(\tilde{x})\right)\exp(-\Gamma_{\mathrm{E}}).
\end{split}
\end{equation}Hereafter, the integral over $x_4=\tau$ extends from $0$ to $\beta$.
A change to the phase space formulation takes place  by adopting $\pi_i$ as an auxiliary field and using the identity:
\begin{equation*}
\begin{split}
&\mathcal{N}\sqrt{\mathrm{det}[\varepsilon_{ij}^{\mathrm{E}}(x,\tilde{x})]}\exp(-\Gamma_{\mathrm{E}})=\int \mathpzc{D}\pi_i\exp\left(i\int d^4x\;\pmb{\pi}\cdot\partial_\tau\pmb{a}-\int_0^\beta d\tau\,H_{\mathrm{E}}\right).
\end{split}
\end{equation*}Here $\mathcal{N}$ is  {a} numerical factor {not needed in the following}, whereas $H_{\mathrm{E}}$ is the Euclidean canonical Hamiltonian and  $\mathpzc{D}\pi_i\equiv \mathpzc{D}\pi_{\mathrm{tr},i}\mathpzc{D}\mathpzc{P}$ with $\pi_{\mathrm{tr},i}$  comprising the three-dimensionally  transverse contribution of $\pmb{\pi}$ [$\pmb{\nabla}\cdot\pmb{\pi}_{\mathrm{tr}}=0$], and $\mathpzc{P}(x)$ parametrizing its longitudinal part. Therefore, in the integrand  above,  every occurrence of $\pmb{\pi}$  must be  understood in terms of  $\pi_i(x)=\pi_{\mathrm{tr},i}(x)-\int d^4\tilde{x}\,\varepsilon_{ji}^{\mathrm{E}}(x,\tilde{x})\partial_j^{\tilde{x}}\mathpzc{P}(\tilde{x})$.  With this information {at hand},  Eq.~\eqref{partitionfunctionCoulomb} becomes
\begin{equation}\label{intpathr}
\begin{split}
\mathpzc{Z}=&\int\mathpzc{D}\pi_i\oint\mathpzc{D}a_j\,\mathrm{det}\left[\partial_i^x\partial_j^{\tilde{x}}\varepsilon^{\mathrm{E}}_{ij}(x,\tilde{x})\right]\\
&\times\delta\left(\partial_i\int d^4\tilde{x}\,\varepsilon^{\mathrm{E}}_{ij}(x,\tilde{x})a_j(\tilde{x})\right)\delta(\pmb{\nabla}\cdot\pmb{\pi})\exp\left(\int d^4x\;\left[i \pmb{\pi}\cdot\partial_\tau\pmb{a}-\mathscr{H}_{\mathrm{E}}\right]\right),
\end{split}
\end{equation}where  the integration over $a_4$ has been carried out.  As a result the Gauss's law constraint is enforced  via $\delta(\pmb{\nabla}\cdot\pmb{\pi})$.  In this expression, $\mathpzc{D}a_j\equiv \mathpzc{D}a_{\mathrm{tr},j}\mathpzc{D}\eta$ with $a_{\mathrm{tr},i}$ ($\eta$) denoting the transverse (longitudinal) part of $\pmb{a}$. Thus, in the integrand of Eq.~\eqref{intpathr} all {the components of}  $\pmb{a}$   decompose:  
\begin{equation}
a_i(x)=a_{\mathrm{tr},i}(x)-\partial_i\int d^4\tilde{x} \mathpzc{G}(x,\tilde{x})\eta(\tilde{x})
\end{equation} with $\partial_i^x \int d^4\tilde{x}\, \varepsilon_{ij}^{\mathrm{E}}(x,\tilde{x})a_{\mathrm{tr},j}(\tilde{x})=0$. We then integrate out   $\eta$,  and make use of  the identity 
\begin{equation}
\begin{split}
&\mathrm{det}\left[\partial_i^x\partial_j^{\tilde{x}}\varepsilon^{\mathrm{E}}_{ij}(x,\tilde{x})\right]\int \mathpzc{D}\mathpzc{P}\,
 \delta\left(\int d^4\tilde{x}\,\partial _i^x\varepsilon_{ij}^{\mathrm{E}}(x,\tilde{x})\partial_j^{\tilde{x}}\mathpzc{P}(\tilde{x})\right)=1
 \end{split}
 \end{equation}to express the partition function  in the canonical form
\begin{equation}\label{intpathrtr}
\begin{split}
\mathpzc{Z}&=\int\mathpzc{D}\pmb{\pi}_{\mathrm{tr}}\oint\mathpzc{D}\pmb{a}_{\mathrm{tr}}\,\exp\left(\int d^4x\;\Big[i \pmb{\pi}_{\mathrm{tr}}\cdot\partial_\tau\pmb{a}_{\mathrm{tr}}-\mathscr{H}_{\mathrm{E}}[\pmb{\pi}_{\mathrm{tr}},\pmb{a}_{\mathrm{tr}}]\Big]\right).
\end{split}
\end{equation}The involved  functional integrals are  entirely defined in terms of the physical, transverse quantities for which the integration measure is Cartesian. 

We proceed by performing the $\pmb{\pi}_{\mathrm{tr}}$-integration. As a result,  the canonical partition function becomes [see details in App.~\ref{AppA}]
\begin{equation}\label{Zcanonicalwithintegrationovera}
\mathpzc{Z}=(\mathrm{det}[\mathbb{T}\varepsilon^{-1}_{\mathrm{E}}\mathbb{T}^{\mathrm{T}}]_{\mathcal{T}_{\pmb{q}}})^{-1/2}\oint\mathpzc{D}\pmb{a}_{\mathrm{tr}}\exp\left(- \Gamma_{\mathrm{E}}\right)
\end{equation}Here $[\mathbb{T}\varepsilon_{\mathrm{E}}^{-1}\mathbb{T}^{\mathrm{T}}]_{ij}(x,\tilde{x})=\int_{y,\tilde{y}}\,\mathbb{T}_{ik}(x,y)\varepsilon_{kl,\mathrm{E}}^{-1}(y,\tilde{y})\mathbb{T}_{jl}(\tilde{y},\tilde{x})$ is the effective dielectric tensor that acts on the transverse subspace $\mathcal{T}_{\pmb{q}}$, whereas the Euclidean action $\Gamma_{\mathrm{E}}$ can be read off from Eq.~\eqref{columbgaugeaction}. The remaining functional integral can also be  evaluated explicitly and gives [see details in App.~\ref{AppB}]:
\begin{equation}\label{canonicalZgeneral}
\begin{split}
&\mathpzc{Z}=(\mathrm{det}[\mathbb{T}\varepsilon_{\mathrm{E}}^{-1}\mathbb{T}^{\mathrm{T}}]_{\mathcal{T}_{\pmb{q}}})^{-1/2}(\mathrm{det}[\mathbb{D}_{\mathrm{E}}^{-1}]_{\mathcal{T}_{\pmb{\varepsilon q}}})^{-1/2}=\prod_{\substack{\pmb{q},\,q_4\\\lambda=2,3}}\frac{1}{\sqrt{\beta^2[q_4^2+w^2_\lambda(q)]}}.
\end{split}
\end{equation}Here, $\mathbb{D}_{\mathrm{E}}^{-1}(x,\tilde{x})$ denotes  the bilinear  kernel in  the anisotropic Coulomb gauge  which acts  on the transverse subspace $\mathcal{T}_{\pmb{\varepsilon q}}$, whereas  $w_{2,3}^2(q)$ are given in Eq.~\eqref{ws}. We stress that the formula above relies on no approximation beyond the assumption of hermiticity of the polarization tensor.

\begin{figure}
\begin{center}
\includegraphics[width=.7\textwidth]{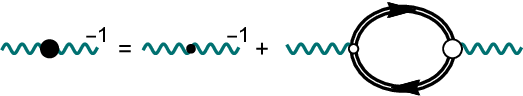}
\caption{Inverse photon propagator of a small-amplitude electromagnetic wave modified by the vacuum polarization tensor.   Wavy lines  must be understood as  amputated photon legs.  The remaining attributes should be understood as in Fig.~\ref{fig:1}.}\label{fig:2}
\end{center}
\end{figure}

While the canonical partition function in Eq.~\eqref{intpathrtr} restricts our consideration to the physical degrees of freedom, this approach sacrifices manifest covariance. In contrast, an explicitly covariant formulation is often preferable because it facilitates computational procedures and clarifies the invariance properties of the theory. To this end,  the gauge-fixing function  in Eq.~\eqref{principalZ} will be  chosen such that
\begin{equation}
\mathscr{G}[a_\mu]=-\frac{1}{\sqrt{\zeta}}\partial_\mu a_\mu+\mathpzc{o}(x)
\end{equation}with  an arbitrary function $\mathpzc{o}(x)$  of $x_\mu$ and  $\zeta\in\mathbb{R}$.  Since  $\mathpzc{Z}$ does not depend on $\mathpzc{o}(x)$, it is  weighted   with   $\exp(-\frac{1}{2\zeta}\int_0^\beta d\tau\int_V d^3x\, \mathpzc{o}^2)$, and  subsequently  integrated over  $\mathpzc{o}(x)$.   As a result,  the gauge-fixing choice  is  exponentiated. Upon integrating over the field $a_\mu$, the partition function becomes: 
\begin{equation}\label{determinantZ}
\mathpzc{Z}=\mathrm{det}\left[-\frac{\square_{x,\tilde{x}}}{\sqrt{\zeta}}\right]\mathrm{det}[\varepsilon_{ij}^{\mathrm{E}}(x,\tilde{x})]^{1/2}\mathrm{det}[\mathrm{D}_{\alpha\beta}^{-1}(x,\tilde{x})]^{-1/2}.
\end{equation}Here  $\mathrm{D}^{-1}_{\alpha\beta}(x,\tilde{x})=[-\square\delta_{\alpha\beta}+(1-\frac{1}{\zeta})\partial_\alpha\partial_\beta]\delta^4(x-\tilde{x})-\Pi_{\alpha\beta}(x,\tilde{x})$ with $\square=\nabla^2+\partial_{\tau}^2$ is the inverse photon propagator  of the Euclidean theory (see Fig.~\ref{fig:2}), whereas $\square_{x,\tilde{x}}\equiv \square\delta^4(x-\tilde{x})$.    Unlike the noncovariant treatment, $\varepsilon_{ij}^{\mathrm{E}}(x,\tilde{x})$ and  $\mathrm{D}_{\alpha\beta}^{-1}(x,\tilde{x})$ in Eq.~\eqref{determinantZ} are not restricted to the physical Hilbert space but are regarded as matrices defined over three- and four-dimensional Euclidean spaces, respectively. The associated redundancy in degrees of freedom is, as customary, offset by the remaining  functional determinant.  All these quantities can be computed using well-established methods \cite{Rivers,LeBellac}. As a result, $\mathpzc{Z}=\prod_{q}\frac{1}{\beta^2}\mathpzc{X}(q)$ with 
\begin{equation}
\begin{split}
\mathpzc{X}(q)&=\varepsilon_{\perp}^{\mathrm{E}}(q)\sqrt{q^2 \varepsilon^{\mathrm{E}}_\parallel(q)}\Big[\prod_{\lambda=1}^3(q^2-\varkappa_\lambda)\Big]^{-1/2}=\left\{\begin{array}{cc}\displaystyle\left[\frac{\varepsilon_{\perp}^{\mathrm{E}}(q)\varepsilon^{\mathrm{E}}_\parallel(q)}{(q^2-\varkappa_2)(q^2-\varkappa_3)}\right]^{1/2},& q_\perp\neq0\\\displaystyle
\frac{1}{q_4^{2}+q_\parallel^2},&\; q_\perp=0
\end{array}\right..
\end{split}\label{finalZaed}
\end{equation} This expression clearly shows the contribution  of the two inequivalent  photon configurations analyzed previously in Sec.~\ref{canonicalPFCGtt}.  The term contained  in the second line of the bracket ($q_\perp=0$) results from  modes 1 and 3.  When $q_\perp\neq0$,  the identities given in Eq.~\eqref{ws}  become useful. Their  insertion  into Eq.~\eqref{finalZaed} allow us to remove the factor $\varepsilon_\perp^{\mathrm{E}}(q)\varepsilon_\parallel^{\mathrm{E}}(q)$.  The resulting expression for  $\mathpzc{Z}$ then matches the result derived from the anisotropic Coulomb gauge [see Eq.~\eqref{canonicalZgeneral}]. This can be anticipated, since the partition function defined in Eq.~\eqref{genericPF} is gauge invariant.

\subsection{Helmholtz free energy and anisotropic equations of state \label{MatsubaraSumMDWrenormalization}}

Our analysis proceeds  by inserting the expression for  $\mathpzc{Z}$  in Eq.~\eqref{canonicalZgeneral} into  $\Omega=-\beta^{-1}\ln\mathpzc{Z}$.  Up to {an irrelevant}  proportionality factor, this leads to
\begin{equation}\label{preOMEGA}
\begin{split}
\Omega(B,T)=&\frac{V}{2\beta}\sum_{\lambda=2,3}\sum_{q_4}\int\dbar^3q\,\ln[\beta^2(q_4^2+w_\lambda^2(q))],
\end{split}
\end{equation} where the continuum limit  $V \to\infty$ has been adopted. {Prior to evaluating the Matsubara-frequency sum, it is important to clarify that Eq.~\eqref{preOMEGA} characterizes the thermodynamics of the effective nonlocal stable-photon sector  adopted here, in which the polarization tensor is taken to be Hermitian.  It is therefore not intended to represent the complete thermodynamic potential of magnetized QED, for which continuum contributions associated with the branch cuts of the full polarization eigenvalues, as well as other plasma excitations and screening effects, may also be relevant. The present analysis instead isolates the principal thermal consequences of cyclotron resonance in the strongly magnetized regime by exploiting the modified stable-photon dispersion relations.  As demonstrated below, the characteristic flattening of these dispersion laws leads to a singular enhancement of the density of states, which dominates the relevant spectral contribution. This effective description offers a direct and tractable framework for investigating the thermodynamic implications of the resonance while avoiding the additional formal complexity inherent in a full finite-temperature field-theory treatment.} 

To evaluate the Matsubara-frequency sum, we differentiate Eq.~\eqref{preOMEGA} with respect to the electric charge $e^\prime$ [read discussion preceding  Eq.~\eqref{AbstractformOmega}]. As a result,
\begin{equation}\label{FreeEnergyderivativewithRespe}
\begin{split}
\frac{d\Omega}{de^\prime}&=\frac{V}{2\beta}\sum_{\lambda=2,3}\int\dbar^3q\sum_{q_4}\,\frac{1}{q_4^2+w_\lambda^2(q)}\frac{\partial w_\lambda^2}{\partial e^\prime}.
\end{split}
\end{equation}The involved Matsubara sum can be evaluated by means of the standard contour representation    $
\frac{1}{\beta}\sum_{n}F(\ldots\omega_n)=-\frac{1}{\beta}\sum_{k}n(\sigma_k)\mathrm{Res}\, F(\sigma_k)$ \cite{Fradkin},  where  $n(\sigma)= i\beta[1-\exp(- i\beta \sigma)]^{-1}$,  $\sigma_k$ are the poles of the analytically continued function $F(\sigma)$, and $\mathrm{Res}\, F(\sigma_k)$ refers to its  residues. In the present case, the nontrivial frequency dependence of $w_\lambda^2$ prevents a direct application of this  formula for a frequency-independent dispersion relation. We therefore isolate the contribution of the stable-photon poles by expanding the inverse propagator around its zeros, defined by $\omega_\lambda^2 =w_\lambda^2(-\omega_\lambda^2)$.  To leading order, the resulting Laurent expansion reads [$q_4^2\to \sigma^2$]
\begin{equation}
 \frac{1}{\sigma^2+w_\lambda^2(\sigma^2)} \simeq \frac{\mathcal Z_\lambda(q_\perp^2)}{\sigma^2+\omega_\lambda^2}, \qquad \mathcal{Z}_\lambda^{-1}(q_\perp^2)= 1+\frac{\partial w_\lambda^2}{\partial \sigma^2} \bigg\vert_{\sigma^2=-\omega_\lambda^2} . 
 \end{equation} The factor $\mathcal{Z}_\lambda(q_\perp^2)$ accounts for the frequency dependence of the inverse propagator at the pole. Retaining this pole contribution, the Matsubara sum yields 
\begin{equation}\label{FreeEnergyderivativewithRespeCons}
\begin{split}
\frac{d\Omega}{de^\prime}&=\frac{V}{2}\sum_{\lambda=2,3}\int\frac{\dbar^3q}{2\omega_\lambda}\mathcal{Z}_\lambda\Big[1+2n_\lambda\Big]\frac{\partial w_\lambda^2}{\partial e^\prime}\Big\vert_{q_4^2=-\omega_\lambda^2}.
\end{split}
\end{equation}  Implicitly, it has been assumed that the pole associated with each mode is simple. Here, $n_\lambda=[\exp(\beta\omega_\lambda)-1]^{-1}$ is the Bose-Einstein distribution associated with mode $\lambda$. Observe that the  momentum-dependent  wavefunction renormalization factors can be written as:
\begin{equation}\label{FactorsWFR}
\begin{split}
&\mathcal{Z}_2^{-1}(q_\perp^2)=1+q_\perp^2\left.\frac{\partial}{\partial q^2}\frac{\varepsilon_\perp^{\mathrm{E}}(q)}{\varepsilon_\parallel^{\mathrm{E}}(q)}\right\vert_{q_4^2=-\omega_2^2},\quad\mathcal{Z}_3^{-1}(q_\perp^2)=1+q_\perp^2\left.\frac{\partial}{\partial q^2}\frac{\mu_\perp^{\mathrm{E}}(q)}{\mu_\parallel^{\mathrm{E}}(q)}\right\vert_{q_4^2=-\omega_3^2}.
\end{split}
\end{equation} 
The expression for $\omega_{2,3}$  in Eq.~\eqref{FreeEnergyderivativewithRespeCons} should be understood as that given in Eq.~\eqref{DrelationMagvac}  with  the particularity that $f_2(q_\perp^2)=q_\perp^2\varepsilon_\perp^{\mathrm{E}}(q)/\varepsilon_\parallel^{\mathrm{E}}(q)\vert_{q_4^2=-\omega_2^2}$ and $f_3(q_\perp^2)=q_\perp^2\mu_\perp^{\mathrm{E}}(q)/\mu_\parallel^{\mathrm{E}}(q)\vert_{q_4^2=-\omega_3^2}$. Upon inserting them into  the necessary causal  condition Eq.~\eqref{causalimplication}, we end up with
\begin{equation}\label{constraintfromcausality}
\begin{split}
\varepsilon_\parallel^{\mathrm{E}}\vert_{q_4^2=-\omega_2^2}\geq \varepsilon_\perp^{\mathrm{E}}\vert_{q_4^2=-\omega_2^2}>0, \\
\mu_\parallel^{\mathrm{E}}\vert_{q_4^2=-\omega_3^2}\geq \mu_\perp^{\mathrm{E}}\vert_{q_4^2=-\omega_3^2}>0,
\end{split}
\end{equation}forcing the relations 
\begin{equation}\label{causalconstraint}
\varkappa_{\lambda}\vert_{q_4^2=-\omega_{\lambda}^2}\geq \varkappa_1\vert_{q_4^2=-\omega_{\lambda}^2}\quad \mathrm{for}\quad \lambda=2,3.
\end{equation}  We note that, when evaluated on shell, the optical tensors depend on $q_\perp^2$ and coincide with their counterparts defined in Minkowski space.  According to  Eq.~\eqref{constraintfromcausality}, they are expected to reduce to positive, nonzero real constants at $q_\perp=0$ which confirms  Eq.~\eqref{continuittycons}. The constraints above  extends the relations derived in Ref.~\cite{ShabadLangrangian}, which characterize the infrared regime of the effective action, where locality is recovered and  $1-\mathfrak{L}_\mathfrak{F}>2\mathfrak{F}\mathfrak{L}_{\mathfrak{GG}}$.

We now restore the original sum of the Matsubara frequencies in Eq.~\eqref{preOMEGA} by integrating over the electric charge  $e^\prime$ in Eq.~\eqref{FreeEnergyderivativewithRespeCons}. For this purpose, we first implicitly differentiate the dispersion equation $\omega_\lambda^2-w_\lambda^2\vert_{q_4^2=-\omega_\lambda^2}=0$. As a consequence, we end up with
\begin{equation}
\frac{\partial\omega_\lambda}{\partial e^\prime}=\frac{\mathcal{Z}_\lambda}{2\omega_\lambda}\frac{\partial w_\lambda^2}{\partial e^\prime}\Big\vert_{q_4^2=-\omega_\lambda^2}.
\end{equation}Substituting this relation into Eq.~\eqref{FreeEnergyderivativewithRespeCons},  using the identity $1+2 n_\lambda=\frac{2}{\beta}\frac{d}{d\omega_\lambda}[\frac{1}{2}\omega_\lambda\beta+\ln(1-\exp[-\beta\omega_\lambda])]$, and taking into account  that  $\Omega(e=0)$ should  reproduce the standard textbook treatment of thermal radiation \cite{LeBellac}, we find that   $\Omega(B,T)=\Omega_{\mathrm{st}}(B,T)+\Omega(B,0)$  with 
\begin{equation}
\begin{split}
\Omega_{\mathrm{st}}(B,T)&=\Omega(B,T)-\Omega(B,0)=\frac{V}{\beta}\sum_{\lambda=2,3}\int \dbar^3 q\,\ln\left(1-e^{-\beta\omega_{\lambda}}\right)
\end{split}\label{StatFreeEnergy}
\end{equation} referring to the  statistical contribution which vanishes at $T=0$, whereas the remaining divergent contribution,
\begin{equation}
\Omega(B,0)=\frac{V}{2}\sum_{\lambda=2,3}\int \dbar^3q\,\omega_\lambda(\pmb q),
\label{vacuumUnrenEnergy}
\end{equation}
is the zero-temperature vacuum energy in the presence of the external magnetic field. {To regularize it, we employ the proper-time representation of the difference between $\Omega(B,0)$ and the standard zero-point energy $\Omega(0,0)=V\int \dbar^3q\,\vert \pmb {q}\vert $. To this end, we  introduce an ultraviolet cutoff $\Lambda$ and employ the identity 
\begin{equation}\label{identitpropertime}
\sqrt{A_1}-\sqrt{A_2} =-\frac{1}{2\sqrt{\pi}} \int_{1/\Lambda^2}^{\infty} \frac{ds}{s^{3/2}} \left(e^{-sA_1}-e^{-sA_2}\right),
\qquad A_{1,2}>0.
\end{equation} Observe that the  subtraction of the zero-field reference contribution $\Omega(0,0)$ ensures  that the vacuum energy vanishes at $B=0$. Applying this prescription, using cylindrical coordinates, substituting Eq.~\eqref{DrelationMagvac}, and performing the integrations over $q_\parallel$ and the azimuthal angle, we obtain
\begin{equation}
\Omega_\Lambda(B,0) =-\frac{V m^4}{32\pi^2}\sum_{\lambda=2,3} \int_0^\infty d\ell \int_{\frac{m^2}{\Lambda^2}}^{\infty}\frac{d\tau}{\tau^2}
\left[e^{-\tau f_\lambda(\ell)/m^2}-e^{-\tau\ell}\right].
\label{vacuumUnrenEnergyregularized}
\end{equation}
Here, we have introduced the dimensionless variables $\ell=q_\perp^2/m^2$ and  $\tau=sm^2$. Although subtracting the standard zero-point vacuum energy eliminates the ultraviolet divergence in the $\Lambda\to\infty$ limit of the proper-time integral, this procedure does not guarantee the convergence of the remaining $\ell$-integral. The latter may exhibit an additional singularity due to the asymptotic behavior of $f_\lambda(\ell)$ at large $\ell$.  As discussed in Sec.~\ref{MBBSEc}, this singularity has a distinct physical  origin and requires a separate analysis.}

Now, the dependence of $\Omega(B,T)$ on the dimensions  $L_{x,y,z}$  of  the infinitely large box containing the photon ensemble provides a straightforward means to compute the  pressures $\mathpzc{P}_\parallel\equiv\mathpzc{P}_z $  and $\mathpzc{P}_{\perp}\equiv\mathpzc{P}_{x}=\mathpzc{P}_{y}$
\begin{equation*}
\begin{split}
\mathpzc{P}_\parallel& =-\frac{1}{L_x L_y}\frac{\partial \Omega}{\partial L_{z}}\Bigg\vert_{T,\Phi}, \quad \mathpzc{P}_{x,y} =  -\frac{1}{L_{y,x}L_{z}}\frac{\partial \Omega}{\partial L_{x,y}}\Bigg\vert_{T,\Phi}
 \end{split}
\end{equation*}that the system exerts on interfaces  perpendicular and parallel  to  $\pmb{B}=(0,0,B)$. We note that differentiation should be carried out under the assumption of both constant $T$ and  constant magnetic flux $\Phi=B A_\perp$  with  $A_\perp= L_x L_y$.  As a result, we end up with the following anisotropic  equations of state  
\begin{equation}\label{EoS}
\begin{split}
\mathpzc{P}_\parallel V=-\Omega(B,T)-\frac{1}{2}VB^2,\qquad \mathpzc{P}_\perp V=-\Omega(B,T)-\mathpzc{M} B +\frac{1}{2}VB^2.
\end{split}
\end{equation}In this  expressions  $\mathpzc{M}(B)=-\partial\Omega_{}/\partial B$ turns out to be  the magnetization of  the photon ensemble induced by the photon radiative  correction \cite{mmph,mmps,Villalba-Chavez:2012pmx,Abbassi:2026ckm}.  The contribution $\pm \frac{1}{2}VB^2$ arises from the Maxwell energy associated with the external magnetic field. Accordingly, the free energy $\Omega(B,T)$  must be supplemented by $\Omega_{\rm max}=\frac{1}{2}VB^2$. 

Noteworthy, an alternative derivation of the above results can be obtained by first expanding the denominator of the partition function  in Eq.~\eqref{canonicalZgeneral} around the relevant dispersion relations $\omega_{2,3}$,  retaining only the leading-order contributions. This procedure leads to:
\begin{equation}\label{ZevaluatedCG}
\begin{split}
&\mathpzc{Z}=\prod_{\substack{\pmb{q},\,q_4\\\lambda=2,3}}\sqrt{\frac{\mathcal{Z}_\lambda(\pmb{q})}{\beta^2[q_4^2+\omega^2_\lambda]}}, 
\end{split}
\end{equation}  where the expressions for   $\mathcal{Z}_{2,3}(\pmb{q})$ are given in Eq.~\eqref{FactorsWFR}. As these factors are independent on $q_4$, they yield zero-temperature contributions to $\Omega(B,T)$ of the form 
$\sim -\frac{1}{2}V\sum_{q_4}\int \dbar^3 q\- \ln\mathcal{Z}_{2,3}(\pmb{q})$, which diverges. These divergences, however, are  reabsorbed  by rescaling the field 
\begin{equation}\label{wavefunctionrenormalizationsch}
\pmb{a}_{\mathrm{tr},\lambda}(q)\to \pmb{a}_{\mathrm{tr},\lambda}^{\mathrm{ren}}(q)=\frac{\pmb{a}_{\mathrm{tr},\lambda}(q)}{\sqrt{\mathcal{Z}_{\lambda}(\pmb{q})}}.
\end{equation}  The outlined renormalization procedure is  then equivalent to setting $\mathcal{Z}_{\lambda}(\pmb{q})\to1$  in the partition function  given  in  Eq.~\eqref{ZevaluatedCG}. In parallel, it modifies the form factors of the Coulomb propagator given in   Eq.~\eqref{Coulombpropagator}. The physical implications of these modifications are discussed in Sec.~\ref{quantico}. Finally, we  remark that, in the covariant treatment,  the aforementioned  divergence is  circumvented  by renormalizing the covariant mode, i.e., $a_{\mu,\lambda}(q)\to a_{\mu,\lambda}^{\mathrm{ren}}(q)=a_{\mu,\lambda}(q)/\sqrt{\mathcal{Z}_{\lambda}(\pmb{q})}$ with $\lambda=2,3$ and  $a_{\mu,1}(q)\to a_{\mu,1}^{\mathrm{ren}}(q)=a_{\mu,1}(q)$.

{Let us finally remark that the contribution in Eq.~\eqref{StatFreeEnergy}  describes the thermal contribution to the free energy of the effective gas of long-lived photon excitations considered in this work. In the full finite-temperature field-theory treatments, the contour representation of the Matsubara sum generally yields, in addition to the pole contributions, a continuum term associated with the branch cuts of the polarization eigenvalues at the pair-production thresholds. Although this continuum contribution is not explicitly included in our effective framework, the associated threshold structure may influence the dispersion relations of the stable photon modes, even below the pair-production threshold. We will return to this point in more detail below.}

\section{Quantum operators and  fundamental principles \label{quantico}}

In this section  we further develop  the thermal nonlocal QED framework by constructing the corresponding density operator and examining fundamental principles governing its quantum particle content, with particular emphasis on unitarity and local commutativity 
 resp., microcausality. In particular, we will employ  a functional integral formalism to elucidate further the quantization in the strong magnetic field background while implementing unitarity and microcausality.   

\subsection{Density matrix operator and its  stability \label{quanticoA}}

The conditions imposed on the optical tensors, in  particular the polarization tensor, in order to ensure stable, causal single-particle excitations in nonlocal magnetized QED deserve a systematic analysis. We approach this by reformulating the problem within the operator formalism, starting with the identification of the operator that generalizes the conventional unnormalized density matrix $\mathrm{Tr}\exp(-\beta \hat{H})$.  To this end, we  discretize in Eq.~\eqref{intpathrtr} the variables $\tau$ and $\tilde{\tau}$. For this,  one  splits $\beta$ into $N$ equal slices  of length  $\delta\equiv\delta\tau=\delta\tilde{\tau}= \beta/(N+1)$, so that: 
\begin{equation*}
\begin{split}
\mathpzc{Z}&=\int\mathpzc{D}\pmb{\pi}_{\mathrm{tr}}\oint\mathpzc{D}\pmb{a}_{\mathrm{tr}}\prod_{i,j=1}^{N+1}\exp\Big[-\delta^2\mathpzc{H}(\pmb{\pi}_{\mathrm{tr}},\pmb{a}_{\mathrm{tr}})\Big]\prod_{i=1}^{N+1}\exp\Big[ i \pmb{\pi}_{\mathrm{tr}}(\pmb{x},\tau_i)\cdot [\pmb{a}_{\mathrm{tr}}(\pmb{x},\tau_i)-\pmb{a}_{\mathrm{tr}}(\pmb{x},\tau_{i-1})]\Big],
\end{split}
\end{equation*} where $\tau_{i}=\tau_{i-1}+\delta$ with  $i=1,\ldots, N+1$  ($\tau_{0}=0$,  $\tau_{N+1}=\beta$). Here,  $\mathpzc{H}=\mathcal{K}+\mathcal{V}$  with the kinetic and the potential term given by
\begin{equation*}
\begin{split}
&\mathcal{K}=\frac{1}{2}\pi_{\mathrm{tr},i}\varepsilon_{ij}^{-1}\pi_{\mathrm{tr},j}\quad\mathrm{and} \quad\mathcal{V}=\frac{1}{2}b_i(\pmb{a}_{\mathrm{tr}})\mu_{ij}^{-1}b_j(\pmb{a}_{\mathrm{tr}}).
\end{split}
\end{equation*} In this context, the indices $i$ and $j$ stand for both the tensorial components and coordinates. A repeated index implies the summation over the  former and the integration over spatial variables. For instance,  
\[
\mathcal{K}=\frac{1}{2}\pi_{\mathrm{tr},i}\varepsilon_{ij}^{-1}\pi_{\mathrm{tr},j}\to \frac{1}{2}\int d^3x\int d^3\tilde{x}\,\pi_{\mathrm{tr},i}(\pmb{x},\tau_i)\varepsilon_{\mathrm{E},ij}^{-1}(\pmb{x},\tau_i;\tilde{\pmb{x}},\tilde{\tau}_j)\pi_{\mathrm{tr},j}(\tilde{\pmb{x}},\tilde{\tau}_j).
\]  
For simplicity the subscript ``tr'' will be omitted hereafter.  At this stage, the hermitian operator $\hat{\pi}_{i}=-i\delta/\delta a_{i}$  could replace all dependence on $\pi_{i}$ present in $\mathcal{K}$: the exponent in the second line acts as a generating functional. Consequently,
\begin{equation*}
\begin{split}
&\mathpzc{Z}=\int \mathpzc{D}\pmb{\pi}\oint\mathpzc{D}\pmb{a}\prod_{i,j=1}^{N+1}   e^{-\delta^2 \mathpzc{H}}\langle\pmb{a},\tau_i\vert \pmb{\pi},\tau_i\rangle\langle\pmb{\pi},\tau_i\vert \pmb{a},\tau_{i-1}\rangle,
\end{split}
\end{equation*}where the connection  $\langle\pmb{a},\tau_i\vert \pmb{\pi},\tau_i\rangle=\exp(i\int d^3x\, \pmb{\pi}_i\cdot\pmb{a}_i )$ has been used. In this last step, we have  assumed that the orthonormalized  eigenstates $\vert \pmb{\pi},\tau_i\rangle$ and  $\vert \pmb{a},\tau_i\rangle$  of the momentum $\hat{\pmb{\pi}}(\pmb{x},\tau_i)$ and field  $\hat{\pmb{a}}(\pmb{x},\tau_i)$ operators exist, respectively. The orthonormalization requirement  is based on the fact that the corresponding eigenvalues $\pmb{\pi}(\pmb{x},\tau_i)\equiv\pmb{\pi}_i$ and $\pmb{a}(\pmb{x},\tau_i)\equiv\pmb{a}_i$ are real. As a result,  the sequence factor can be understood as  
\[
\langle\pmb{a},\tau_i\vert \exp(-\delta^2 \mathcal{V})\vert\pmb{\pi},\tau_i\rangle\langle\pmb{\pi},\tau_i\vert \exp(-\delta^2 \mathcal{K})\vert \pmb{a},\tau_{i-1}\rangle,
\] and $\pmb{a}_i$ and $\pmb{\pi}_i$ on the left  of $\mathcal{V}$ and $\mathcal{K}$ can be exalted to operators. Upon exploiting  the completeness relations  $\int d^2\pi_{i}\vert \pmb{\pi},\tau_i \rangle\langle\pmb{\pi},\tau_i\vert =(2\pi)^2$ and $\int d^2a_{i}\vert \pmb{a},\tau_i \rangle\langle\pmb{a},\tau_i\vert =1$, and  identifying $\vert \pmb{a},0\rangle=\vert \pmb{a},\beta\rangle$,   we end up with
\begin{equation*}
\begin{split}
\mathpzc{Z}&=\int d^2 a\langle\pmb{a},\beta\vert\hat{\mathcal{I}}_{N+1}\hat{\mathcal{I}}_N\ldots\hat{\mathcal{I}}_i\ldots\hat{\mathcal{I}}_2\hat{\mathcal{I}}_1\vert\pmb{a},\beta\rangle,\\
\hat{\mathcal{I}}_i&=\prod_{j=1}^{N+1}\exp\Big(-\frac{1}{2}\delta^2\hat{b}_i\mu_{ij}^{-1}b_j\Big)\exp\Big(-\frac{1}{2}\delta^2\hat{\pi}_i\varepsilon_{ij}^{-1}\pi_j\Big).
\end{split}
\end{equation*}
Each exponent includes a classical variable  $b_j=\epsilon_{jl k}\partial_l a_k$ or $\pi_j$.  To  promote them to operators, the product  is partitioned $\hat{\mathcal{I}}_i=\hat{\mathcal{I}}_i^{\mathrm{L}}\,\hat{\mathcal{I}}_i^{\mathrm{R}}$, and each piece is rearranged in such a way  that the entire product is time-ordered: 
\begin{equation*}
\begin{split}
\hat{\mathcal{I}}_i^{\mathrm{L}}&=\prod_{j=N+1}^{i}\exp\Big(-\frac{1}{2}\delta^2b_j \mu_{ji}^{-1}\hat{b}_i\Big)\exp\Big(-\frac{1}{2}\delta^2\pi_j\varepsilon_{ji}^{-1}\hat{\pi}_i\Big),\\
\hat{\mathcal{I}}_i^{\mathrm{R}}&=\prod_{j=i-1}^{1}\exp\Big(-\frac{1}{2}\delta^2\hat{b}_i\mu_{ij}^{-1}b_j\Big)\exp\Big(-\frac{1}{2}\delta^2\hat{\pi}_i\varepsilon_{ij}^{-1}\pi_j\Big).
\end{split}
\end{equation*} At this point, the completeness relations for $\pmb{a}$ and $\pmb{\pi}$ at each $\tau_i$ are sorted on the left (right) of  the exponentials of $\hat{\mathcal{I}}_i^{\mathrm{L}}$ ($\hat{\mathcal{I}}_i^{\mathrm{R}}$).  As a result, 
\begin{equation*}
\hat{\mathcal{I}}_i\to \prod_{j=1}^{N+1}\mathrm{T}_\tau\,\exp\Big(-\frac{1}{2}\delta^2\hat{b}_i\mu_{ij}^{-1}\hat{b}_j\Big)\exp\Big(-\frac{1}{2}\delta^2\hat{\pi}_i\varepsilon_{ij}^{-1}\hat{\pi}_j\Big),
\end{equation*} where  $\mathrm{T}_\tau$ is the chronological operator for $\tau$. The outlined procedure can be systematically applied to each $i$-value. Afterwards, we repeatedly use the Baker-Campbell-Hausdorff formula, picking up the  leading-order contribution in  $\delta^2$.  Upon restoring the continuum limit  $N\to\infty$,  
\begin{equation}\label{Zgeneralnonlocal}
\mathpzc{Z}=\mathrm{Tr}\left[\mathrm{T}_\tau\exp\left(-\int_0^\beta d\tau\,\hat{H}_{\mathrm{ph}}(\tau)\right)\right].
\end{equation}
This is the expression one would start with once the system is canonically quantized.   Its emergence can be anticipated  based on the Hamiltonian's dependence on $\tau$.  We note that, if the vacuum polarization tensor is omitted,  $\hat{H}_{\mathrm{ph}}$ simplifies to the one linked to the Maxwell theory, which is $\tau$-independent. Under such a situation $ \mathpzc{Z}\to\mathrm{Tr}[\,\exp(-\beta \hat{H}_{\mathrm{ph}})]$. From Eq.~\eqref{Zgeneralnonlocal}, one can define the normalized density matrix operator for the nonlocal QED extension
\begin{equation}\label{densitymatrixnormalized}
 \hat{\rho}(B,T)=\frac{1}{\mathpzc{Z}}\mathrm{T}_\tau\exp[-\beta\langle\hat{H}_{\mathrm{ph}}\rangle]
 \end{equation} in terms of the physical Hamiltonian averaged over the Euclidean-time
 \begin{equation}
\begin{split}
\langle\hat{H}_{\mathrm{ph}}\rangle&=\frac{1}{\beta}\int_0^\beta d\tau\hat{H}_{\mathrm{ph}}(\tau)=\frac{1}{2}\SumInt_q\left\{\frac{\vert \hat{\pmb{\pi}}_\perp\vert^2}{\varepsilon^{\mathrm{E}}_{\perp}} +\frac{\vert \hat{\pmb{\pi}}_\parallel\vert^2}{\varepsilon^{\mathrm{E}}_{\parallel}}+\frac{\vert\hat{\pmb{b}}_\perp\vert^2}{\mu^{\mathrm{E}}_{\perp}}+\frac{\vert\hat{\pmb{b}}_\parallel\vert^2}{\mu^{\mathrm{E}}_{\parallel}}\right\},
\end{split}\label{physicalmeanhamiltonian}
\end{equation} where the shorthand notation $
\SumInt_q\ldots=\frac{1}{\beta}\sum_n\int \dbar^3q\ldots$ has been used. We note that in Eq.~\eqref{densitymatrixnormalized},  $\langle\hat{H}_{\mathrm{ph}}\rangle$ controls the overall evolution, while time ordering encodes memory effects due to fluctuations and the noncommutativity of  $\hat{H}(\tau)$ along the Euclidean circle $[0,\beta]$. Observe that the dependence on optical tensors renders the instantaneous Hamiltonian operator periodic in imaginary time $\hat{H}_{\mathrm{ph}}(\tau+\beta)=\hat{H}_{\mathrm{ph}}(\tau)$. Energy is therefore conserved only on average over a cycle 
\[\Bigg\langle \frac{d\hat{H}_{\mathrm{ph}}}{d\tau}\Bigg\rangle=\frac{1}{\beta}\int_0^\beta d\tau\,  \frac{d}{d\tau}\hat{H}_{\mathrm{ph}}(\tau)=0\]  while instantaneous conservation is lost, i.e.,  over one period, the system undergoes a closed energy loop with zero net exchange.   Although this is somewhat less transparent within the Euclidean formulation, the loss of instantaneous (or better short-time) energy conservation is, of course, related to   the above described coupling of the gauge- and fermionic-sector vacua and the quantum fluctuations within. Upon a full cycle integration,   despite the manifest nonlocality and time dependence of the Minkowski Hamiltonian, the Euclidean formulation yields a $\tau$-independent partition function and thus well-defined equilibrium thermodynamic observables in the regime $T\lesssim m,\sqrt{\vert eB\vert}$,  where Euclidean-time fluctuations are suppressed relative to the dominant microscopic scales. Notably,  $\langle\hat{H}_{\mathrm{ph}}\rangle\geq0$ whenever $
\varepsilon^{\mathrm{E}}_{\perp,\parallel}(q)> 0$ and  $\mu^{\mathrm{E}}_{\perp,\parallel}(q)>0$.  We remark that these restrictions  guarantee  the stability of the Gaussian functional integrations and the well-definedness of the system's partition function regardless of whether  $q_4^2$ satisfies the on-shell condition. 

\subsection{Unitarity and equal-time commutation relations\label{quanticoB}}

We now return back to the Minkowski formulation, where the Hilbert space of quantum excitations is defined. In the following, we exploit  the wave function renormalization program outlined in Eq.~\eqref{wavefunctionrenormalizationsch}.  {Mainly, because this pole-controlled representation  retains the complete nonperturbative dispersion relations of the stable modes, while the pole residues are incorporated into field redefinitions.  This procedure should therefore be distinguished from an approximation to the full retarded propagator that omits the continuum spectral contribution. Its implementation}  modifies the form factors of the Coulomb propagator  Eq.~\eqref{Coulombpropagator}, i.e. $\mathbb{D}_\lambda(q)\to \mathbb{D}_\lambda^{\mathrm{R}}(q)$ with 
\begin{equation}\label{CoulombprogagtorREn}
\begin{split}
 \mathbb{D}_\lambda^{\mathrm{ren}}(q)=\frac{1}{\varepsilon_{\lambda}(q)}\Bigg\vert_{q_0^2=\omega_\lambda^2}\frac{1}{{\omega_\lambda^2-q_0^2}}.
\end{split}
\end{equation} 
The particle content of the theory is determined primarily  by imposing that the norms of the corresponding single-particle states  in the Hilbert space are positive definite---hereafter referred to as the unitarity condition---that is
\begin{equation}\label{residueggkspa}
\begin{split}
&-\mathrm{Res}\,\mathbb{D}_\lambda^{\mathrm{ren}}(q)\vert_{q_0^2=\omega_\lambda^2}=\frac{1}{\varepsilon_{\lambda}(q)}\Bigg\vert_{q_0^2=\omega_\lambda^2}\geq0,
\end{split}
\end{equation}  with  $\mathrm{Res}\, \mathbb{D}_\lambda^{\mathrm{ren}}(q)\vert_{q_0^2=\omega_i^2}$ referring to the residue of the Coulomb propagator at a pole $q_0^2=\omega_\lambda^2$---or alternatively $\mathpzc{z}_1=-f_\lambda(q_\perp^2)$---[see Eq.~\eqref{DrelationMagvac}]. The equal sign in these relations applies only when the associated state is zero  \cite{Weinberg}.   This implies that our framework is free of ghosts as long as   $\varepsilon_{\mathrm{eff}}^{-1}\vert_{q_0^2=\omega_2^2}\geq0$ and  $\varepsilon_\perp^{-1}\vert_{q_0^2=\omega_3^2}\geq0$. Given that the on-shell conditions render the $\varepsilon_{\parallel,\perp}$ functions dependent only on $q_\perp^2$, one can choose a reference frame where $q_\parallel=0$ and establish the following relations:
\begin{equation}\label{unitarityimplication}
\begin{split}
&\frac{1}{\varepsilon_\perp(q)}\Bigg\vert_{\mathpzc{z}_1=-f_3}={\frac{\varkappa_3(-f_3,q_\perp^2)}{\varkappa_3(-f_3,q_\perp^2)-\varkappa_1(-f_3,q_\perp^2)}}\geq0,\\
& \frac{1}{\varepsilon_\parallel(q)}\Bigg\vert_{\mathpzc{z}_1=-f_2}={\Big[1-\frac{\varkappa_2(-f_2,q_\perp^2)}{q_\perp^2}\Big]\frac{\varkappa_2(-f_2,q_\perp^2)}{\varkappa_2(-f_2,q_\perp^2)-\varkappa_1(-f_2,q_\perp^2)}}\geq0,
\end{split}
\end{equation} where the structure of the effective dielectric function  $\varepsilon_{\mathrm{eff}}(q)$ in Eq.~\eqref{effectivedielectriconstant}  has been  taken into account.  Observe that the necessary causal condition  implies positive, regular eigenvalues of the dielectric tensor [see Eq.~\eqref{constraintfromcausality}], ensuring a positive-definite norm for single-particle states. {We note that, when combined with Eq.~\eqref{causalconstraint},  Eq.~\eqref{unitarityimplication}  enforces
\begin{equation}
\varkappa_{\lambda}(\mathpzc{z}_1,q_\perp^2)\vert_{\mathpzc{z}_1=-f_\lambda}\geq0\quad\mathrm{for}\quad \lambda=2,3\quad\mathrm{and}\quad q_\perp>0,
\end{equation}which is consistent with Eq.~\eqref{causalimplication}.} The relation in Eq.~\eqref{unitarityimplication} applies for the  birefringent configuration ($q_\perp\neq0$).  In the  degenerate case [see Eq.~\eqref{degeneracycase}], the unitarity condition in Eq.~\eqref{unitarityimplication}  reduces to 
\begin{equation}\label{degenartunitrait}
\varepsilon_\perp^{-1}(\mathpzc{z}_1,0)\vert_{\mathpzc{z_1}=0}\geq0.
\end{equation}Observe that  the regularity of $\varepsilon_\perp(\mathpzc{z}_1,0)$ at $\mathpzc{z}_1=0$ enforces \begin{equation}\label{degenartunitrait2}
\lim_{\mathpzc{z}_1\to0}\varepsilon_\perp(\mathpzc{z}_1,0)=1-\partial\varkappa_1(\mathpzc{z}_1,0)/\partial \mathpzc{z}_1>0\end{equation} which complements  Eq.~\eqref{continuittycons}. Being governed by infrared physics, this field-dependent constant can be extracted via the effective Lagrangian approach, from which one obtains $\lim_{\mathpzc{z}_1\to0}\varepsilon_\perp(\mathpzc{z}_1,0)=1-\mathfrak{L}_{\mathfrak{F}}$ with  $0<\mathfrak{L}_{\mathfrak{F}}< 1$. We note that, in the covariant formulation, the field redefinition given  below Eq.~\eqref{wavefunctionrenormalizationsch} yields the following form factors of the covariant propagator  Eq.~\eqref{diagonalpropagator1}   $\mathrm{D}_i(q)\to \mathrm{D}_i^{\mathrm{ren}}(q)$, where  $\mathrm{D}_1^{\mathrm{ren}}(q)=\mathrm{D}_1(q)=(\varepsilon_\perp(q)q^2)^{-1}$, 
\begin{equation}\label{covariantprogatorREn}
\begin{split}
& \mathrm{D}_2^{\mathrm{ren}}(q)=\frac{1}{\varepsilon_\parallel(q)}\Bigg\vert_{q_0^2=\omega_2^2}\frac{1}{{\omega_2^2-q_0^2}},\qquad\mathrm{D}_3^{\mathrm{ren}}(q)=\frac{1}{\varepsilon_\perp(q)}\Bigg\vert_{q_0^2=\omega_3^2}\frac{1}{{\omega_3^2-q_0^2}}.
\end{split}
\end{equation}Note  that  the unitarity condition in the present context  provides Eq.~\eqref{unitarityimplication} without resorting to the system of coordinates in which $q_\parallel=0$. As for the residue linked to  mode 1, it reproduces  Eq.~\eqref{degenartunitrait}. 

At this stage, it turns out to be convenient to examine the relevant equal-time commutation relations among the canonical operators of the theory. For simplicity, we begin with the commutator of the transverse field components, which can be obtained from the discontinuity of the propagator across the real energy axis:
\begin{equation}\label{cutdiscon}
\begin{split}
&\mathbb{D}_{ij}^{\mathrm{ren}}(q_0+i0^+,\pmb{q})-\mathbb{D}_{ij}^{\mathrm{ren}}(q_0-i0^+,\pmb{q})= {i}\sum_{\lambda=2,3}\frac{2\pi}{\varepsilon_\lambda(q)}\delta(q_0^2-\omega_\lambda^2)\mathrm{sgn}(q_0)\mathpzc{s}_{i,\lambda}^{\mathrm{R}}(q)\mathpzc{s}_{j,\lambda}^{\mathrm{R}}(q),
\end{split}
\end{equation} where, the $i0^+$-prescribed rules apply exclusively to shifting the position of the pole.
Upon Fourier transformation, this discontinuity {can be re-expressed as}    the difference between the retarded and advanced propagators
\begin{equation*}
\mathbb{D}_{ij}^{\mathrm{ret}}(x,\tilde{x})-\mathbb{D}_{ji}^{\mathrm{adv}}(\tilde{x},x)={i}\langle\mathrm{VAC}\vert[\hat{a}_{\mathrm{tr},i}^{\mathrm{ren}}(x),\hat{a}_{\mathrm{tr},j}^{\mathrm{ren}}(\tilde{x})]\vert \mathrm{VAC}\rangle. 
\end{equation*}Noteworthy, within the path-integral formalism, the left-hand side follows from the Gaussian kernel and the appropriate boundary conditions, rendering it independent of the choice of state. Hence, the same property should hold for the right-hand side, implying that the commutator is proportional to the identity operator and, 
\begin{equation}\label{locacommutativitynoncovariant}
\begin{split}
[\hat{a}_{\mathrm{tr},i}^{\mathrm{ren}}(x),\hat{a}_{\mathrm{tr},j}^{\mathrm{ren}}(\tilde{x})]&=\sum_{\lambda=2,3}\int \frac{\dbar^4q}{\varepsilon_\lambda(q)}\mathrm{sgn}(q_0)2\pi\delta(q_0^2-\omega_\lambda^2)\mathpzc{s}_{i,\lambda}^{\mathrm{R}}(q)\mathpzc{s}_{j,\lambda}^{\mathrm{R}}(q)\exp[iq(x-\tilde{x})]\\
&=i\sum_{\lambda=2,3}\int \frac{\dbar^3q}{\varepsilon_\lambda(\pmb{q})\omega_\lambda(\pmb{q})}\mathpzc{s}_{i,\lambda}^{\mathrm{R}}(\pmb{q})\mathpzc{s}_{j,\lambda}^{\mathrm{R}}(\pmb{q})\exp[i\pmb{q}\cdot(\pmb{x}-\tilde{\pmb{x}})]\sin[\omega_\lambda(t-\tilde{t})]
\end{split}
\end{equation}where   $\varepsilon_\lambda(\pmb{q})$ must be understood as on-shell evaluated  quantity, i.e.  $\varepsilon_\lambda(\pmb{q})\equiv\varepsilon_{\lambda}(q)\vert_{\mathpzc{z}_1=-f_\lambda(q_\perp^2)}$ with $\lambda=2,3$.  When $t$ equals $\tilde{t}$, the integral vanishes, which means that the commutator between the field operators also vanishes. The remaining  commutators  can be derived from the result displayed in Eq.~\eqref{locacommutativitynoncovariant}. For instance, by differentiating this expression with respect to $\tilde{t}$ and using the constitutive relation [see above Eq.~\eqref{dielectrictensor}], we obtain:
\begin{equation}\label{locacommutativitynoncovariant2}
\begin{split}
[\hat{a}_{\mathrm{tr},i}^{\mathrm{ren}}(x),\hat{\pi}_{\mathrm{tr},j}^{\mathrm{ren}}(\tilde{x})]&=i\sum_{\lambda=2,3}\int \dbar^3q  \,\mathpzc{s}_{i,\lambda}^{\mathrm{R}}(\pmb{q})\mathpzc{s}_{j,\lambda}^{\mathrm{L}}(\pmb{q}) e^{i\pmb{q}\cdot(\pmb{x}-\tilde{\pmb{x}})}\cos[\omega_\lambda(t-\tilde{t})],
\end{split}
\end{equation}where Eq.~\eqref{connectionbasies} has been utilized, and  $\pmb{\mathpzc{s}}_\lambda^{\mathrm{R,L}}(\pmb{q})\equiv \pmb{\mathpzc{s}}_\lambda^{\mathrm{R,L}}(q)\vert_{\mathpzc{z}_1=-f_\lambda(q_\perp^2)}$. Observe that  the equal-time commutation relation ($t=\tilde t$) that follows from the expression above can be written as
\begin{equation}\label{locacommutatividtynoncovariant2}
[\hat{a}_{\mathrm{tr},i}^{\mathrm{ren}}(\pmb{x},t),\hat{\pi}_{\mathrm{tr},j}^{\mathrm{ren}}(\tilde{\pmb{x}},t)]=i\mathbb{T}_{ij}(\pmb{x},\tilde{\pmb{x}}),
\end{equation} where the  expansion  of the transverse projector  in terms of biorthogonal bases [see Eq.~\eqref{unityresolutionbobasies}] has been used. The vanishing equal-time commutator of the momentum operators follows directly from Eq.~\eqref{locacommutativitynoncovariant2} by differentiating with respect to $t$ and subsequently setting $t=\tilde{t}$. We note that the path-integral procedure described above quantizes the electromagnetic field in a magnetized vacuum without invoking the canonical approach, in which  Dirac brackets are promoted to commutators and the classical fields are replaced by  operators. However,  the absence of a well-defined symplectic structure for the underlying nonlocal theory obstructs this procedure, rendering the path integral a powerful technique. 

\subsection{Residual vacuum symmetry and local commutativity\label{quanticoC}}

Traditionally,  Eq.~\eqref{locacommutativitynoncovariant}  provides the starting point  for analyzing the important requirement of local commutativity.  This requires local observables $\hat{O}_1(x)$ and $\hat{O}_2(\tilde{x})$ evaluated at spacelike-separated points $(x-\tilde{x})^2>0$ to commute, ensuring that measurements performed in spacelike-separated regions cannot causally influence one another.  As a result, local commutativity is  referred to as microcausality principle \cite{Dubovsky,Hartman,Paolo1,Paolo2}. In this subsection, we discuss the implications of the residual Lorentz symmetry for spacelike commutativity.

Previously, we have used  the pole structure of the dressed propagator and the residual symmetry group to establish  the dispersion relations [see Eq.~\eqref{DrelationMagvac}], and demanded  that the associated  group velocities satisfy   $\vert \mathpzc{v}_\lambda \vert <1$ so that  the dressed modes have no superluminal propagation. As a result,  the constraint given in  Eq.~\eqref{kappacausalityconstarint}  guarantees the causal propagation of wave packet centroids, but this requirement has to be  distinguished  from the stronger statement of exact local commutativity: $[\hat{O}_1(x),\hat{O}_2(\tilde{x})]=0$ for $(x-\tilde{x})^2>0$. Rather than providing an exhaustive analysis of  this subject, we show that the constraints that follow from causality and unitarity [see Eqs.~\eqref{kappacausalityconstarint} and \eqref{unitarityimplication}] generally fail to guarantee local commutativity: they ensure the vanishing of the commutator for one class of spacelike separations but are insufficient for another. To simplify the treatment, we will particularize the commutator above to the case in which only  electric fields are present. Upon defining  the invariants $\mathsf{w}_1\equiv \tau^2-r_\parallel^2$  and $\mathsf{w}_2\equiv r_\perp^2$ with $r_\perp=\vert \pmb{x}_\perp-\tilde{\pmb{x}}_\perp\vert$, $r_\parallel=\vert x_\parallel-\tilde{x}_\parallel\vert$, and $\tau=t-\tilde{t}$ we find
\begin{equation}\label{lcee}
\begin{split}
[\hat{e}_i^{\mathrm{ren}}(x),\hat{e}_j^{\mathrm{ren}}(\tilde{x})]&=\frac{B_iB_j}{B^2} \mathbb{F}_{\parallel\parallel}+\Big\{\frac{1}{r_\perp}\Big[\delta^{\perp}_{ij} -\frac{r_{\perp,i} r_{\perp,j}}{r_\perp^2}\Big]+\frac{r_{\perp,i} r_{\perp,j}}{r_\perp^2}\partial_{r_\perp} \Big\}\partial^2_{r_\parallel}\partial_{r_\perp}\mathbb{K}_2\\
&+\frac{\mathscr{F}_i^{\,\ell} \mathscr{F}_j^{\;k}}{B^2}\Big\{\frac{1}{r_\perp}\Big[\delta^{\perp}_{\ell k} -\frac{r_{\perp,\ell} r_{\perp,k}}{r_\perp^2}\Big]+\frac{r_{\perp,\ell} r_{\perp,k}}{r_\perp^2}\partial_{ r_\perp} \Big\}\partial^2_\tau\partial_{ r_\perp}\mathbb{K}_3\\
&+\Big[\frac{B_i}{B}\frac{r_{\perp,j}}{r_\perp}+\frac{B_j}{B}\frac{r_{\perp,i}}{r_\perp}\Big]\partial^2_{r_\parallel  r_\perp}\mathbb{F}_{2}.
\end{split}
\end{equation}The scalars  $\mathbb{F}_{\parallel\parallel}$, $\mathbb{F}_{\parallel\perp}$, and  $\mathbb{K}_\lambda$  with $\lambda=2,3$, are functions of the invariants $\mathsf{w}_1$ and $\mathsf{w}_2$. All of them can be expressed  in terms of the $1+1$-dimensional version of the Pauli-Jordan integral [see Eq.~(3.876.1) in Ref.~\cite{Gradshteyn}]:
\begin{equation}
\mathbb{I}_{1+1}^{(\lambda)}(q_\perp^2, \mathsf{w}_1)=\int_{-\infty}^\infty \dbar q_\parallel \frac{\sin(\omega_\lambda \tau)}{\omega_\lambda}\exp(i q_\parallel r_\parallel)=\frac{1}{2}\mathrm{sgn}(\tau)\Theta(\mathsf{w}_1)J_0(\sqrt{f_\lambda(q_\perp^2) \mathsf{w}_1}),\label{paulijordan}
\end{equation}where $\Theta(x)$ denotes the step function, whereas   $J_0(x)$ is   the  Bessel function of order zero  \cite{NIST}. Indeed, upon  adopting cylindrical integration variables,  the associated angular coordinate can be integrated out by  using the  integral representation of the Bessel function  $J_0(x)=\frac{1}{2\pi}\int_0^{2\pi}d\varphi \exp[ix\cos(\varphi)]$ and 
\begin{equation}
\begin{split}
&\mathbb{F}_{\parallel\parallel}(\mathsf{w}_1,\mathsf{w}_2)=-\frac{i}{2\pi} \int_0^\infty dq_\perp\,q_\perp^3\frac{\varepsilon_\perp(q_\perp^2)}{\varepsilon_{\parallel}(q_\perp^2)}J_0(q_\perp r_\perp) \mathbb{I}_{1+1}^{(2)}(q_\perp^2, \mathsf{w}_1),\\
& \mathbb{F}_{2}(\mathsf{w}_1,\mathsf{w}_2)=-\frac{i}{2\pi} \int_0^\infty\frac{dq_\perp}{\varepsilon_{\parallel}(q_\perp^2)}q_\perp J_0(q_\perp r_\perp)\mathbb{I}_{1+1}^{(2)}(q_\perp^2, \mathsf{w}_1),\\
&\mathbb{K}_\lambda(\mathsf{w}_1,\mathsf{w}_2)=-\frac{i}{2\pi}\int_0^\infty\frac{dq_\perp}{\varepsilon_{\perp}(q_\perp^2)}\frac{1}{q_\perp}J_0(q_\perp r_\perp) \mathbb{I}_{1+1}^{(\lambda)}(q_\perp^2, \mathsf{w}_1).
\end{split}
\end{equation} 

 We note that, for spacelike separations $(x-\tilde{x})^2=\mathsf{w}_2-\mathsf{w}_1>0$, the commutator in Eq.~\eqref{lcee}  behaves differently in the regions $\mathsf{w}_2>0>\mathsf{w}_1$ and $\mathsf{w}_2>\mathsf{w}_1>0$. In the former, the condition $0>\mathsf{w}_1$  defines the spacelike interval  relative to the residual subgroup $\rm SO(1,1)$.  In this case, the commutator in Eq.~\eqref{lcee} vanishes by virtue of the step-function support involved  within the Pauli-Jordan integral in Eq.~\eqref{paulijordan}.  
In the region $\mathsf{w}_2>\mathsf{w}_1>0$ the distance  relative to $\rm SO(1,1)$ is timelike ($\mathsf{w}_1>0$), and  the desired zero-value of Eq.~\eqref{lcee} is not  automatically guaranteed.  Requiring local commutativity to also hold  throughout this region  thus yields an additional set of functional constraints on the optical-tensor  and, consequently, on the  $\Pi_{\alpha\beta}$-eigenvalues. These can be readily derived by rewriting the commutator in the following form:
\begin{equation}\label{convenientcomee}
\begin{split}
[\hat{e}_i^{\mathrm{ren}}(x),\hat{e}_j^{\mathrm{ren}}(\tilde{x})]&=\mathbb{F}_{\parallel\parallel}\frac{B_iB_j}{B^2}+\mathbb{F}_{\perp\perp}\frac{r_{\perp,i} r_{\perp,j}}{r_\perp^2}\\ &+\mathbb{F}_{\mathsf{X}\mathsf{X}}\frac{(\pmb{r}_\perp\times \pmb{n}_\parallel)_i(\pmb{r}_\perp\times \pmb{n}_\parallel)_j}{r_\perp^2}+\Big(\partial^2_{r_\parallel r_\perp}\mathbb{F}_{2}\Big)\Big[\frac{B_i}{B}\frac{ r_{\perp,j}}{r_\perp}+\frac{B_j}{B}\frac{ r_{\perp,i}}{r_\perp}\Big],
\end{split}
\end{equation} where the form factors linked to the diagonal elements $\mathbb{F}_{\perp\perp}$ and $\mathbb{F}_{\mathsf{X}\mathsf{X}}$ are
\begin{equation}
\begin{split}
&\mathbb{F}_{\perp\perp}(\mathsf{w}_1,\mathsf{w}_2)=\partial_{r_\perp}^2\partial^2_{r_\parallel}\mathbb{K}_2(\mathsf{w}_1,\mathsf{w}_2)+\frac{1}{r_\perp}\partial_{r_\perp}\partial^2_\tau \mathbb{K}_3(\mathsf{w}_1,\mathsf{w}_2),\\
&\mathbb{F}_{\mathsf{X}\mathsf{X}}(\mathsf{w}_1,\mathsf{w}_2)\,=\partial_{r_\perp}^2\partial^2_\tau\,\mathbb{K}_3(\mathsf{w}_1,\mathsf{w}_2)+\frac{1}{r_\perp}\partial_{r_\perp}\partial^2_{r_\parallel}\mathbb{K}_2(\mathsf{w}_1,\mathsf{w}_2).
\end{split}
\end{equation} Given the linear independence of the tensor structures in Eq.~\eqref{convenientcomee}, the constraint is equivalent to requiring each associated scalar coefficient to vanish for  $\mathsf{w}_2>\mathsf{w}_1>0$, i.e., $\mathbb{F}_{\parallel\parallel}=0$, $\partial^2_{r_\parallel r_\perp}\mathbb{F}_{2}=0$,  $\mathbb{F}_{\perp\perp}=0$,  and $\mathbb{F}_{\mathsf{X}\mathsf{X}}=0$. The system of differential equations that follows from the last two conditions  can be brought to the form:
\begin{equation}
\begin{split}
& r_\perp\partial^2_{r_\parallel} \Big[\partial_{r_\perp}^2+\frac{1}{r_\perp}\partial_{r_\perp}-\frac{1}{r_\perp^2}\Big]\partial_{r_\perp}\mathbb{K}_2=0,\\
&r_\perp\partial^2_\tau\, \Big[\partial_{r_\perp}^2+\frac{1}{r_\perp}\partial_{r_\perp}-\frac{1}{r_\perp^2}\Big]\partial_{r_\perp}\mathbb{K}_3=0.
\end{split}
\end{equation}  Upon using the  identity $\partial_{r_\perp}J_0(q_\perp r_\perp)=-q_\perp J_1(q_\perp r_\perp)$ and the Bessel's differential equation $\Big[\partial_{r_\perp}^2+\frac{1}{r_\perp}\partial_{r_\perp}-\frac{1}{r_\perp^2}\Big]J_1(q_\perp r_\perp)=-q_\perp^2 J_1(q_\perp r_\perp)$, the first equation reduces to $\partial_{r_\parallel}[\partial_{r_\parallel r_\perp}^2\mathbb{F}_{2}]=0$. However, this result follows directly from the condition  $\partial^2_{r_\parallel r_\perp}\mathbb{F}_{2}=0$ imposed previously.  In contrast, the outcome resulting  from the second equation $\partial_{\tau}^2\partial_{ r_\perp}\mathbb{F}_{3}(\mathsf{w}_1,\mathsf{w}_2)=0$ for $\mathsf{w}_2>\mathsf{w}_1>0$ has to be considered as a legit functional  constraint with
\begin{equation}\label{F3fgg}
\mathbb{F}_3(\mathsf{w}_1,\mathsf{w}_2)=-\frac{i}{2\pi}\int_0^\infty \frac{dq_\perp}{\varepsilon_\perp(q_\perp^2)} q_\perp J_0(q_\perp r_\perp)\mathbb{I}_{1+1}^{(3)}(q_\perp^2,\mathsf{w}_1).
\end{equation}

The derived set of  constraints  must be supplemented by those obtained by imposing local commutativity on the  magnetic-magnetic and electric-magnetic field commutators. We leave the analysis of these additional conditions aside and focus  instead on  those  derived above by investigating first the integrand of Eq.~\eqref{F3fgg}. Observe that  Eq.~\eqref{causalimplication}, and the expression for $\varepsilon^{-1}(q_\perp^2)$ in Eq.~\eqref{unitarityimplication},  prevents additional poles in the integrand of $\mathbb{F}_3(\mathsf{w}_1,\mathsf{w}_2)$ beyond the degenerate point $q_\perp=0$, where the condition in Eq.~\eqref{degeneracycase} holds and the physical excitations satisfy $\mathpzc{z}_1=0$.  In this  regime,  $\Pi_{\alpha\beta}$ is accurately  described  by the effective Lagrangian \(\mathfrak{L}(\mathfrak{F},\mathfrak{G})\), yielding \(\varepsilon_\perp(q_\perp^2)\to\varepsilon_\perp(0)=1-\mathfrak{L}_\mathfrak{F}\),  {\it cf.}\/ Eqs.~\eqref{degenartunitrait} and \eqref{degenartunitrait2},
which indicates  that  the apparent singularity at $q_\perp=0$ is removable and does not signal a pole generated by a zero of  the equation $\varepsilon_{\perp}(q_\perp^2)=0$. Likewise, the expression for $\varepsilon^{-1}_\parallel(q_\perp^2)$ in the last line of Eq.~\eqref{unitarityimplication}, together with the upper  bound  on  $\varkappa_\lambda(f_\lambda,q_\perp^2)$ in Eq.~\eqref{causalimplication}, implies that $q_\perp=0$ is a potential singular point in $\mathbb{F}_2(\mathsf{w}_1,\mathsf{w}_2)$. However, in this limit,  $f_2(q_\perp^2)=q_\perp^2\varepsilon_\perp(0)/\varepsilon_\parallel(0)$  with $\varepsilon_\parallel(0)=1-\mathfrak{L}_{\mathfrak{F}}+2\mathfrak{F}\mathfrak{L}_{\mathfrak{GG}}>0$, meaning that the apparent singularity at $q_\perp=0$ is also removable.\footnote{{A  singularity due to the condition $\varkappa_2(f_2,q_\perp^2)=\varkappa_1(f_2,q_\perp^2)$ is discarded since it  would imply that mode~1 can be active together with mode 2 and 3 for  $q_\perp\neq0$.}} Noteworthy,  in the infrared  limit [$q\to0$], the closure relation of the  Bessel-functions  $\int_0^\infty dx\, x J_\nu(ax)J_\nu(b x)=a^{-1}\delta(a-b)$ allows us to perform the $q_\perp$ integrals. Indeed,
\begin{equation}
\begin{split}
&\mathbb{F}_{\parallel\parallel}(\mathsf{w}_1,\mathsf{w}_2)=\frac{-i}{2\pi r_\perp}\mathrm{sgn}(\tau)\Theta(\mathsf{w}_1)\Big[1+r_\perp\partial_{r_\perp}\Big]\partial_{r_\perp} \delta\Big(\mathsf{w}_1-\mathsf{w}_2/\xi_2^2 \Big),\\
& \partial_{r_\parallel}\mathbb{F}_{2}(\mathsf{w}_1,\mathsf{w}_2) =\frac{i}{\pi}r_\parallel  \varepsilon_\perp^{-1} (0)\mathrm{sgn}(\tau)\Bigg[\Theta(\mathsf{w}_1) \delta'\Big(\mathsf{w}_1-\mathsf{w}_2/\xi_2^2 \Big)+\delta(\mathsf{w}_1) \delta\Big(\mathsf{w}_1-\mathsf{w}_2/\xi_2 ^2\Big)\Bigg],\\
& \partial_\tau\mathbb{F}_{3}(\mathsf{w}_1,\mathsf{w}_2) =-\frac{i}{\pi}\tau \mu_\parallel(0) \mathrm{sgn}(\tau)\Bigg[\Theta(\mathsf{w}_1)\delta'\Big(\mathsf{w}_1-\mathsf{w}_2/\xi_3^2\Big)+\delta(\mathsf{w}_1)\delta\Big(\mathsf{w}_1-\mathsf{w}_2/ \xi_3^2\Big)\Bigg].
\end{split}
\end{equation} Here, $\xi_2^2=\varepsilon_\perp(0)/\varepsilon_\parallel(0)$, $\xi_3^2=\mu_\perp(0)/\mu_\parallel(0)$, and $\delta'(x)=d\delta(x)/dx$. While the constraints are $\partial_{r_\parallel}^2\partial_{r_\perp}\mathbb{F}_2=0$ and $\partial_\tau^2\partial_{r_\perp}\mathbb{F}_3=0$, the distributional supports can be read off directly from the expressions above, since differentiation does not enlarge the support of a distribution, $\operatorname{supp}(\partial_x T)\subseteq\operatorname{supp}(T)$. For $\mathsf{w}_2=r_\perp^2>0$ , the expressions above exhibit  distinct mode-dependent characteristic cones, $\tau^2=r_\parallel^2+r_\perp^2/\xi_\lambda^2$, on which the corresponding contributions are distributionally supported. Their transverse cross-sections are elliptical, with radii determined by $\xi_2$ and $\xi_3$, respectively. We note that for fixed $\tau$ and $r_\parallel$, i.e. for  $\mathsf{w}_1>0$, both cones lie on or inside the Minkowski light cone, $\tau^2=r_\parallel^2+r_\perp^2$, provided 
\begin{equation}
0<\xi_\lambda\leq1,
\end{equation} which  agrees  with Eq.~\eqref{constraintfromcausality}. Conversely, if  $\mathsf{w}_2=r_\perp^2=0$, we find that  $\mathbb{F}_{\parallel\parallel}(\mathsf{w}_1,0)=0$, and the  nontrivial support $\mathsf{w}_1=\tau^2-r_\parallel^2=0$ arises from the last terms of  $\partial_{\tau}\mathbb{F}_{3} (\mathsf{w}_1,0)$ and $\partial_{r_\parallel}\mathbb{F}_{2}(\mathsf{w}_1,0)$. This matching  of their distributional supports is not merely a coincidence but  a manifestation of  the degeneracy given in Eq.~\eqref{degeneracycase}.

\subsection{Quasiparticle approach and  local-in-time approximation \label{quanticoD}}

We further examine the phenomenological implications of   {the} rescaling induced by wave-function renormalization factors. The unitarity condition in Eq.~\eqref{residueggkspa} sets the normalization $(\pmb{\psi}_{\pmb{q},\lambda},\pmb{\psi}_{\bar{\pmb{q}},\bar{\lambda}})=i\int d^3x\,\pmb{\psi}_{\pmb{q},\lambda}^\dagger(x)\cdot\overleftrightarrow{\partial_0}\pmb{\psi}_{\bar{\pmb{q}},\bar{\lambda}}(x)={-(2\pi)^3\delta^3(q-\bar{q})}\delta_{\lambda\bar{\lambda}} \mathrm{Res}\,\mathbb{D}_\lambda^{\mathrm{R}}(q)\vert_{q_0^2=\omega_\lambda^2}$  for the dressed photon wave functions in the anisotropic Coulomb gauge\footnote{As usual,  $\pmb{\psi}_{\pmb{q},\lambda}^\dagger\cdot\overleftrightarrow{\partial_0}\pmb{\psi}_{\bar{\pmb{q}},\bar{\lambda}}\equiv\pmb{\psi}_{\pmb{q},\lambda}^\dagger\cdot \partial_0\pmb{\psi}_{\bar{\pmb{q}},\bar{\lambda}}-[\partial_0\pmb{\psi}_{\pmb{q},\lambda}^\dagger]\cdot\pmb{\psi}_{\bar{\pmb{q}},\bar{\lambda}}$. }
\begin{equation}\label{renormalizedphotonwavefunction}
\pmb{\psi}_{\pmb{q},\lambda}(x)=\frac{\pmb{\mathpzc{s}}_\lambda^{\mathrm{R}}(\pmb{q})}{\sqrt{2\omega_\lambda(\pmb{q}) \varepsilon_{\lambda}(\pmb{q})}}e^{-i\omega_\lambda(\pmb{q}) t+i\pmb{q}\cdot\pmb{x}}.
\end{equation}{These wave functions} define the normal mode expansions of the renormalized  field and momentum  operators 
\begin{equation}
\begin{split}\label{fieldandmomentum}
&\hat{\pmb{a}}_{\mathrm{tr}}^{\mathrm{ren}}(x)=\sum_{\lambda}\int \dbar^3q\big\{\hat{c}_{\pmb{q},\lambda} \pmb{\psi}_{\pmb{q},\lambda}(x)+\hat{c}^\dagger_{\pmb{q},\lambda} \pmb{\psi}_{\pmb{q},\lambda}^\dagger(x)\big\},\\
&\hat{\pi}_{\mathrm{tr},i}^{\mathrm{ren}}(x)=-i\sum_{\lambda}\int \dbar^3q\,\omega_{\lambda}(\pmb{q}) [\mathbb{T}^{\mathrm{T}}\varepsilon\mathbb{T}]_{ij}(\pmb{q})\big\{\hat{c}_{\pmb{q},\lambda}\psi^j_{\pmb{q},\lambda}(x)-\hat{c}^\dagger_{\pmb{q},\lambda}  \psi_{\pmb{q},\lambda}^{\dagger j}(x)\big\}.
\end{split}
\end{equation}These decompositions are valid in the present case, because the modified Maxwell equations remain linear.   Observe that, within $\pmb{\psi}_{\pmb{q},\lambda}(x)$, the superscript  $\mathrm{R}$   refers to  the right polarization basis introduced in Sec.~\ref{projectorsandleftrightbases}. Although the derivation of $\hat{\pmb{\pi}}_{\mathrm{tr}}^{\mathrm{ren}}(x)$  employs the constitutive relation given above  Eq.~\eqref{dielectrictensor}, {and thus the dielectric tensor in Eq.~\eqref{dielectrictensor}}, the quantity that ultimately appears is  the corresponding  ``on-shell'' {transverse} dielectric tensor:
{\begin{equation}\label{on-sheldtensor}
\begin{split}
& [\mathbb{T}^{\mathrm{T}}\varepsilon\mathbb{T}]_{ij}(\pmb{q})=\sum_{\lambda^\prime,\lambda^{\prime\prime}}\varepsilon_{\lambda^\prime\lambda^{\prime\prime}}^{\mathrm{R}}(q)\mathpzc{s}_{i,\lambda^\prime}^{\mathrm{L}}(q)\mathpzc{s}_{j,\lambda^{\prime\prime}}^{\mathrm{L}}(q)\Big\vert_{q_0^2=\omega_\lambda^2}
\end{split}
\end{equation} with $\varepsilon_{\lambda^\prime\lambda^{\prime\prime}}^{\mathrm{R}}(q)=\varepsilon_{\mathrm{eff}}(q)\delta_{\lambda^\prime\lambda^{\prime\prime}}\delta_{\lambda^{\prime\prime}2}+\varepsilon_{\perp}(q)\delta_{\lambda^\prime\lambda^{\prime\prime}}\delta_{\lambda^{\prime\prime}3}$ [see Eq.~\eqref{2Despilons} in App.~\ref{AppA}]. The origin of this feature is rooted into the relation $(\mathbb{T}^{\mathrm{T}}\varepsilon\mathbb{T})_{ij}(q) \hat{a}_j^{\mathrm{tr}}(q)=\varepsilon_{ij}(q)\hat{a}_j^{\mathrm{tr}}(q)$}. Notice that, within the transparency region, the propagating modes are stable  and  free of damping thereby enabling  the introduction of   second-quantization operators: 
\begin{equation}
\begin{split}
&\hat{c}_{\pmb{q},\lambda}=i\int d^3x\,\psi^{*i}_{\pmb{q},\lambda}(t,\pmb{x})\Bigg[\hat{\pi}^{\mathrm{ren}}_{\mathrm{tr},i}(t,\pmb{x})-i\omega_\lambda(\pmb{q})\int d^3x^\prime\,\varepsilon_{ij}(\pmb{x},\pmb{x}^\prime)\hat{a}^{\mathrm{ren}}_{\mathrm{tr},j}(t,\pmb{x}^\prime)\Bigg],\\
&\hat{c}_{\pmb{q},\lambda}^\dagger=-i\int d^3x\,\psi^i_{\pmb{q},\lambda}(t,\pmb{x})\Bigg[\hat{\pi}^{\mathrm{ren}}_{\mathrm{tr},i}(t,\pmb{x})+i\omega_\lambda(\pmb{q})\int d^3x^\prime\,\varepsilon_{ij}(\pmb{x},\pmb{x}^\prime)\hat{a}^{\mathrm{ren}}_{\mathrm{tr},j}(t,\pmb{x}^\prime)\Bigg],
\end{split}
\end{equation} that satisfy  bosonic commutation relations 
\begin{equation}
\begin{split}
&[\hat{c}_{\pmb{q},\lambda},\hat{c}_{\bar{\pmb{q}},\bar{\lambda}}^\dagger]=(2\pi)^{\mathsf{3}}\delta^{\mathsf{3}}(q-\bar{q})\delta_{\lambda\bar{\lambda}},\qquad[\hat{c}_{\pmb{q},\lambda},\hat{c}_{\bar{\pmb{q}},\bar{\lambda}}]=[\hat{c}_{\pmb{q},\lambda}^\dagger,\hat{c}_{\bar{\pmb{q}},\bar{\lambda}}^\dagger]=0
\end{split}
\end{equation} compatible with  those commutator relations between field and canonical momentum set previously. Here,  $\hat{c}_{\pmb{q},\lambda}$ annihilates the ground state of the theory, i.e  $\hat{c}_{\pmb{q},\lambda}\vert\mathrm{VAC}\rangle=0$, whose  existence is guaranteed because the  Hamiltonian operator  acquires the canonical form
\begin{equation}
\hat{H}_{\mathrm{ph}}=\sum_{\lambda=2,3}\int \dbar^3q\,\omega_\lambda(\pmb{q})\,{\Big[\hat{c}_{\pmb{q},\lambda}^\dagger \hat{c}_{\pmb{q},\lambda}+\frac{1}{2}\Big]}
\end{equation}once the Heisenberg operators in Eq.~\eqref{fieldandmomentum} are inserted into the quantized version of the expression above  Eq.~\eqref{LagrangianFullFreq}. One readily verifies that the choice of statistics  ensures the stability of the system, as $\langle \pmb{\Psi}\vert\hat{H}_{\mathrm{ph}}\vert \pmb{\Psi}\rangle \geq0$.    Noteworthy, the time independence of the physical Hamiltonian is not solely a consequence  of the equations of motion; even on-shell, the Hamiltonian remains intrinsically nonlocal due to its dependence on the  optical tensors [see Eq.~\eqref{nonlocalviolationEC}].  

 The result $d\hat{H}_{\mathrm{ph}}/dt=0$  indicates that energy conservation is an emergent property of the quasiparticle approximation, which arises only after projecting onto the physical quasiparticle poles of the propagator and carrying out the momentum-dependent wavefunction renormalization program.  In fact, Eqs.~\eqref{CoulombprogagtorREn} and \eqref{covariantprogatorREn} reveal that this procedure isolates the long-lived propagating modes and  establishes a quasiparticle regime in which the nonlocal  kernel becomes effectively local in time, and  quantum vacuum fluctuations act as static dressing  that renormalizes the Hamiltonian spectrum.    Noteworthy,  the nonlocality in space does not entail dissipation; instead, it is fully represented by a frequency-dependent response, and a unitary time-evolution operator exists $\hat{U}(t,t_0)=\exp[-i\hat{H}_{\mathrm{ph}}(t-t_0)]$, implementing time translations on the Hilbert space. Moreover,  the density matrix [see Eq.~\eqref{densitymatrixnormalized}] retains the standard form 
$\hat{\rho}(B,T)=\exp(-\beta\hat{H}_{\mathrm{ph}})/\mathrm{Tr}\exp(-\beta\hat{H}_{\mathrm{ph}})$, indicating that the system of  ``transparent''  thermal photons behaves like an ideal gas of   bosonic quasiparticles. 

{The controlled-pole expansion provides the basis for constructing a local-in-time approximation to the effective action   restricted to the physical transverse fields. We begin by   expanding the bilinear term in Eq.~\eqref{sourcedeffectiveaction} around the dispersion surfaces $q_0^2=\omega_{\lambda}^2$ with $\lambda=2,3$. Upon performing the corresponding renormalization program, we end up with
\begin{equation}
\begin{split}
\Gamma_{\mathrm{eff}}[\pmb{a}_{\mathrm{tr}}]=\frac{1}{2}\int \dbar^4 q\, a_{i,\mathrm{tr}}^{\rm ren}(q)\tilde{\mathbb{K}}_{ij}^{\mathrm{tr}}(q) a_{j,\mathrm{tr}}^{\rm ren}(-q)\quad \mathrm{with}\quad \tilde{\mathbb{K}}_{ij}^{\mathrm{tr}}=q_0^2\tilde{\varepsilon}_{ij}(\pmb{q})-(\mathbb{T}^{\mathrm{T}}\mathsf{m}^2\mathbb{T})_{ij}(\pmb{q}).
\end{split}
\end{equation}Here, $\tilde{\varepsilon}_{ij}(\pmb{q})=\sum_{\lambda=2,3}\varepsilon_\lambda(\pmb{q})\mathpzc{s}_{i,\lambda}^{\mathrm{L}}(\pmb{q})\mathpzc{s}_{j,\lambda}^{\mathrm{L}}(\pmb{q})$  is the ``on-shell'' evaluated dielectric tensor that acts on the transverse space, whereas 
\begin{equation}\label{pitsfh}
(\mathbb{T}^{\mathrm{T}}\mathsf{m}^2\mathbb{T})_{ij}(\pmb{q})=\sum_{\lambda}\omega_{\lambda}(\pmb{q})^2\varepsilon_\lambda(\pmb{q})\mathpzc{s}_{i,\lambda}^{\mathrm{L}}(\pmb{q})\mathpzc{s}_{j,\lambda}^{\mathrm{L}}(\pmb{q}). 
\end{equation}We express the above result in terms of an ``on-shell'' susceptibility tensor,   $\tilde{\mu}_{ij}^{-1}(\pmb{q})$, in analogy with the general relation given below Eq.~\eqref{trasnversekernel}, i.e., 
 \begin{equation}\label{dkdfsdfnsd}
 (\mathbb{T}^{\mathrm{T}}\mathsf{m}^2\mathbb{T})_{ij}(\pmb{q})=\tilde{\mu}_{kn}^{-1}(\pmb{q})\epsilon_{kli}\epsilon_{nmj}q_lq_m.
 \end{equation}}
 
{The establishment of $\tilde{\mu}_{ij}^{-1}(\pmb{q})$ simplifies significantly upon expanding $\tilde{\mu}_{ij}^{-1}(\pmb{q})$ in the L-basis:
\begin{equation}
\tilde{\mu}_{ij}^{-1}(\pmb{q})=\sum_{\lambda,\tilde{\lambda}=1}^3\tilde{\mu}_{\lambda\tilde{\lambda}}^{-1}(\pmb{q})\mathpzc{s}_{i,\lambda}^{\mathrm{L}}(\pmb{q})\mathpzc{s}_{j,\tilde{\lambda}}^{\mathrm{L}}(\pmb{q}).
\end{equation} This is because the  longitudinal contributions $\pmb{\mathpzc{s}}_1^{\rm L}\propto \pmb{q}$ are projected out by the Levi-Civita tensor involved in  Eq.~\eqref{dkdfsdfnsd}, i.e., $\tilde{\mu}_{1\lambda}^{-1}=\tilde{\mu}_{\lambda1}^{-1}=0$,  while those corresponding to transverse modes obey
\begin{equation}
\tilde{\mu}_{\lambda\tilde{\lambda}}^{-1}(\pmb{q})=\frac{(\mathbb{T}^{\rm T}\mathsf{m}^2\mathbb{T})_{ij}(\pmb{q})}{(\pmb{q}^2)^2}[\pmb{q}\times\pmb{\mathpzc{s}}_{\lambda}^{\mathrm{L}}(\pmb{q})]_i[\pmb{q}\times\pmb{\mathpzc{s}}_{\tilde{\lambda}}^{\mathrm{L}}(\pmb{q})]_j.
\end{equation}The  substitution of  Eq.~\eqref{pitsfh} into this relation reveals that only the diagonal elements  
\begin{equation}\label{eq88aap}
\begin{split}
\tilde{\mu}_{22}^{-1}(\pmb{q})\equiv  \frac{\omega_2^2 \omega_3^2}{(\pmb{q}^2)^2}&\frac{\varepsilon_\perp(-f_3,q_\perp^2)}{\varepsilon_\perp(-f_2,q_\perp^2)}\varepsilon_{\mathrm{eff}}(-f_2,q_\perp^2),\qquad \tilde{\mu}_{33}^{-1}(\pmb{q})\equiv\varepsilon_\perp(-f_2,q_\perp^2)
\end{split}
\end{equation}are nonvanishing [$\tilde{\mu}_{23}^{-1}=\tilde{\mu}_{32}^{-1}=0$]. It is worth emphasizing that, while both dielectric functions, $\varepsilon_\perp(-f_2,q_\perp^2)$ and  $\varepsilon_\perp(-f_3, q_\perp^2)$, are functions of \(q_\perp^2\) alone, they exhibit different functional dependences on this variable. This difference is a characteristic feature of the nonlocal description and is absent in the infrared approximation  given  by  the effective Lagrangian $\mathfrak{L}(\mathfrak{F},\mathfrak{G})$, in which the two functions become identical, i.e.,  $\lim_{q_\perp\to0}\varepsilon_\perp(-f_2,q_\perp^2)=\varepsilon_\perp(-f_3, q_\perp^2)=1-\mathfrak{L}_{\mathfrak{F}}$ [read comment below Eq.~\eqref{continuittycons}]. Remarkably, unlike the general optical tensors defined in   Eqs.~\eqref{dielectrictensor} and \eqref{susceptibilitytensor}, the configuration-space counterparts of $\tilde{\varepsilon}_{ij}(\pmb{q})$ and $\tilde{\mu}_{ij}^{-1}(\pmb{q})$, collectively denoted by $\tilde{\mathcal{W}}_{ij}(x,x^\prime)$, are local in time:
\begin{equation}
\begin{split}
&\tilde{\mathcal{W}}_{ij}(x,x^\prime)=\int \dbar^4q\,\tilde{\mathcal{W}}_{ij}(\pmb{q})e^{-iq(x-x^\prime)}=\delta(t-t^\prime)\tilde{\mathcal{W}}_{ij}(\pmb{x},\pmb{x}^\prime)\\
&\tilde{\mathcal{W}}_{ij}(\pmb{x},\pmb{x}^\prime)=\frac{1}{4\pi^2}\int_{-\infty}^\infty dq_\parallel\int_0^\infty d q_\perp q_\perp J_0(q_\perp\vert \pmb{x}_\perp-\pmb{x}_\perp'\vert)\tilde{\mathcal{W}}_{ij}(\pmb{q})e^{-i q_\parallel (x_\parallel-x_\parallel^\prime)},
\end{split}
\end{equation}  while remaining spatially nonlocal. } Observe that the describe local-in-time approximation of the optical tensors, when applied to Eq.~\eqref{nonlocalviolationEC}, yields a quantum-vacuum analogue of Poynting's theorem in dielectrics, i.e. $\pmb{\nabla}\cdot(\pmb{e}\times\pmb{h})=-\pmb{e}\cdot\partial \pmb{d}/\partial t-\pmb{h}\cdot\partial \pmb{b}/\partial t $, and   promotes the following effective  local-in-time Lagrangian
\begin{equation}\label{localintimeefflagrag}
\begin{split}
\mathcal{L}_{\mathrm{eff}}&=\frac{1}{2}\int_{\pmb{x}, \pmb{x}^\prime}\Big[e_i^{\mathrm{ren}}(t,\pmb{x})\tilde{\varepsilon}_{ij}(\pmb{x},\pmb{x}^\prime)e_i^{\mathrm{ren}}(t,\pmb{x}^\prime)-b_i^{\mathrm{ren}}(t,\pmb{x})\tilde{\mu}_{ij}^{-1}(\pmb{x},\pmb{x}^\prime)b_i^{\mathrm{ren}}(t,\pmb{x}^\prime)\Big],
\end{split}
\end{equation} which  remains nonlocal in space.  Unlike the original formulation, Eq.~\eqref{localintimeefflagrag} allows the introduction of Poisson and Dirac brackets, thereby enabling a canonical quantization of small-amplitude electromagnetic waves following a traditional path. 

\section{Features of thermal radiation in strong magnetic fields \label{MBBSEc}}

{In this section, we exploit  the results of the three previous sections and some  fundamental constraints to establish relevant properties  of the photons dispersion relations. We show that causality, transparency, and monotonicity imply that, for photon propagation transverse to the external field, the dispersion law can flatten in the large-momentum regime, approaching the first pair-production threshold. We argue that this behavior gives rise to a singularity in the  DOS, with corresponding modifications to the blackbody spectrum. We further demonstrate that these nonperturbative features persist at one loop in the vacuum polarization tensor.  
Moreover,  we show that accounting for the coherence of the background field regularizes the singularity.  As an application we  discuss the implications of our findings in an astrophysical setting.

\subsection{Causality, transparency, and monotonicity leading to spectral  singularities \label{quanticoNONP}} 
Imposing unitarity on the covariant propagator [see  Eq.~\eqref{diagonalpropagator1}] yields  \cite{ShabadLangrangian}
\begin{equation}\label{generalunitarityrelation}
1-\partial \varkappa_\lambda/\partial\mathpzc{z}_1\vert_{\mathpzc{z}_1=-f_\lambda}\geq0.
\end{equation}For a regular dispersion branch described by the implicit-function theorem as required for setting Eq.~\eqref{DrelationMagvac}, we further require the inequality to be strict.  On the other hand,   the slope of the  function $f_\lambda(q_\perp^2)$ on the dispersion surface [$\mathpzc{z}_1=-f_\lambda$] can be written  as 
\begin{equation}\label{fslope}
\frac{df_\lambda}{dq_\perp^2}=\frac{1-\partial \varkappa_\lambda/\partial q_\perp^2}{1-\partial \varkappa_\lambda/\partial\mathpzc{z}_1}\Bigg\vert_{\mathpzc{z}_1=-f_\lambda}.
\end{equation}It then follows that the sign of the slope of $f_\lambda(q_\perp^2)$ is determined entirely by the sign of $1-\partial \varkappa_\lambda/\partial q_\perp^2\vert_{\mathpzc{z}_1=-f_\lambda}$ because the  unitarity  condition in Eq.~\eqref{generalunitarityrelation}   ensures that the denominator in Eq.~\eqref{fslope} is positive. However,  a priori, no fundamental principle requires this quantity in the numerator to have a definite sign.  In the infrared regime, where the theory approaches its local limit, it has been shown that $1-\partial \varkappa_\lambda/\partial q_\perp^2\geq0$    \cite{ShabadLangrangian}.  Consequently, the dispersion function is monotonically nondecreasing in this regime $
f_\lambda'(q_\perp^2)=df_\lambda(q_\perp^2)/dq_\perp^2\geq0$. However, this property is not guaranteed throughout the transparent domain. In particular, near the threshold, $f_\lambda(q_\perp^2)$ may exhibit a local maximum followed by a local minimum, giving rise to a roton-like dispersion profile reminiscent of that found in superfluid ${}^4\mathrm{He}$ \cite{Landau,leggett,Glyde}.

While more general dispersion profiles are in principle possible we will focus on the simplest and most natural case  in which $f_\lambda(q_\perp^2)$  is monotonically increasing throughout the transparent branch.   To this end,  we first note that  the  causality constraint---as written  above Eq.~\eqref{kappacausalityconstarint}---together with the transparency condition $f_\lambda(q_\perp^2)<4m^2$ yield
\begin{equation}
\left\vert f_\lambda'(q_\perp^2)\right\vert<\frac{2m}{q_\perp}.
\end{equation}Thus, if the branch admits  arbitrarily large $q_\perp$, and  $f_\lambda (q_\perp^2)$ increases monotonically, i.e. $1-\partial \varkappa_\lambda/\partial q_\perp^2\vert_{\mathpzc{z}_1=-f_\lambda}>0$, its slope necessarily vanishes asymptotically. Accordingly, $f_\lambda(q_\perp^2)$ approaches a finite asymptotic value that may lie arbitrarily close to the pair-production threshold, provided that $f_\lambda(q_\perp^2)\in[0,4m^2)$ throughout the transparent branch. In such a case, the dispersion function $f_\lambda(q_\perp^2)$ gradually flattens as $q_\perp\to\infty$, approaching the threshold asymptotically. Certainly in such circumstances, the interaction between photons and nearly on-shell vacuum fluctuations  is not perturbative,  which may be  expected to arise in the strong-field regime $B\gg B_{\rm cr}$, where nonlinear  effects become increasingly important.   Alternatively,   $f_\lambda(q_\perp^2)$ may  reach the pair-production threshold at a finite transverse momentum $\tilde{q}_\perp$ with $f_\lambda(\tilde{q}_\perp^2)=4m^2$. At this point, the transparent photon branch terminates, and its continuation beyond threshold is no longer described by the stable, transparent photon mode considered here. In contrast to the former  possibility, the latter monotonic behavior may occur either when  $B\gg B_{\rm cr}$ or $B\ll B_{\rm cr}$. 

The  hypothesis of monotonicity for $f_\lambda(q_\perp^2)$ is particularly appealing, as it is consistent with the qualitative trend found in explicit one-loop calculations of the vacuum polarization tensor in a constant magnetic field \cite{ShabadLett,Shabad,Witte,ShabadJETP}  [see also next section]. An immediate consequence of this conjecture is that $\varkappa_\lambda$ might diverge within an  unbounded dispersion branch:
 \begin{equation}
 \lim_{q_\perp^2\to\infty}\varkappa_\lambda(f_\lambda(q_\perp^2),q_\perp^2)=\infty.
 \end{equation} This follows directly from the dispersion equation, $q^2=\varkappa_\lambda(\mathpzc{z}_1,q_\perp^2)$, evaluated on the dispersion surface. Moreover, it ensures that the corresponding dispersion relations  $\omega_\lambda(\vert \pmb{ q}\vert )$ are invertible and  allows the DOS  for a single photon mode to be written as a function of the photon energy
\begin{equation}\label{DOS}
g_\lambda(\omega,B)=\frac{V}{4\pi^2}\omega^2\int_0^{\pi}d\theta\frac{\mathpzc{n}_\lambda^2(\omega,\theta,B)\sin\theta}{\vert \mathpzc{v}_{\pmb{q},\lambda}(\omega,\theta,B)\vert}.
\end{equation}Here, $\mathpzc{n}_\lambda(\omega,\theta,B)=\vert\pmb{q}\vert/\omega$ denotes the refractive index of mode $\lambda$, while $\vert\mathpzc{v}_{\pmb{q},\lambda}\vert^{-1}$ accounts for the Jacobian associated with changing the radial integration variable from $\vert\pmb{q}\vert$ to $\omega$. The $\omega$, $\theta$, and $B$ dependence of both quantities is understood through the inverse dispersion relation $\vert \pmb{q}\vert(\omega,\theta,B)$. The factor $\vert\mathpzc{v}_{\pmb q,\lambda}\vert^{-1}$ appearing in Eq.~\eqref{DOS} becomes particularly relevant when the dispersion relation flattens, as discussed above. Indeed, the radial component of the group velocity   $\mathpzc{v}_{\pmb{q},\lambda}=\mathpzc{v}_{\perp,\lambda}\sin\theta+\mathpzc{v}_{\parallel,\lambda}\cos\theta$  can be expressed in terms of its components parallel and perpendicular to $\pmb B$:
\begin{equation}\label{connectiongroupvelocoizy}
\begin{split}
\mathpzc{v}_{\parallel,\lambda}=\frac{\partial\omega_\lambda}{\partial q_\parallel} =\frac{q_\parallel}{\omega_\lambda},
\qquad
\mathpzc{v}_{\perp,\lambda} =\left|\frac{\partial\omega_\lambda}{\partial q_\perp}\right| =\frac{q_\perp}{\omega_\lambda}\left\vert\frac{d f_\lambda}{d q_\perp^2}\right\vert.
\end{split}
\end{equation}In the limit of  $\theta\to\pi/2$,   $\mathpzc{v}_{\pmb q,\lambda}\to\mathpzc{v}_{\perp,\lambda}$, and since   $\mathpzc{v}_{\perp,\lambda}\to0$ as $\omega\to 2m^-$, the factor $\vert\mathpzc{v}_{\pmb q,\lambda}\vert^{-1}$ may become singular, potentially producing a van Hove singularity in the DOS, analogous to those encountered in condensed-matter systems  \cite{vanHove}. As a result, one can anticipate the  internal energy density $\mathpzc U \equiv \frac{1}{V}\frac{\partial(\beta\Omega)}{\partial\beta}=\sum_\lambda\mathpzc U_\lambda$ may depart significantly from the conventional $T^4$ scaling for suitable combinations of $T$ and $B$. This departure reflects the modification of the blackbody spectrum  $u(B,T,\nu)=\sum_{\lambda} u_\lambda(B,T,\nu)$ with $u_\lambda= d\mathpzc{U}_\lambda/d\nu$ induced by the DOS. Indeed, for each mode
\begin{equation}\label{MPRL0}
u_\lambda(B,T,\nu)=u_\lambda^{\mathrm{st}}+u_\lambda^{\Lambda}.
\end{equation}Here, the statistical contribution that follows from Eq.~\eqref{StatFreeEnergy} 
\begin{equation}\label{MPRL}
u_\lambda^{\mathrm{st}}=\frac{1}{V}\frac{4\pi^2\nu\,  g_\lambda(\nu,B)}{\exp(2\pi\nu/T)-1}=\frac{4\pi^2\nu^3}{\exp(2\pi\nu/T)-1}\int_0^\pi d\theta\,\frac{\mathpzc{n}_\lambda^2\sin\theta}{\vert \mathpzc{v}_{\pmb{q},\lambda}\vert}
\end{equation}} closely resembles Planck's radiation law for dispersive anisotropic media \cite{Cole,Mercier,Eric}. This is not accidental: the partition function $\mathpzc{Z}$ is a gauge invariant object and results based on the anisotropic Coulomb  gauge rely only on the existence of $\varepsilon_{ij}(q)$ and $\mu^{-1}_{ij}(q)$, together with the identification of  $\pmb{n}_\parallel=\pmb{B}/B$ as an optical axis. This observation suggests that our results may, in principle, be applicable to other external field configurations---including electric-like ones---that exhibit the properties of uniaxial, non-absorptive media, once the relation between the optical tensors and the polarization tensor is established. These relations were obtained by one of the authors in Ref.~\cite{Villalba-Chavez:2012pmx}. However, this possibility is restricted to external electric fields below the critical scale $E_{\mathrm{cr}}=1.3\times10^{16}\,\mathrm{V/cm}$, where spontaneous electron-positron pair production is strongly suppressed. {Within this regime, a quasistationary description of the vacuum remains applicable. Nevertheless, we do not expect an analogous asymptotic bending of the photon dispersion curves, which, in the magnetic case considered here, is expected to emerge from the strong-field dynamics. 

The zero-temperature (vacuum) contribution to the spectral energy density in Eq.~\eqref{MPRL0}, obtained from Eq.~\eqref{vacuumUnrenEnergyregularized} is
\begin{equation}\label{spectralvacuumcontribution}
\begin{split}
u_\lambda^{\Lambda}&=-\frac{1}{V}\frac{\sqrt{\pi}}{2}m\, g_\lambda(\nu,B) \int_{\frac{m^2}{\Lambda^2}}^\infty\frac{d\tau}{\tau^{3/2}}\left\{e^{-4\pi^2\frac{ \nu^2}{m^2} \tau}-e^{-4\pi^2\frac{ \nu^2}{m^2}\mathpzc{n}_\lambda^2 \tau}\right\}.
\end{split}
\end{equation} In obtaining this expression, the integration over $q_\parallel$ has been reinstated using the identity  $\int_{-\infty}^\infty \dbar q_\parallel \exp(-q_\parallel^2\tau)=1/(2\sqrt{\pi\tau})$.  We note that the proper-time integral can be evaluated explicitly in which case 
\begin{equation}
\begin{split}
u_\lambda^{\Lambda}&=-\frac{\sqrt{\pi}}{V} g_\lambda(\nu,B)\Bigg\{\Lambda \left[e^{-4\pi^2 \frac{\nu^2}{\Lambda^2}}-e^{-4\pi^2\mathpzc{n}_\lambda^2 \frac{\nu^2}{\Lambda^2}}\right]\\
&\qquad\qquad\qquad\qquad-2\pi^{3/2}\nu\left[\mathrm{Erfc}\left(2\pi \frac{\nu}{\Lambda}\right)-\mathpzc{n}_\lambda\mathrm{Erfc}\left(2\pi \mathpzc{n}_\lambda\frac{\nu}{\Lambda}\right)\right]\Bigg\},
\end{split}
\end{equation}where \(\mathrm{Erfc}(x)\) denotes the complementary error function \cite{NIST}. For fixed $\nu$, the term proportional to $\Lambda$ vanishes as $\Lambda\to\infty$, since the difference of exponentials decreases as $\sim \Lambda^{-2}$. Moreover, both arguments of the complementary error functions vanish as $\sim \Lambda^{-1}$ so that $\mathrm{Erfc}(x)\to1$. The resulting cutoff-independent contribution is therefore
\begin{equation}\label{vacuumspectrum}
u^{\infty}_\lambda=-2\pi^2\nu^3 \int_0^\pi d\theta\,\frac{\mathpzc{n}_\lambda^2\sin\theta}{\vert \mathpzc{v}_{\pmb{q},\lambda}\vert}(\mathpzc{n}_\lambda-1).
\end{equation} 
Upon integration over $\nu$, this contribution gives rise to anisotropic Casimir-like forces consistent with the equations of state given in Eq.~\eqref{EoS}. In a strongly magnetized vacuum, these effects can be significantly enhanced by the discussed van Hove singularity arising as the dispersion relation approaches its asymptotically flat regime, where $\mathpzc{v}_{\pmb{q},\lambda}\to 0$.  For $\mathpzc{n}_\lambda>1$, however, this singularity produces a negative peak, which counteracts the corresponding maximum arising from the statistical contribution [see  Eq.~\eqref{MPRL}]. The relevance of Eq.~\eqref{vacuumspectrum} against its statistical counterpart  is governed by the thermal factor and the angularly-averaged refractive-index $\bar{\mathpzc{n}_\lambda}=\int_0^\pi d\theta \mathpzc{W}_\lambda \mathpzc{n}_\lambda/\int_0^\pi d\theta \mathpzc{W}_\lambda$ with $\mathpzc{W}_\lambda=\mathpzc{n}_\lambda^2\sin\theta/\vert\mathpzc v_{\pmb q,\lambda}\vert$. Particularly,
\begin{equation}
\frac{\vert u_\lambda^\infty\vert}{u_\lambda^{\mathrm{st}}}=\frac{e^{2\pi\nu/T}-1}{2}\,\vert \bar{\mathpzc{n}}_\lambda-1\vert. 
\end{equation}
Accordingly, the statistical contribution dominates at sufficiently high temperatures or low frequencies, whereas the vacuum contribution becomes dominant at low temperatures or high frequencies, provided $\bar{\mathpzc{n}}_\lambda\neq1$. In the zero-temperature limit, the statistical contribution vanishes, leaving the vacuum term as the sole contribution. The limit $B\to 0$ can be anticipated to reproduce the standard vacuum behavior: the refractive index approaches unity, the vacuum energy vanishes, and the conventional blackbody formula is recovered.

\subsection{Refraction properties and blackbody spectrum at one-loop order \label{quanticoONELOOP}}

Our analysis focuses on the phenomenological implications of the statistical part of Eq.~\eqref{MPRL}, as obtained from the one-loop expression for $\Pi_{\alpha\beta}$ \cite{Batalin,Baier,Wu,Urrutia,Hattori1,Hattori2,Felix}.   The corresponding eigenvalues  $\varkappa_\lambda$  associated with the eigenvectors in Eq.~\eqref{covariantbasis} can generally be  expressed as sums over the Landau levels ($n,n^\prime$) that the  mutually independent  fermions in the loop can occupy.  We shall focus, however,  on  the asymptotic region of strong  magnetic fields $\mathfrak{b}\gg1$ with $\mathfrak{b}=B/B_{\mathrm{cr}}$,  and  $m^2 \mathfrak{b}\gg q_0^2-q_\parallel^2$. In this case, contributions from excited levels  ($n,n^\prime \geqslant 1$) are suppressed, and  the leading order contributions to $\varkappa_{1}$ and $\varkappa_{3}$ for $q_\perp\ll m\sqrt{2\mathfrak{b}}$  arise from cases in which  the loop includes one fermion {in the ground state and the other one} in   an excited state ($n=0,n^\prime=1$ or $n=1,n^\prime=0$ ) \cite{ShabadJETP,Ferrer}:
\begin{equation}\label{eigenvalues13}
\begin{split}
&\varkappa_1=\frac{\alpha q^2}{3\pi}\left[\ln\left(\frac{\mathfrak{b}}{\gamma\pi}\right)-0.065\right],\quad\varkappa_3=\varkappa_1+\frac{\alpha}{3\pi}q_\perp^2,
\end{split}
\end{equation}  In contrast,  $\varkappa_{2}$ is determined by the situation in which both leptons occupy  the LLL $n=n^\prime=0$:
\begin{equation}\label{eigenvalue2}
\begin{split}
&\varkappa_2=\frac{2\alpha m^2 \mathfrak{b}}{\pi}\exp\left(-\frac{q_\perp^2}{2 m^2 \mathfrak{b}}\right) \mathcal{J}\Big(\frac{q_0^2-q_\parallel^2}{4m2}\Big).
\end{split}
\end{equation} Here,   $\alpha=e^2/(4\pi)$ is  the fine structure constant, $\mathcal{J}(z)= \arctan[\sqrt{z/(1-z)}]/\sqrt{z(1-z)}-1$, and  $\ln(\gamma)=0.577\ldots$ is the Euler constant, as before. Observe that $\varkappa_2$, in contrast to $\varkappa_{1,3}$, is singular  at the first pair creation threshold $q_0^2-q_\parallel^2=4m^2$. {Close to this threshold it is well approximated by}
\begin{equation}\label{eigenvalue2app}
\begin{split}
&\varkappa_2\approx\frac{2\alpha m^3 \mathfrak{b}}{\sqrt{4m^2+q_\parallel^2-q_0^2}}\exp\left(-\frac{q_\perp^2}{2 m^2 \mathfrak{b}}\right).
\end{split}
\end{equation} Notably, in the Lorentz frame where the  electron-positron plasma is at rest, $u^\mu=(1,\mathbf{0})$, and a magnetic field $\mathbf{B}$ is present, the eigenvalue $\varkappa_2$ is modified  \cite{Hugo,Hugo1}. This modification introduces a Debye mass $m_{\mathrm{plas}}$ in the corresponding dispersion relation \cite{Chistyakov:2012ms,Hattori11}. However, the square-root singularity at the first pair-production threshold, as shown in Eq.~\eqref{eigenvalue2app}, remains unaffected \cite{Chistyakov:2012ms,Hugo1}. {In this regime, the plasma contribution to the thermal effects  are incorporated  through the substitution $\alpha\rightarrow\alpha[1-n_{e^-}(q_0/2)-n_{e^+}(q_0/2)]$, where Pauli-blocking factor depends on the Fermi distribution $n_{e^{\pm}}(E)=[\exp(\beta (E\pm\mu))+1]^{-1}$ with $\mu$ the chemical potential.}  In contrast to $\varkappa_2$, the eigenvalues $\varkappa_{1,3}$ remain essentially unchanged  throughout the entire transparency region $q_0^2-q_\parallel^2<4m^2$. Consequently, Eq.~\eqref{eigenvalue2} provides qualitative insight in scenarios where $\omega\gg m_{\mathrm{plas}}$ and $T\ll m\ll \sqrt{\vert eB\vert}$, as the thermal renormalization of $\alpha$ is exponentially suppressed.  The subsequent analysis, however,   includes the thermal correction to extend the discussion to the regime $2m\lesssim T\ll\sqrt{\vert eB\vert}$, i.e., it will take into account  the effects of an electron-positron plasma that is either cold or moderately warm. We remark that, in the vicinity of the first pair-production threshold, the  described root singularity renders the transverse mode-2 photon contribution dominant over those of the longitudinal collective  mode and the remaining transverse eigenmode \cite{Hugo1}. Therefore, the effective description remains justified  in this regime,  even if the contributions of the latter two modes are comparable to each other.

Hereafter, we will restrict ourselves to  field strengths $1\ll \mathfrak{b}<3\pi/\alpha$, {where higher-loop corrections are expected to remain subleading.} Then  $\omega_3(\pmb{q})\approx \vert \pmb{q}\vert$,  whereas  the solution of $q^2=\varkappa_2$ must be found numerically.  Fig.~\ref{fig:3t}(a) shows the  behavior of $\omega_2(\pmb{q})$ for different values of the angle  $\theta=\measuredangle(\pmb{q},\pmb{B})$.  A key consequence of the singularity of $\varkappa_2$  is the significant deviation of the dispersion curve---in solid style---from the light cone law---diagonal dotted line---which occurs despite  the distinctive smallness of  $\alpha$ \cite{ShabadAstroSpaSci}.  An approximate form of the dispersion relation in this regime may be derived by solving the cubic equation for $q_0^2$ obtained from $q^2=\varkappa_2$, with $\varkappa_2$ defined in Eq.~\eqref{eigenvalue2app}. The physically relevant real root is then characterized by
\begin{equation}
\begin{split}\label{fapproxthre}
&f_2(q_\perp^2)=4m^2\Big(1+\frac{1}{2} g\Big)-m^2\Big[(\sqrt{\phi^2+g^3}+\phi)^{2/3}+(\sqrt{\phi^2+g^3}-\phi)^{2/3}\Big]
\end{split}
\end{equation}with $\phi=\alpha\mathfrak{b} \exp[-q_\perp^2/(2m^2\mathfrak{b})]$ and $g=[q_\perp^2-4m^2]/3m^2$. The above expression applies for $q_\perp$ exceeding the root of the equation $\phi^2+g^3=0$. {Besides the real solution given in Eq.~\eqref{fapproxthre}, the approximate dispersion equation admits two complex-conjugate roots associated with damped electromagnetic modes on the second Riemann sheet. These solutions are related to the analytic structure of the polarization eigenvalue at the electron-positron pair-production threshold, above which $\varkappa_2$ develops an imaginary part \cite{ShabadLett,Shabad,ShabadAstroSpaSci}. In contrast to the real, physical-sheet solution, which exhibits the pronounced flattening displayed in Fig.~\ref{fig:3t}(a), the real parts of the complex roots---dashed curves in the upper-left corner---do not exhibit the same asymptotic behavior.}

The departure that  the photon dispersion law of mode-2 undergoes  from the linear relation $\omega=\vert\pmb{q}\vert$ has a direct impact on the quantum vacuum's refraction properties.   While mode-3 photons have a refractive index close to the classical value $\mathpzc{n}_3=\vert \pmb{q}\vert/\omega_3\approx 1$,  mode-2 quanta are characterized by  $\mathpzc{n}_2(\omega,\theta)=\vert \pmb{q}\vert/\omega_2$ that tends to grow unlimited as $\theta\to \pi/2$  [see Fig.~\ref{fig:3t}(b)]. To understand this trend analytically, we focus on the asymptotic behavior of the Eq.~\eqref{fapproxthre}  when $q_\perp\gg 2m$. In such a circumstance,   
\begin{equation}\label{asymptotic}
f_2(q_\perp^2)\approx4m^2\left[1-\alpha^2\mathfrak{b}^2\frac{m^4}{q_\perp^4}\exp\Big(-\frac{q_\perp^2}{m^2\mathfrak{b}}\Big) \right].
\end{equation}As a result, the dispersion relation $\omega_2^2=q_\parallel^2+f_2(q_\perp^2)$ can be brought to the form 
$\mathpzc{x}=\mathpzc{y}\exp(\mathpzc{y})$ with $\mathpzc{x}(\omega)=\alpha m /(4m^2+q_\parallel^2-\omega^2)^{1/2}$ and  $\mathpzc{y}=q_\perp^2/(2m^2\mathfrak{b})$. The solution $q_\perp(\omega)$ that follows from the previous equation  can be written in terms of the Lambert's function $W_0(\mathpzc{x})$ \cite{NIST}, and enables us to express 
\begin{equation}\label{refinlambert}
\mathpzc{n}_2(\omega,\pi/2)\approx\sqrt{\frac{1}{2}\mathfrak{b}W_0(\mathpzc{x})}.
\end{equation} Since  $\mathpzc{x}\to\infty$ as $\omega\to 2m^-$, the large-$\mathpzc{x}$ asymptotic  of the Lambert function  $W_0(\mathpzc{x})\sim \ln\big[\mathpzc{x}/\ln(\mathpzc{x})\big]$ controls the behavior of the refractive index at $\theta=\pi/2$.

\begin{figure}
\begin{center}
\hspace{.7cm}
\includegraphics[width=0.4\textwidth]{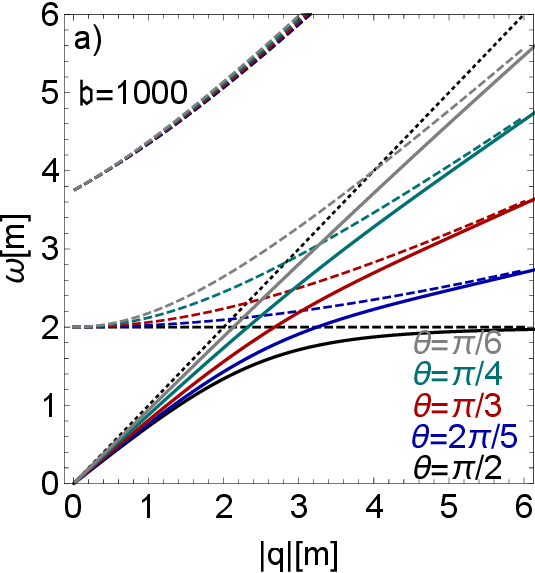}\hspace{0.3cm}
\includegraphics[width=0.45\textwidth]{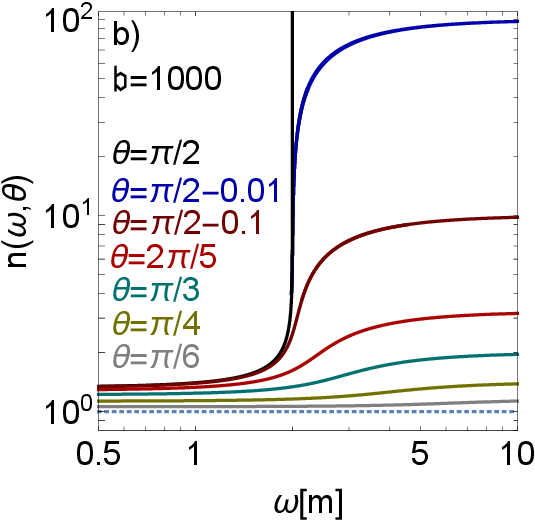}
\includegraphics[width=0.46\textwidth]{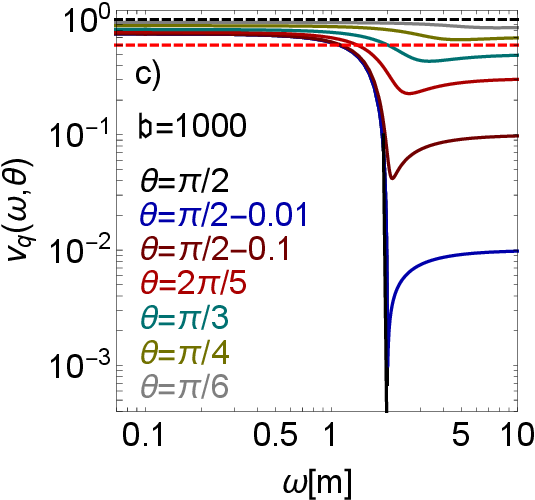}
\includegraphics[width=0.46\textwidth]{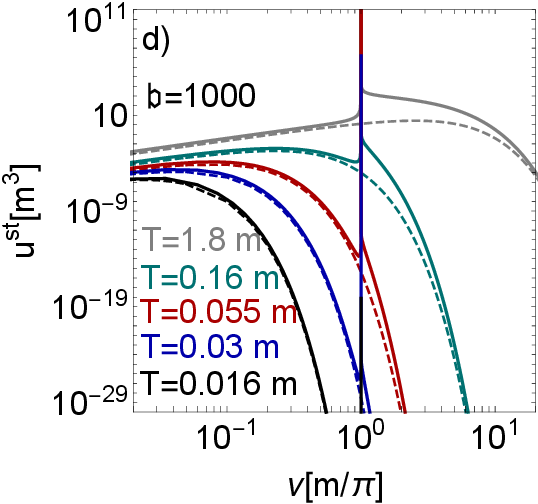}
\caption{(a)  Dispersion relations. The diagonal dotted line is linked to  mode 3, whereas the solid curves belong to  mode 2. The dashed curves follow from  the first pair creation threshold $\omega=(\pmb{q}^2\cos^2(\theta)+4m^2)^{1/2}$.  {The real parts of the complex-root solutions are shown for comparison (upper-left corner).} Curves sharing a color are linked to a common $\theta\in[0,\pi]$. (b) Dependence of the refraction indices $\mathpzc{n}_\lambda(\omega,\theta)$ on $\omega$ for various angles $\theta$. (c) Behavior of the group velocity $\mathpzc{v}_{\pmb{q},\lambda}(\omega,\theta)$ with $\omega$ for various angles $\theta$. The horizontal red dashed line shows the velocity needed to escape from a neutron star  with $R_\star\approx 10\;\rm km$, $M_\star\approx 1.4 M_{\odot}$.   (d) Blackbody spectrum of the second  (solid) and third (dashed) modes. Curves sharing a color are linked to a common temperature.} 
\label{fig:3t}
\end{center}
\end{figure}

The mode-2 dispersion law also  influences  the group velocity $\pmb{\mathpzc{v}}_2=\pmb{\nabla}_{\pmb{q}}\omega_2$, which differs from the phase velocity $\pmb{v}_{\mathrm{ph},2}=\frac{\omega_2}{\vert\pmb{q}\vert}\pmb{n}$ with $\pmb{n}=\pmb{q}/\vert\pmb{q}\vert$ in both  magnitude and  direction. Notably, the component of $\pmb{\mathpzc{v}}_2$ along the $\pmb{q}$-direction, i.e., $\pmb{\mathpzc{v}}_{\pmb{q},2}$  reaches values smaller than the speed of light in vacuum [$\vert\pmb{\mathpzc{v}}_{\pmb{q},2}\vert<1$] when $\omega\geq2m$ [solid curves in  Fig.~\ref{fig:3t}(c)].  We note that the speed's  {decrease} of mode-2 becomes  significant as $\theta\to\pi/2$ which   contrasts with  $\vert\pmb{\mathpzc{v}}_3\vert\approx1$ [black dashed line]. The origin of this trend has been anticipated below Eq.~\eqref{connectiongroupvelocoizy},  and follows from the fact that  $\mathpzc{v}_{\pmb{q},\lambda}(\vert\pmb{q}\vert,\pi/2)=\mathpzc{v}_{\perp,\lambda}(q_\perp)$. Using Eq.~\eqref{asymptotic}  and the result of Eq.~\eqref{refinlambert}, we find  
\begin{equation}
\begin{split}
\mathpzc{v}_{\pmb{q},2}(\omega,\pi/2)&\approx\mathpzc{n}_2(\omega,\pi/2)\frac{\alpha^2}{\mathfrak{b}}\frac{1+W_0(\mathpzc{x})}{W_0^{3}(\mathpzc{x})}e^{-2W_0(\mathpzc{x})}.
\end{split}\label{vperpresnoa}
\end{equation}This expression is valid for $q_\perp^2\gg4m^2$, i.e., for $W_0\gg  2/\mathfrak{b}$, and it  determines the behavior of $\mathpzc{v}_{\pmb{q},2}(\pi/2)$ in the regime where $\omega\leq 2m$.   In the limit $\omega\to 2m^-$ Eq.~\eqref{vperpresnoa}  simplifies to
\begin{equation}
\mathpzc{v}_{\pmb{q},2}(\pi/2)\approx \frac{\alpha^2}{\sqrt{2\mathfrak{b}}}\frac{\ln\chi}{\chi^2\ln^{3/2}\Big(\frac{\chi}{\ln\chi}\Big)},
\end{equation} and  the particular limit   [$\mathpzc{v}_{\pmb{q},2}(\pi/2)\to 0$] arises because $\mathpzc{v}_{\pmb{q},2}(\pi/2)\propto(4m^2-\omega^2)/m^2$ via the factor $1/\chi^{2}$. {This behavior produces the van Hove singularities  in the DOS of mode-2 photons [see Eq.~\eqref{DOS}].}  As a result, a broad range of $q_\perp$ is compressed into a narrow energy interval near the threshold $\omega=2m$, causing a pronounced enhancement of the thermal photon spectrum [see Eq.~\eqref{MPRL}]. This accumulation of states renders the contribution of this mode to the internal energy parametrically significant, despite the fact that the underlying interaction is determined by the perturbatively small electromagnetic coupling $\alpha$.  {Unlike the stable first-sheet branch, the real parts of the complex solutions do not exhibit the pronounced flattening near threshold responsible for the enhancement of the DOS  discussed above [see Fig.~\ref{fig:3t}(a)]. This distinction motivates our focus on the stable branch within the effective description. }

\subsection{Magnetic coherence length and density-of-states regularization \label{quanticoCOHERENCE}}

{The singularity induced by  the DOS on the thermal spectrum   arises from the idealization of a perfectly homogeneous $\pmb{B}$ field extending infinitely along its direction. In realistic environments, the magnetic field exhibits coherence only over a finite longitudinal scale $L_{\parallel}$. Consequently, translational invariance along $\pmb{B}$ is only approximate, and $q_\parallel$ can no longer  be specified with arbitrary precision.  Rather than addressing this scenario from first principles---by calculating $\Pi_{\alpha\beta}(x,\tilde{x})$ from the exact electron propagator in the inhomogeneous field---we will adopt a ``locally constant field  approximation'' and assume that, over distances smaller than or comparable to $L_\parallel$, the microscopic response is locally identical to that of the homogeneous magnetic field case.  In this context, the  loss of translational invariance along the $\pmb{B}$-axis is modeled phenomenologically by weighting the polarization tensor with an exponential correlation profile $\exp(-\vert x_\parallel\vert/L_\parallel)$ that emulates the field's inhomogeneity. In momentum space, this procedure replaces  $\delta(q_\parallel-\tilde{q}_\parallel)$ in Eq.~\eqref{diapod} with a Lorentzian kernel
\begin{equation*}
\begin{split}
K_{L_\parallel}(q_\parallel-\tilde{q}_\parallel)&=\int d x_\parallel\,\exp\Bigg[i(q_\parallel-\tilde{q}_\parallel)x_\parallel-\frac{\vert x_\parallel\vert}{L_\parallel}\Bigg]= \frac{2\Delta q_\parallel}{(q_\parallel-\tilde{q}_\parallel)^2+\Delta q_\parallel^2},
 \end{split}
 \end{equation*} where $\Delta q_\parallel=L_\parallel^{-1}$.  As a consequence, the modified Maxwell equation no longer leads to the algebraic dispersion relation $q^2=\varkappa_\lambda$ but instead acquires a nonlocal convolution  form 
 \[
 q^2a_\lambda(q_\parallel)-\int \dbar \tilde{q}_\parallel K_{L_\parallel}(q_\parallel-\tilde{q}_\parallel)\varkappa_\lambda(\tilde{q}_\parallel)a_\lambda(\tilde{q}_\parallel)=0,
 \] where the  dependence on $q_0$ and $q_\perp$ has been suppressed for simplicity. Upon  assuming that the  wave amplitudes vary slowly across the width $\Delta q_\parallel$, i.e., $a_\lambda(\tilde{q}_\parallel)\approx a_\lambda(q_\parallel)$,  the equation above yields a local approximation for the dispersion equation $q^2\simeq\varkappa_{\lambda,L_\parallel}$ with the effective eigenvalue:
 \begin{equation}
 \varkappa_{\lambda,L_\parallel}(q_\parallel)=\int \dbar \tilde{q}_\parallel\,  K_{L_\parallel}(q_\parallel-\tilde{q}_\parallel)\varkappa_\lambda(\tilde{q}_\parallel).
 \end{equation}  Employing this approach, the authors of  Ref.~\cite{ShabadAstroSpaSci}  demonstrated  that the behavior of  $\varkappa_{2,L_\parallel}$  near the first pair-creation threshold  can be well approximated by
 \begin{equation}
  \varkappa_{2,L_\parallel}\approx \mathrm{Re}\,\varkappa_2(q_0^2-(q_\parallel+i\Delta q_\parallel)^2,q_\perp^2)
  \label{iL-prescription}
  \end{equation}with $\varkappa_2$  given in  Eq.~\eqref{eigenvalue2app},  and Re denoting the real part. We note that the induced  analytic continuation $q_\parallel\to q_\parallel+i\Delta q_\parallel$ regularizes the square-root singularity at  the first pair-production threshold present when  $L_\parallel\to\infty$.
 
 To investigate the effect of $L_\parallel$ on the dispersion relation near the  threshold $ q_0=[q_\parallel^2+4m^2]^{1/2}$, we propose  the ansatz  
\begin{equation}\label{anzat}
q_\parallel^2-q_{\parallel,\mathrm{thr}}^2=4m^2\Delta(q_\perp^2).
\end{equation}Here,  $4m^2\Delta(q_\perp^2)$ with ${0<}\Delta(q_\perp^2)\ll 1$  parametrizes the small deviation of $q_\parallel^2$ from the pair-creation branch point $q_{\parallel,\mathrm{thr}}^2=\omega^{2}-4m^{2}$. {We note that the complex-shift prescription given  in Eq.~\eqref{iL-prescription}  introduces an apparent branch point at $q_\parallel=0$, where the shifted square-root argument vanishes,  i.e., at  $q_{0}^2=4m^2-(\Delta q_\parallel)^2$. This point is incompatible with the kinematics of physical pair production, whose first threshold is determined by  $q_0^2-q_\parallel^2=4m^2$, and hence occurs at  $q_0^2=4m^2$ for  $q_\parallel=0$.  The apparent branch point should therefore be regarded as an artifact of the approximate analytic continuation used to represent the Lorentzian convolution, rather than as a physical threshold singularity.  Moreover, along the on-shell sector specified by Eq.~\eqref{anzat}, $q_\parallel^2$ remains nonzero even when $q_{\parallel,\mathrm{thr}}^2=0$, since  $\Delta(q_\perp^2)>0$.  
Consequently, the imaginary part of the shifted square-root argument  in  $\varkappa_{2,L_\parallel}$ remains nonzero for finite $L_\parallel$, and the apparent branch point is not attained on the physical sector.} 

We shall assume in the following that  $q_\perp\gg 2m$.  As a result the dispersion equation $q^2\simeq\varkappa_{2,L_\parallel}$ becomes
\begin{equation}\label{dispersionequationalternative}
\begin{split}
&q_\perp^2=\frac{\sqrt{2}\alpha \mathfrak{b}m^3}{\sqrt{\mathcal{R}_1^2+\mathcal{R}_2^2}}\exp\Big(-\frac{q_\perp^2}{2m^2\mathfrak{b}}\Big)\sqrt{\sqrt{\mathcal{R}_1^2+\mathcal{R}_2^2}+\mathcal{R}_1},
\end{split}
\end{equation}where $\mathcal{R}_1=4m^2\Delta(q_\perp^2)-(\Delta q_\parallel)^2$ and $\mathcal{R}_2=2 \vert q_\parallel\vert  \Delta q_\parallel$. Three distinct regimes can be identified based on the relative magnitude of $4m^2\Delta (q_\perp^2)$ compared to $(\Delta q_\parallel)^2$:
 \begin{itemize}
 \item[(i)]{comparable [$4m^2\Delta (q_\perp^2)\sim (\Delta q_\parallel)^2$],} 
 \item[(ii)]{much smaller [$4m^2\Delta(q_\perp^2)\ll(\Delta q_\parallel)^2$],} 
 \item[(iii)]{much larger [$4m^2\Delta(q_\perp^2)\gg(\Delta q_\parallel)^2$].}
 \end{itemize}In regime (i)   Eq.~\eqref{dispersionequationalternative} yields $(\Delta q_\parallel)^2 = 4m^2 \Delta(q_\perp^2) \mathcal{O}(1)$ with $\Delta(q_\perp^2)$  matching  the $\alpha^2$-dependent correction  in Eq.~\eqref{asymptotic}, and $\mathcal{O}(1)$ representing  a numerical factor of order unity.  This kinematic constraint   determines the largest transverse momentum: 
\[
q_{\perp,\,\mathrm{max}}=m\sqrt{2\mathfrak{b}W_0\Bigg(\alpha\frac{L_\parallel}{\lambda_e}\mathcal{O}(1)\Bigg)}
\]   for which the finite-resolution condition  $q_\parallel^2-q_{\parallel,\mathrm{trh}}^2\sim (\Delta q_\parallel)^2$ is satisfied.  Here   $\lambda_e=m^{-1}$ denotes  the Compton wavelength of the electron.   For a coherence length $L_\parallel\sim1~\mathrm{km}$---comparable to the  characteristic size of intermediate fireball bursts  in magnetar flares [see details in Sec.~\ref{QCSPAR}]---one finds $\alpha L_\parallel/\lambda_e\simeq1.9\times10^{13}$. Upon adopting the conservative estimate that the $\mathcal{O}(1)$ coefficient equals one, we end up with $q_{\perp,\mathrm{max}}\simeq7.4\,m\sqrt{\mathfrak{b}}$. We remark that this transverse momentum should not be interpreted as a universal upper bound on $q_\perp$. Instead, it identifies the endpoint of the threshold branch arising from the finite coherence length of the magnetic field background.  Besides, when   $(\Delta q_\parallel)^2=\tilde{\mathcal{O}}(1)q_\parallel^2$,   the asymptotic behavior of the dispersion relation  is approximately given by   $\omega_2\approx\sqrt{4m^2+\mathcal{C}(\Delta q_\parallel)^2}\approx2m$  with $\vert \mathcal{C}\vert=\vert \tilde{\mathcal{O}}^{-1}(1)-\mathcal{O}^{-1}(1)\vert\sim 1$. Notice that, contrary to the translationally invariant case $L_\parallel\to\infty$, the present scenario renders $\mathpzc{v}_{\pmb{q}}$  [see Eq.~\eqref{connectiongroupvelocoizy} and the line above it] small but nonvanishing:
\begin{equation}\label{groupvelocityfniitelL}
\mathpzc{v}_{\pmb{q},2}\sim \frac{\lambda_e^2}{L_\parallel^2}\sqrt{\frac{1}{2\mathfrak{b}}W_0\Bigg(\alpha\frac{L_\parallel}{\lambda_e}\Bigg)}.
\end{equation}In deriving this formula, we have assumed that $W_0(\alpha L_\parallel/\lambda_e)\gg1$ and identified  $\mathcal{O}(1)$ with unity. As a consequence of Eq.~\eqref{groupvelocityfniitelL}, the spectrum of mode 2 photon turns out to be characterized by a peak of height
\begin{equation}\label{resonantspectrum}
u_2^{\mathrm{st}}(\nu_*)=\frac{8m^3\mathfrak{b}^{3/2}}{\pi\Big[e^{2m/T}-1\Big]}\Bigg(\frac{L_\parallel}{\lambda_e}\Bigg)^2\sqrt{\frac{1}{2}W_0\Bigg(\alpha\frac{L_\parallel}{\lambda_e}\Bigg)}
\end{equation}and  width $\delta\nu=\nu_+-\nu_-=\nu_* \lambda_e^2/(4L_\parallel^2)$. Here  $\nu_*=m/\pi$ denotes the resonant point corresponding to $\omega=2m$, whereas the width borders $\nu_\pm=\nu_*[1\pm\lambda_e^2/(8L_\parallel^2)]$ define two characteristic energy values, $\omega_-=2m[1-\lambda_e^2/(8L_\parallel^2)]$ and $\omega_+=2m[1+\lambda_e^2/(8L_\parallel^2)]$ relevant for describing  the left and right sides of the thermal photon spectrum, respectively. {By applying an analogous procedure, we can determine the corresponding resonant vacuum contribution due to the LLL approximation:
\begin{equation}\label{vacuumresonance}
u_2^{\infty}(\nu_*)\approx-\frac{2m^3\mathfrak{b}^2}{\pi}\left(\frac{L_\parallel}{\lambda_e}\right)^2W_0\Bigg(\alpha\frac{L_\parallel}{\lambda_e}\Bigg).
\end{equation}
Remarkably,  the  formulae above are valid whenever}  $L_\parallel\gg\lambda_e$ and $\mathfrak{b}\gg1$,  and  show that the finite coherence length of the external background rounds the ideal van Hove singularity in the DOS into an integrable resonance whose spectral weight can dominate the photon thermodynamics over a well-defined parameter range.  {We note that $u_2^{\infty}(\nu_*)$  exhibits a stronger dependence on both $\mathfrak b$ and $W_0(\alpha L_\parallel/\lambda_e)$ than the statistical contribution Eq.~\eqref{resonantspectrum} which indicates that  the vacuum  energy contribution  can dominate certain observables  in a suitable temperature and magnetic-field  range.}
 
 In regime (ii)---characterized by the relation  $4m^2\Delta(q_\perp^2)\ll(\Delta q_\parallel)^2$---Eq.~\eqref{dispersionequationalternative} becomes independent of $\Delta(q_\perp^2)$ at leading order.  This suggests that, asymptotically, the dispersion relation can be derived from Eq.~\eqref{anzat} by omitting its right-hand side. This yields an expression identical to the threshold formula, which characterizes a mode-2 photon with energy $\omega_2>2m$ while remaining below the first pair-production threshold. Consequently, this type of quanta  exhibits behavior consistent with a massive excitation possessing an effective mass $m_*=2m$. Indeed, in the regime where $m_*^2\gg q_\parallel^2$, the dispersion relation simplifies to the nonrelativistic form $\omega_2\approx m_*+q_\parallel^2/2m_*$,  even though the transverse momentum satisfies $q_\perp\gg2m$.    
Moreover, in this regime, the near-resonant behavior of the spectrum, corresponding to $\nu\to\nu_+$, is dominated by the region in which {$\Delta(q_\perp)=(q_\parallel^2-q_{\parallel,\rm thr}^2)/4m^2\ll1$, i.e.,   $\vert q_\parallel\vert \sim q_{\parallel,\rm thr}\to0$. This condition restricts the angular integration to
\[
\tan\theta<\frac{\tilde q_\perp}{\sqrt{\omega^2-4m^2}},
\]
where $\tilde q_\perp$ satisfies $\max(2m,m\sqrt{\mathfrak b\alpha})\ll
\tilde q_\perp<q_{\perp,\rm max}$. For the magnetic-field range considered here, $\alpha^{-1}\lesssim\mathfrak b<3\pi\alpha^{-1}$, we can consistently choose $\tilde q_\perp=\mathpzc{C}m\sqrt{\mathfrak b}$, with $3<\mathpzc{C}<7.4$. Hereafter,  the conservative choice $\mathpzc{C}=4$ is adopted. In such a scenario the integral in Eq.~\eqref{MPRL} can therefore be approximated by
\begin{equation*}
\begin{split}
u_2^{\mathrm{st}}(\nu)\approx&\frac{4\pi^2\nu^3}{\exp(2\pi\nu/T)-1}\sqrt{1-\frac{\nu_*^2}{\nu^2}}\,\mathrm{P}\int_0^\pi d\theta\frac{ \sin(\theta)}{\vert\cos^3(\theta)\vert},
\end{split}
\end{equation*}where $\mathrm{P}\int_0^\pi d\theta\ldots \, \, =  \,\, \int_0^{\frac{1}{2}\pi-\eta_-}d\theta\ldots \, + \,\int_{\frac{1}{2}\pi+\eta_-}^\pi d\theta\ldots$ denotes the Cauchy principal value.  Here, 
\[
\eta_-(\nu)=\frac{\vert q_\parallel\vert}{\tilde{q}_{\perp}}=\frac{\nu}{\nu_*} \sqrt{\frac{1-\nu_*^2/\nu^2}{4\mathfrak{b}}}\ll1
\]} parametrizes a small deviation relative to $\pi/2$.  The previous  integral is readily evaluated once the change of variable $\mathpzc{u}=\cos\theta$ is carried out. Explicitly,\begin{equation}
\begin{split}
u_2^{\mathrm{st}}(\nu)\approx&\frac{16\pi^2\nu \nu_*^2}{\exp(2\pi\nu/T)-1}\frac{\mathfrak{b}}{\sqrt{1-\frac{\nu_*^2}{\nu^2}}},
\end{split}
\end{equation} where  the approximation $\cot^2(\eta_-)\approx1/\eta_-^2$ has been used. {Using a similar calculation, we can determine the corresponding vacuum contribution [see Eq.~\eqref{vacuumspectrum}]:
\begin{equation}\label{vacuumrtail}
\begin{split}
u_2^{\infty}(\nu)\approx&- \frac{32\pi^2}{3}\frac{\nu_*^3 \mathfrak{b}^{3/2}}{\sqrt{1-\frac{\nu_*^2}{\nu^2}}}.
\end{split}
\end{equation}}These expressions are valid in the frequency range  $\nu_{+}\leq\nu\ll \nu_*\sqrt{4\mathfrak{b}}$ for    $\mathfrak{b}\gg1$.  { Nevertheless, for the benchmark parameters adopted here,  the upper limit of this range lies above the second resonance, located at  $\nu_{\rm H}=\sqrt{\mathfrak{b}/2}\,\nu_*$, which is not included in our analysis. We therefore expect the above approximation to provide a reliable description only for $\nu<\nu_{\rm H}$.}

Let us finally  turn to  regime (iii), where $4m^2\Delta(q_\perp^2)\gg(\Delta q_\parallel)^2$. In this case the solution for Eq.~\eqref{dispersionequationalternative} also coincides with   the $\alpha^2$-dependent correction  in Eq.~\eqref{asymptotic} and the defining relation enforces that the derived dispersion relation for  $\omega_2$  applies  only up to $\omega_{-}=2m[1-\lambda_e^2/(8L_\parallel^2)]$, i.e.,    $\omega_2\ll\omega_-$.  This range for $\omega_2$ can be divided into two regions: the first corresponds to the infrared regime $\omega_2\leq m$, while the remaining covers the soft-$\gamma$ range. In the former scenario  the optical tensors are momentum-independent \cite{ShabadLangrangian, Villalba-Chavez:2012pmx} and $\omega_2^2=q_\parallel^2+q_\perp^2\frac{\varepsilon_\perp(0)}{\varepsilon_\parallel(0)}$, $\omega_3^2=q_\parallel^2+q_\perp^2\frac{\mu_\perp(0)}{\mu_\parallel(0)}$.   Accordingly, the refractive indices are $\mathpzc{n}_2^2=[\cos^2\theta+\frac{\varepsilon_\perp(0)}{\varepsilon_\parallel(0)}\sin^2\theta]^{-1}$ and $\mathpzc{n}_3^2=[\cos^2\theta+\frac{\mu_\perp(0)}{\mu_\parallel(0)}\sin^2\theta]^{-1}$, while the corresponding group  velocity components along  $\pmb{q}$  satisfy $\mathpzc{v}_{\pmb{q},\lambda}=\mathpzc{n}_{\lambda}^{-1}$ with $\lambda=2,3$. In this scenario, the angular integral involved in the statistical contribution [see Eq.~\eqref{MPRL}] can be evaluated analytically, yielding
\begin{equation}
\begin{split}
&u_{2,\mathrm{inf}}^{\mathrm{st}}\approx \frac{8\pi^2\nu^3}{\exp(2\pi\nu/T)-1} \, \frac{\varepsilon_\parallel(0)}{\varepsilon_\perp(0)},\qquad u_{3,\mathrm{inf}}^{\mathrm{st}}\approx \frac{8\pi^2\nu^3}{\exp(2\pi\nu/T)-1}\,\frac{\mu_\parallel(0)}{\mu_\perp(0)}\, .
\end{split}
\end{equation}Within the one-loop approximation and for $1\ll\mathfrak{b}<3\pi/\alpha\approx 1.3\times 10^3$,  the involved dressing factors are often small because $\varepsilon_\perp(0)=\mu_\perp^{-1}(0)\approx1$, $\varepsilon_\parallel(0)\approx 1+\alpha\mathfrak{b}/3\pi$ and $\mu_\parallel^{-1}(0)\approx1-\alpha/(3\pi)$. Hence, in the  regime  under consideration [$\nu\leq \nu_*/2$], $\mathpzc{n}_3\approx1$, whereas  $\varepsilon_\parallel(0)/\varepsilon_\perp(0)\approx 1+\alpha\mathfrak{b}/3\pi$.

To elucidate the entire asymptotic behavior for $\nu\leq\nu_-$, we first add and subtract $u_{2,\mathrm{inf}}^{\mathrm{st}}$ from the full  $u_{2}^{\mathrm{st}}$ [see Eq.~\eqref{MPRL}] and rearrange the spectral density such that  it can be read as $u_2^{\mathrm{st}}=u_{2,\mathrm{inf}}+\Delta u_2^{\mathrm{st}}$. Here, 
\begin{equation*}\label{intermedassympotcspectr}
\begin{split}
\Delta u_2^{\mathrm{st}}\approx &\frac{8\pi^2\nu^3}{\exp(2\pi\nu/T)-1}\Bigg[\int_0^{\pi/2}d\theta \frac{\mathpzc{n}_2^2\sin\theta}{\mathpzc{v}_{\pmb{q,2}}}-\frac{\varepsilon_\parallel(0)}{\varepsilon_\perp(0)}\Bigg]
\end{split}
\end{equation*}  describes the soft-$\gamma$  spectrum, which  is dominated by the modification of the dispersion relation near the first pair-production threshold. The relation $\omega_2\ll\omega_-$ then sets  $q_{\parallel}^2\ll 4m^2\Delta(q_\perp^2)$, which limits $
\tan\theta\gg\frac{2m}{\sqrt{4m^2-\omega^2}}$ as $\omega\to2m^-$,  implying  the existence of  $\theta_{\mathrm{min}}=\frac{\pi}{2}-\eta_+(\nu)$ with
\[
\eta_+(\nu)= \arccot\Bigg(\frac{1}{\sqrt{1-\frac{\nu^2}{\nu_*^2}}}\Bigg).
\]
 We therefore split the angular integral  of the expression  above  according to the rule $\int_0^{\pi/2}d\theta\ldots=\int_0^{\pi/2-\eta_+}d\theta\ldots+\int_{\pi/2-\eta_+}^{\pi/2}d\theta\ldots$. The first integral receives contributions from regions of the dispersion relations that lie outside the bottleneck defined within the interval $[\pi/2-\eta_+, \pi/2]$. These sectors are well characterized by the infrared approximation, which cancels the subtracted term $\varepsilon_\parallel(0)/\varepsilon_\perp(0)$. Hence, the expression in brackets can be  approximated by $\int_{\pi/2-\eta_+}^{\pi/2}d\theta\ldots$, and  since  it is defined over a narrow angular region, $\theta$ is set to $\pi/2$ in all instances,  with the exception of the Jacobian factor $\sin\theta$. Upon performing the  remaining integration,  the resulting expression for  $\Delta u_2^{\mathrm{st}}$ is substituted into the formula  $u_2^{\mathrm{st}}=u_{2,\mathrm{inf}}+\Delta u_2^{\mathrm{st}}$, ending up with 
\begin{equation}\label{ulwing}
 \begin{split}
u_2^{\mathrm{st}}(\nu)\approx&\frac{8\pi^2\nu^3}{\exp(2\pi\nu/T)-1}\Bigg[1+\frac{\alpha \mathfrak{b}}{3\pi}+\frac{1}{\sqrt{2}}\frac{\mathfrak{b}^{3/2}}{\alpha^2}
\frac{W_0^{7/2}(\mathpzc{x})}{1+W_0(\mathpzc{x})}e^{2W_0(\mathpzc{x})}\sqrt{1-\frac{\nu^2}{\nu_*^2}}\Bigg], 
\end{split}
\end{equation}where  Eqs.~\eqref{refinlambert} and \eqref{vperpresnoa} have been used.  {The procedure can be extended straightforwardly to determine the corresponding infrared behavior of the vacuum contribution in Eq.~\eqref{vacuumspectrum}:
\begin{equation}\label{leftvacuumtail}
\begin{split}
&u_2^{\infty}(\nu)\approx-2\pi^2\nu^3\frac{\varepsilon_\parallel(0)}{\varepsilon_\perp(0)}\left[\frac{\varepsilon_\parallel(0)}{\varepsilon_\perp(0)}\frac{\arctan\sqrt{\frac{\varepsilon_\parallel(0)}{\varepsilon_\perp(0)}-1}}{\sqrt{\frac{\varepsilon_\parallel(0)}{\varepsilon_\perp(0)}-1}}-1\right]\\
&\qquad-4\pi^2\nu^3\sqrt{1-\frac{\nu^2}{\nu_*^2}}\frac{1}{\sqrt{2}}\frac{\mathfrak{b}^{3/2}}{\alpha^2}
\frac{W_0^{7/2}(\mathpzc{x})}{1+W_0(\mathpzc{x})}e^{2W_0(\mathpzc{x})}\Bigg[\sqrt{\frac{1}{2}\mathfrak{b}W_0(\mathpzc{x})}-1\Bigg].
\end{split}
\end{equation}The preceding expressions are valid}  for $\mathfrak{b}\gg1$ and  $\nu<\nu_{-}$ with $\nu_{-}=\nu_*[1-\lambda_e^2/8L_\parallel^2]$. Remarkably,  neither regime (ii) nor (iii) display asymptotic expressions depending on $L_\parallel$. Therefore, the corresponding approximations to the dispersion law are consistent with those obtained in the limit of manifest translational invariance $L_\parallel\to\infty$.

Fig.~\ref {fig:3t}(d) summarizes the result of our analysis  for   $\mathfrak{b}=1000$.  The  spectrum of the second mode (solid curves)  shows a remarkable departure  at  $\nu_*=m/\pi$,  exhibiting a narrow resonant peak in which the quantum degeneracy enhances with increasing temperature.  Indeed, the study suggests that a crossover occurs around a certain temperature $T_*\approx 0.1\, m$, corresponding to $T_*\approx 5.9 \times 10^8\, \mathrm{K}$,  above which the peak of the latter exceeds Wien's maximum. The existence of  $T_*\ll 2m$ is confirmed by the outcomes presented in Figs.~\ref{fig:4} and \ref{f5}, which we discuss below.  Notably,   this resonance, occurring for $q_\perp \gg 2m$, implies  group velocities $\vert\pmb{\mathpzc{v}}\vert\sim\mathpzc{v}_\perp\ll 1$, rendering the thermal wave packet a slow light state  macroscopically populated by $\gamma$ photons with  energy $\omega\approx2m$ moving in the plane perpendicular to $\pmb{B}$. This constitutes the main result of the here presented investigation. 
 
Observe that the exhibited  frequency range  covers photon frequencies  below  the lowest value of  the second pair production threshold $\nu_{\mathrm{H}}\approx\sqrt{2\mathfrak{b}} m/2\pi$.  We remark that, in the limit $B\to\infty$, this threshold is shifted to arbitrarily high energies. Nevertheless, one may naturally expect additional resonances associated with higher pair-production thresholds to arise, giving the ultraviolet region of the Planck thermal spectrum a sawtooth- or comb-like structure. These resonances are expected to become increasingly relevant as the temperature rises  [$T\gtrsim\sqrt{eB}$].

\begin{figure}
\begin{center}\hspace{-.7cm}
\includegraphics[width=0.44\textwidth]{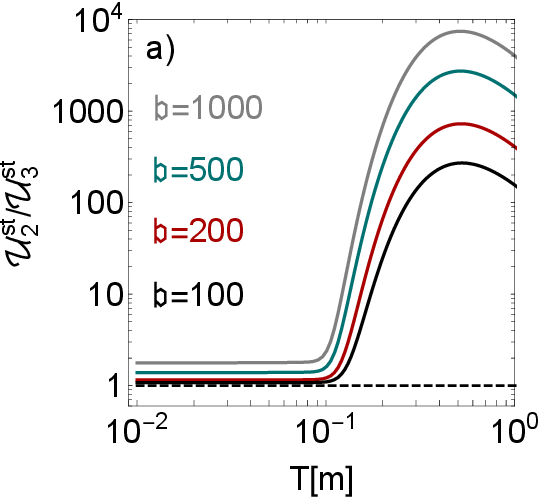}\hspace{.7cm}
\includegraphics[width=0.42\textwidth]{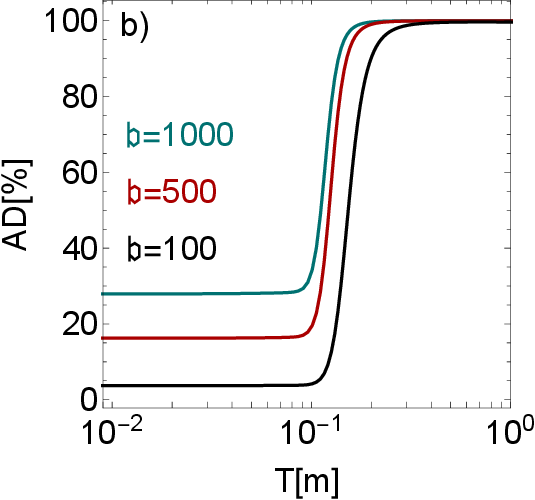}
\includegraphics[width=0.41\textwidth]{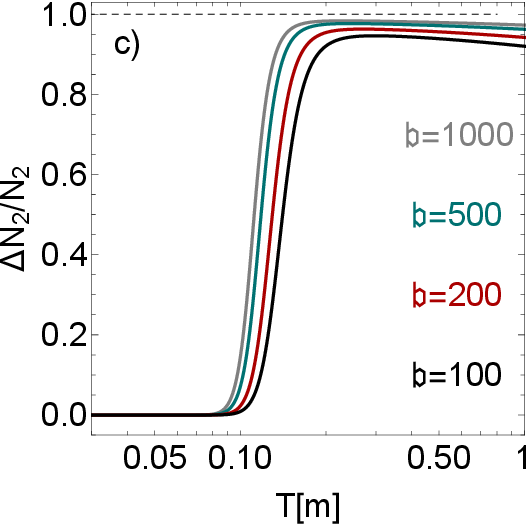}\hspace{.5cm}
 \includegraphics[width=0.43\textwidth]{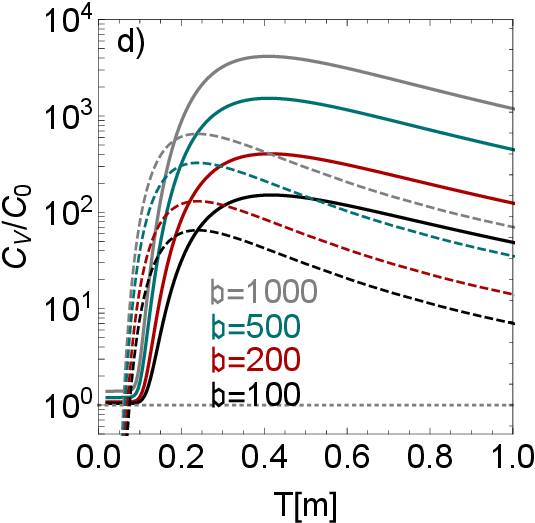}
\caption{(a) Temperature dependence of the ratio $\mathpzc{U}_2^{\rm st}/\mathpzc{U}_3^{\rm st}$ between the internal energy  due to the second and third propagating modes  for various field strengths.  The  black dashed line gives for comparison a ratio of unity and indicates that the dependence on $T$ differs from the traditional $T^4$-scaling.  (b) Asymmetry  degree of heat radiation in a magnetized vacuum vs temperature for different $\mathfrak{b}$. (c) Condensate fraction of mode-2 photon occupying slow light states as a function of temperature for various fields. (d) Heat capacity of the photon systems as a function of temperature (solid curves). Also the heat capacity of   the electron-positron gas with both species   confined to the LLL is depicted (dashed curves).} 
\label{fig:4}
\end{center}
\end{figure}

\subsection{Quasi-condensation of slow-thermal photons and  astrophysical relevance \label{QCSPAR}}

In this subsection we provide an estimate for the crossover temperature and examine further the nature of the phase above this temperature. As a potential astrophysical application we consider the implications of this novel phase for  magnetar flares.

The results  in Fig.~\ref{fig:3t}(d) have been obtained for $T< 2m \ll \sqrt{\vert eB\vert}$.  Notably,  the right tail  of the resonance also exceeds  that of mode-3 photons. This feature indicates that the contribution of mode-2 photons  to $\mathpzc{U}^{\mathrm{st}}$  outweighs the one due to the third mode.  Figure~\ref{fig:4}(a) exhibits the temperature dependence of $\mathpzc{U}_2^{\mathrm{st}}/\mathpzc{U}_3^{\mathrm{st}}$ which determines  $\mathpzc{U}^{\mathrm{st}}$ in units of  $\mathpzc{U}_3^{\mathrm{st}}\approx \pi^2 T^4/30$. For $T<T_{*}$, $\mathpzc{U}^{\mathrm{st}}\approx[1+\varepsilon_\parallel(0)/\varepsilon_\perp(0)]\mathpzc{U}_3^{\mathrm{st}}$.  The temperature scaling of $\mathpzc{U}_{2}^{\mathrm{st}}$  for  $T>T_*$ is, however, significantly stronger than that of $\mathpzc{U}_3^{\mathrm{st}}\sim T^4$, exceeding the contribution of the mode-3 photon gas by four orders of magnitude at $T\approx 0.5\,m$. This behavior is dominated by the resonant contribution $\mathpzc{U}_{2,\mathrm{res}}^{\mathrm{st}}=u_2(\nu_*)\delta\nu$ that follows from Eq.~\eqref{resonantspectrum}:
\begin{equation}\label{Uresonante}
\begin{split}
\mathpzc{U}^{\mathrm{st}}_{2,\mathrm{res}}&\approx\frac{2m^4 \mathfrak{b}^{3/2}}{\pi^{2} [\exp(2m/T)-1]}\sqrt{\frac{1}{2}W_0\Bigg(\alpha\frac{L_\parallel}{\lambda_e}\Bigg)},
\end{split}
\end{equation} which exhibits  a mild dependence on $L_{\parallel}$ via the Lambert function. {Indeed,  the maximum relative deviation from the reference  predictions remains below $5\%$ when the coherence length is varied by one order of magnitude  either up or down, indicating that our results are largely insensitive to these variations. We remark that   finite-temperature Pauli blocking  has been  incorporated into our numerical calculations through the replacement $\alpha\to\alpha[1-2n_e(\omega/2)]$, as specified below Eq.~\eqref{eigenvalue2app}.  This prescription allows us to explore the regime $T\sim m$, in which the temperature dependence of the dispersion relation induces a correction to the internal energy of mode 2, such that   $\mathpzc{U}_2^{\rm st}\to\mathpzc{U}_2^{\rm st}+\delta \mathpzc{U}_2^{\rm st}$, where 
\[
 \mathpzc{U}_2^{\rm st}=\int \frac{\dbar^3q\, \omega_2}{\exp(\beta\omega_2)-1}\quad \mathrm{and}\quad
\delta \mathpzc{U}_2^{\rm st}=-T\int \frac{\dbar^3q\, \partial_T\omega_2}{\exp(\beta\omega_2)-1}.
\] The correction $\delta\mathpzc{U}_2^{\rm st}$, however, turns out to be  negligible. Indeed, at the resonance,  we find
\begin{equation}\label{wTdependence}
\left.\frac{\partial\omega_2}{\partial T}\right|_{\omega_2=2m} \simeq \frac{2m^2}{\alpha T^2} \left(\frac{\lambda}{L_\parallel}\right)^2
\frac{e^{2m/T}}{(\exp(2m/T)-1)^2}
\end{equation} with  $\alpha=1/137$. For $T\lesssim m$, the resulting suppression is controlled by $(\lambda/L_\parallel)^2\sim10^{-31}$, making $\delta\mathpzc{U}_2^{\rm st}$ negligible relative to the standard thermal contribution, whose integrand at resonance is $2m/[\exp(2m/T)-1]$.}  

The behavior shown in Fig.~\ref{fig:4}(a) for $T>T_*$   indicates that vastly more mode-2 than mode-3 photons exist. Figure~\ref{fig:4}(b) confirms this outcome via  the asymmetry degree  
\[
AD=(N_{2}-N_3)/(N_2+N_3)
\] with  $N_{\lambda}$ denoting    the mean  number of  mode-$\lambda$ photons:
\begin{equation}
N_\lambda=2\pi V\int_{\nu_{\mathrm{L}}}^{\nu_{\mathrm{H}}}\frac{d\nu\; \nu^2}{\exp(2\pi\nu/T)-1}\int_0^\pi \frac{d\theta\,\sin(\theta)}{\vert\mathpzc{v}_{\pmb{q},\lambda}\vert}\mathpzc{n}_\lambda^2.
\end{equation} {Here, $\nu_{\rm L}$ is a lower integration bound chosen to lie above the plasmon mass but below $\nu_-$ [see below Eq.~\eqref{resonantspectrum}]. The  upper frequency cutoff $\nu_{\rm H}=\sqrt{\mathfrak{b}/2}\nu_*$ is instead motivated by the range of validity of the LLL approximation within the polarization tensor. Since the effective theory retains only the $n=n'=0$ contribution, its predictions should not be extrapolated to energy scales at which higher Landau levels may become relevant. We impose this upper cutoff consistently throughout the calculations.} For $T>T_{*}$  an almost  complete asymmetry   $\approx100\%$  is reached between the two photon species regardless of $B$. At low temperatures $T<T_*$, the results indicate that  $N_2=N_3\varepsilon_\parallel/\varepsilon_\perp$ exceeds $N_3/V=\zeta(3) T^3/\pi^2$ by increasing $B$  no matter the value of $T$, i.e., the magnetic field opens a channel that counteracts the decreasing of $N_\lambda$ due to the temperature's drop. 

The fraction  of slow $\gamma$ quanta  $\Delta N_2/N_2$  that occupies the resonance---$\mathpzc{v}\ll1$---is depicted  in Fig.~\ref{fig:4}(c).  It  shows that  for $T > T_{*}$,  the population of  this thermal state occurs copiously, resembling  a many-body condensate. To understand the exhibited  behavior, we first establish the crossover temperature as the  value at which the $T^3$-shaped tail of the density of mode-2 photons  equals its resonant contribution [$N_{2,\mathrm{res}}(T_*)/V\approx\mathpzc{U}_{2,\mathrm{res}}(T_*)/2m$]:  
\begin{equation}\label{crossoverT}
N_3(T_*)\frac{\varepsilon_\parallel(0)}{\varepsilon_\perp(0)}=N_{2,\mathrm{res}}(T_*).
\end{equation}  This transcendental equation can be solved numerically. For $\mathfrak{b}=100-1000$, we obtain $T_* \simeq(0.11-0.14)\,m$. The fraction  of mode-2 photons occupying the resonance is then 
\begin{equation}
\begin{split}
\frac{\Delta N_{2}}{N_2}\simeq \frac{N_{2,\mathrm{res}}(T)}{N_3(T)\frac{\varepsilon_\parallel(0)}{\varepsilon_\perp(0)}+N_{2,\mathrm{res}}(T)}.
\end{split}
\end{equation}Taking into account  the defining equation for the crossover temperature  [see Eq.~\eqref{crossoverT}], we end up with
\begin{equation}\label{fractionaaprox}
\begin{split}
\frac{\Delta N_{2}}{N_2}&\simeq \Bigg[1+\Big(\frac{T}{T_*}\Big)^3\frac{\exp(2m/T)-1}{\exp(2m/T_*)-1}\Bigg]^{-1}.
\end{split}
\end{equation}For $T\ll T_*$ the fraction of mode-2 photons occupying the state  $\omega=2m$ is exponentially suppressed $\Delta N_2/N_2\sim \exp(-2m/T)$, whereas at $T=T_*$,  $\Delta N_2/N_2=1/2$. For $T \approx (2-5)T_*$,  $\Delta N_2/ N_2\to 1$; shortly thereafter, it begins to decrease slowly. We remark, however,  that Eqs.~\eqref{crossoverT}-\eqref{fractionaaprox} are reliable provided that $T \lesssim m$.} 

Certainly, one expects qualitatively new effects once $T$ becomes comparable to $\sqrt{\vert eB\vert}$. In this regime, the thermal photon distribution can increasingly populate energies close to the resonance associated with the second pair-production threshold located at $q_0^2-q_\parallel^2=m^2[\sqrt{1+2\mathfrak{b}}+1]^2\approx 2m^2\mathfrak{b}$, whereas such a  contribution is exponentially suppressed in the previously considered  temperature range. Since all $\Pi_{\alpha\beta}$-eigenvalues  develop singular behavior near this threshold, the corresponding van Hove singularity could affect  mode 2 and 3 simultaneously. A reliable treatment of this regime lies beyond the present approximation and requires the full finite-temperature field-theory framework. In particular, one must account for the longitudinal collective  excitation and for the medium-induced contributions associated with transitions among different Landau levels of electrons and positrons. These processes introduce additional kinematic singularities and may lead to further spikes in the magnetized  photon thermal spectrum.

We stress that  the resonant quasi-condensation of photons found in this study does not constitute a Bose-Einstein condensate (BEC), as the spectral divergence results from a kinematic factor. This is further evidenced by the fact that photons occupying the energy  state  $\omega=2m$ are not associated with a unique value of $q_\perp$, which leads to incoherence of the wave packet in the plane perpendicular to the field. The onset of slow-photon quasi-condensation is clearly visible via the solid curves  in Fig.~\ref{fig:4}(d), which exhibits an abrupt increase in the {volumetric} heat capacity  $C_V=\partial \mathpzc{U}/\partial T\vert_{V}$ as the occupation approaches its maximum value $\Delta N_2/N_2\to1$. To highlight the effect of this new phase, the $C_V$ is normalized to the standard photon result, $C_0=4\pi^2T^3/15$. {Consistently with Eq.~\eqref{wTdependence}, the volumetric heat capacity in the resonance-dominated regime is practically insensitive to the temperature dependence of the vacuum contribution to the internal energy.} Its behavior provides strong evidence that the photon system enters a regime of macroscopic condensate formation, where energy fluctuations are enhanced by the redistribution of photons between the thermal and quasi-condensed components. For comparison, we include the heat-capacity contribution of a charge-symmetric electron-positron gas confined to the LLL (dashed curves). These results were  obtained from the finite-temperature one-loop thermodynamic potential in a magnetic field derived in Ref.~\cite{Chaichian:1999gd}  [see also Ref.~\cite{Ferrer:2010}], with the chemical potential set to zero:
\begin{equation}
\Omega_{e^-e^+}^{\mathrm{st}}=-\frac{m^2\mathfrak{b}V}{2\pi^2\beta}\int_{-\infty}^{+\infty}dp_\parallel\,\ln\Big[1+\exp\Big(-\beta\sqrt{p_\parallel^2+m^2}\Big)\Big]. 
\end{equation}As a result, the associated  internal energy density reads $\mathpzc{U}_{e^-e^+}^{\mathrm{st}}=\frac{m^2\mathfrak{b}}{2\pi^2}\int_{-\infty}^{+\infty}dp_\parallel\, p_0\, n_{e^-}(p_0)$, whereas the {volumetric}  heat capacity is
\begin{equation}
C_V^{(e^-e^+)}=\frac{m^2\mathfrak{b}\beta^2}{2\pi^2}\int_{-\infty}^{+\infty}dp_\parallel\,p_0^2\, n_{e^-}^2(p_0)\exp(\beta p_0)
\end{equation}with $p_0=\sqrt{p_\parallel^2+m^2}$. Figure~\ref{fig:4}(d) shows that the photon contribution remains dominant throughout the temperature range considered. In general, the outcomes exhibited in Fig.~\ref{fig:4}  provide evidence that, in the quasi-condensed phase, the thermal photon bath acts as a heat reservoir.  Indeed, at $T=0.5 m$ and $\mathfrak{b}=100$, the energy density stored in this phase is $\mathpzc{U}_2^{\mathrm{st}}\approx 8.2\times 10^{25}\;\rm erg/cm^3$. {For comparison, the  energy density linked to the external field  is $\frac{1}{2}B^2\approx 7.8\times 10^{29}\,\rm erg/cm^3$.} Taking a spherical volume characterized by radius $R=1\,\rm km$, the corresponding  internal energy linked to the thermal radiation  $(\mathpzc{U}_2^{\mathrm{st}}+\mathpzc{U}_3^{\mathrm{st}})V\approx 3.43\times 10^{41}\;\rm erg$  turns out to be  within the  peak luminosity of  intermediate  bursts $\sim 10^{41}-10^{43}\;\rm erg$ of magnetar flares, i.e.,  fireballs  composed of strongly  coupled  $\gamma\, e^{-}e^+$ plasma \cite{turola,Kaspi,Wada}. We remark that, as shown in Fig.~\ref{fig:4}(d), a naive treatment of the thermal radiation in the fireball based on the standard blackbody formula significantly underestimates its contribution to the heat capacity. Our results indicate that, for $\mathfrak{b}=100$  and $0.2\,m<T< m$, the thermal-radiation contribution to the heat capacity dominates over  that of the $e^-e^+$ gas. {Below $T<0.2\, m$ and $\mathfrak{b}=100$, the contribution from the latter becomes dominant. Thus, contrary to the naive expectation of electron-positron dominance, our results indicate a transition from a slow-cooling regime, driven by the quasi-condensation of thermal photons, to a faster-cooling scenario dominated by the $e^-e^+$ gas. This change in the temperature evolution may leave an observable imprint on the burst cooling curves, providing a potential signature that could be tested against observational data.}

\begin{figure}
\begin{center}
\hspace{.2cm}
\includegraphics[width=0.45\textwidth]{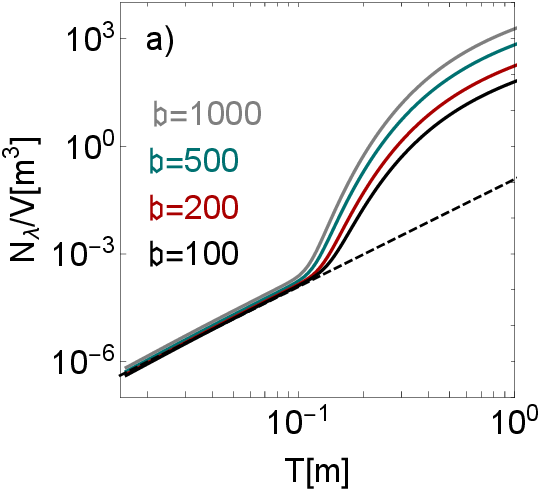}
\hspace{.3cm}
\includegraphics[width=0.45\textwidth]{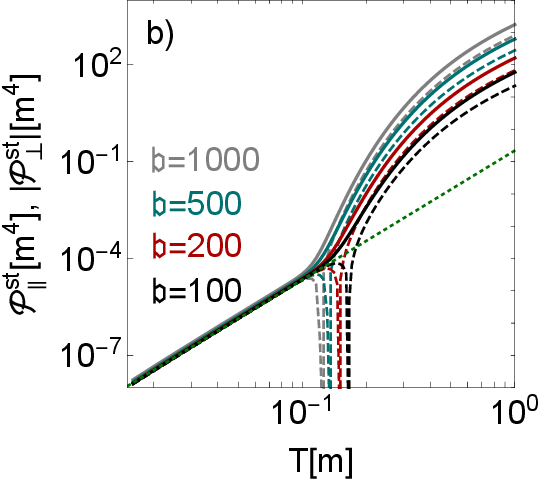}
\hspace{1.7cm}
\includegraphics[width=0.45\textwidth]{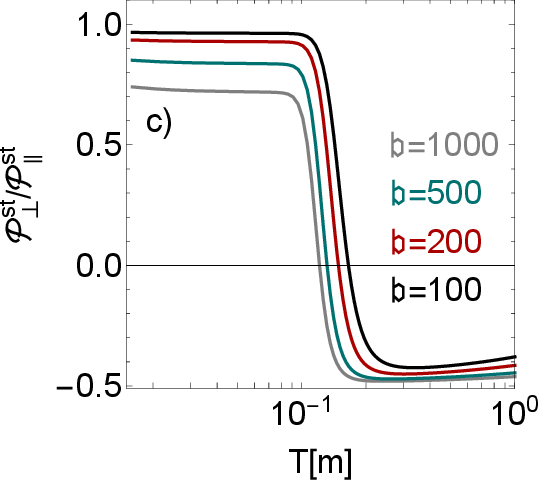}
\hspace{.7cm}
\includegraphics[width=0.46\textwidth]{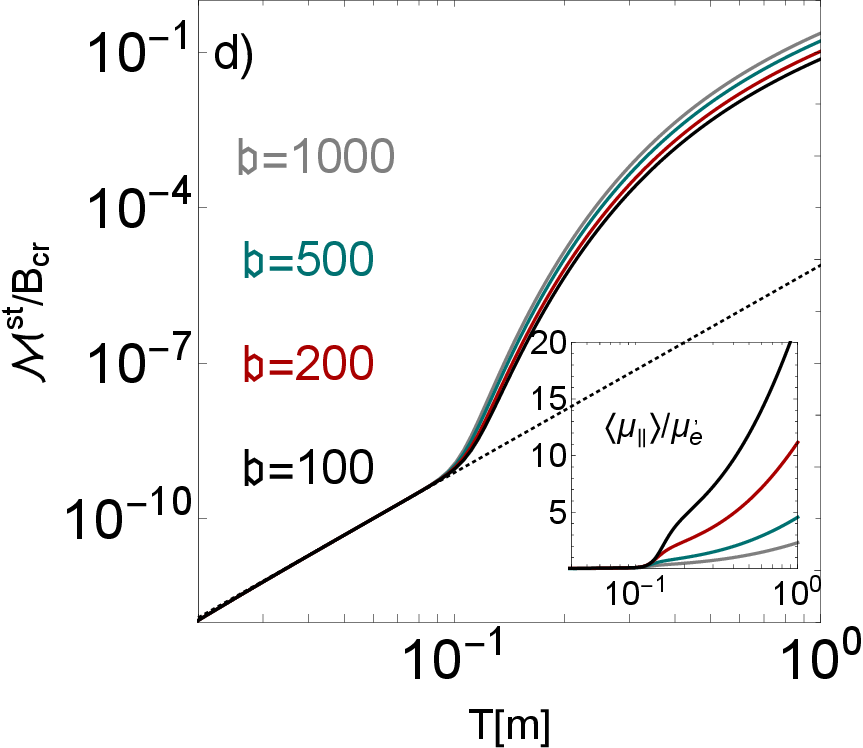}
\caption{(a)  Phase diagram for heat radiation (solid lines). The dashed line describes the mean number of mode-3 photons which scales with $T^3$. (b) {Parallel pressure (solid curves) and absolute value of the perpendicular pressure (dashed curves) as functions of temperature for different values of  $\mathfrak{b}$. The green dotted  line corresponds to the classical expression $\mathpzc{P}^{\rm st}=\frac{1}{3}\mathpzc{U}^{\rm st}=\frac{2}{3}\mathpzc{U}_3^{\rm st}$. The abrupt change in slope of $\vert \mathpzc{P}_\perp\vert$ around $T_*$ reflects the sign change of the perpendicular pressure: $\mathpzc{P}^{\rm st}_\perp>0$ for $T<T_{*}$, whereas  $\mathpzc{P}^{\rm st}_\perp<0$ for   $T>T_{*}$. (c) Ratio of the statistical pressures.  (d) Magnetization density of the statistical photon ensemble as a function of temperature.  The dotted line shows the infrared asymptotic behavior, given by   $\mathcal{M}_{\rm inf}^{\rm st}=\frac{2\pi^2}{135} \alpha^2\frac{T}{m}B_{\rm cr}$. The inset displays the temperature dependence of the thermally averaged photon magnetic moment $\langle \mu_\gamma \rangle$, normalized to the electron anomalous magnetic moment $\mu_e^\prime=\frac{\alpha}{2\pi}\frac{e}{2m}$. The results shown in  all panels  were obtained for a fixed value of $L_\parallel=1\,\rm km$.}}
\label{f5}
\end{center}
\end{figure}

The crossover and quasi-condensation of the slow thermal light state are also illustrated in Fig.~\ref{f5}(a), which shows how the photon number evolves with  $T$.  On the left side of  $T_*\approx 0.1 m$, $N_2$ shows a $T^3$-dependence. However, on its right, the $T$-dependence  is no longer of this type. As a result, at $T\approx 0.5\, m$,  ($T\approx 3\times 10^{9}\, \rm K$) and $\mathfrak{b}=10^2$ ($B=4.4\times 10^{15}\;\rm G$), the density $N_2/V\approx 1.25\times10^{32}\; \rm cm^{-3}$ exceeds  $N_3/V\approx 2.43\times 10^{29} \,\rm cm^{-3}$  by three orders of magnitude. To place this number in the context of an intermediate burst fireball, we emphasize that the above photon density is comparable to the equilibrium electron-positron pair density  $N_{e^+e^-}/V\sim 10^{32}\, \rm cm^{-3}$, which is well approximated by a charge-symmetric  plasma,  unless a substantial amount of baryons is loaded \cite{Duncan,Ioka}. We note that in the former scenario, the  chemical potential linked to  electrons and positrons vanishes [$\mu=0$]  and the finite-temperature Pauli-blocking factor entering in $\varkappa_2$ [see below Eq.~\eqref{eigenvalue2app}]  reduces to  $1-2n_{e^-}(\omega/2)$.  

{Figure~\ref{f5}(b) shows the temperature dependence of the statistical contributions to the parallel  $\mathpzc{P}_\parallel^{\rm st}$ (solid curves) and perpendicular  $\mathpzc{P}_\perp^{\rm st}$ (dashed curves) pressures for different magnetic field strengths. The results exhibited were obtained assuming a constant coherence length  $L_\parallel$. For better comparison, the absolute value of the transverse component is displayed.  Below the crossover temperature ($T\ll T_*$), both components are positive and follow  the relations 
\begin{equation}\label{lowtpressure}
\mathpzc{P}_{\parallel}^{\rm st}\approx\frac{1}{3}\mathpzc{U}_3^{\mathrm{st}}\Bigg[1+\frac{\varepsilon_\parallel(0)}{\varepsilon_\perp(0)}\Bigg],\qquad \mathpzc{P}_{\perp}^{\rm st}\approx\frac{2}{3}\mathpzc{U}_3^{\mathrm{st}},
\end{equation} approximately.   
In the limit of $B\to0$, and thus $\varepsilon_\parallel(0)/\varepsilon_\perp(0)\to1$,  the expressions above reduce  to the classical formula  $\mathpzc{P}_\parallel^{\rm st}=\mathpzc{P}_\perp^{\rm st}=\mathpzc{P}^{\rm st}=\frac{2}{3}\mathpzc{U}_3^{\mathrm{st}}$  [green dotted curves in  Fig.~\ref{f5}(b)].  Above $T_*$, the parallel pressure remains positive ($\mathpzc{P}_\parallel^{\rm st}>0$), while the perpendicular component becomes negative ($\mathpzc{P}_\perp^{\rm st}<0$).   Its continuous passage through zero and subsequent sign change account for the pronounced change in slope of the dashed curves representing  $\vert\mathpzc{P}_\perp^{\rm st}\vert$. In this quasi-condensed regime ($T>T_*$), both   statistical pressure components deviate significantly from their zero-field behavior and exhibit signs opposite to those of the corresponding Maxwell contributions  [see  Eq.~\eqref{EoS}], i.e., $\mathpzc{P}_\parallel^{\rm max}= -\frac{1}{2}B^2$ and $\mathpzc{P}_\perp^{\rm max}\approx +\frac{1}{2}B^2$:  the negative $\mathpzc{P}_\perp^{\rm st}$  favors contraction perpendicular to $\pmb{B}$, while the positive $\mathpzc{P}_\parallel^{\rm st}$ favors expansion along the field lines.}

In Fig.~\ref{f5}(c), we show the temperature dependence of $\mathpzc{P}_\perp^{\rm st}$ components, normalized to the corresponding $\mathpzc{P}_\parallel^{\rm st}$. The behavior at $T<T_*$  agrees with the expression that follows from Eq.~\eqref{lowtpressure}, i.e. $\mathpzc{P}_\perp^{\rm st}/\mathpzc{P}_\parallel^{\rm st}\approx 2[1+\varepsilon_\parallel(0)/\varepsilon_\perp(0)]^{-1}$. The results display in addition that, in  the quasi-condensation regime ($T>T_*$),  the approximate relation  $\mathpzc P_\perp^{\rm st}\simeq -\frac{1}{2}\mathpzc P_\parallel^{\rm st}$ holds. This behavior can be understood from the dominance of the resonant contribution to the statistical free energy, which is well approximated by 
\begin{equation}
\Omega_{\rm res}^{\rm st}(B,T)\approx \frac{m^3 \mathfrak{b}^{3/2}TV}{\pi^{2}}\sqrt{\frac{1}{2}W_0\left(\alpha\frac{L_\parallel}{\lambda}\right)}\ln\left(1-e^{-2m/T}\right).
\end{equation}with $\alpha\to\alpha\tanh(\frac{m}{2T})$. Since $\Omega_{\rm res}^{\rm st}\propto B^{3/2}$, the  magnetization is $\mathpzc{M}_{\rm res}^{\rm st}(B,T)=-\partial\Omega_{\rm res}^{\rm st}/\partial B=-3\Omega_{\rm res}^{\rm st}/2B>0$, and is proportional to $\sqrt{B}$.  As a result,   $ \mathpzc{M}_{\rm res}^{\rm st}B\approx 3\mathpzc{P}_{\parallel,\rm res}^{\rm st} V/2$, where we have used $\mathpzc{P}_{\parallel,\rm res}^{\rm st}\approx-\Omega_{\rm res}^{\rm st}/V$. Substituting this result into the pressure anisotropy relation, $\mathpzc{P}_{\perp,\rm res}^{\rm st}V=\mathpzc{P}_{\parallel,\rm res}^{\rm st}V-\mathpzc{M}_{\rm res}^{\rm st}B$, immediately yields $\mathpzc{P}_{\perp,\rm res}^{\rm st}\approx-\mathpzc{P}_{\parallel,\rm res}^{\rm st}/2$ for $T_*<T\lesssim m$. These results should be contrasted with the contribution of the remaining LLL vacuum term [see  Eq.~\eqref{vacuumspectrum}]:
\begin{equation}
\Omega_{\rm LLL}^{\rm vac}=-2\pi^2\int_{\nu_{\rm L}}^{\nu_{\rm H}}d\nu\,\nu^3\int_0^\pi d\theta\frac{\mathpzc{n}_2^2\sin\theta}{\vert\mathpzc{v}_{\pmb{q},2}\vert}(\mathpzc{n}_2-1).
\end{equation}The results in Eqs.~\eqref{vacuumresonance}, \eqref{vacuumrtail}, and \eqref{leftvacuumtail} indicate that the \(\nu\)-integral is dominated by the most slowly decreasing contributions, namely the resonant part and the right-hand tail of the vacuum spectrum. Accordingly, the expression above can be approximated by
\begin{equation}
\Omega_{\rm LLL}^{\rm vac}\approx-\frac{m^4\mathfrak{b}^2 V}{2\pi^2}\left[W_0\left(\alpha \frac{L_\parallel}{\lambda_e}\right)+16\sqrt{2}\right].
\end{equation}This contribution modifies the coefficient of the Maxwell term, allowing the total free energy to be written as
\[
\Omega(B,T)\approx\frac{1}{2}VB^2\left\{1-\frac{e^2}{\pi^2} \left[W_0\Bigg(\alpha\frac{L_\parallel}{\lambda_e}\Bigg)+16\sqrt{2}\right]
\right\}+\Omega^{\rm st}(B,T).
\]At this stage, it is important to distinguish the dependence on $L_\parallel$ from that on an arbitrary ultraviolet regularization scale in conventional QED renormalization. Whereas the latter is introduced to regulate divergent loop integrals and is eliminated from physical predictions through renormalization, $L_\parallel$ characterizes the finite coherence length of the magnetic-field configuration. Its appearance in the Lambert function therefore reflects a physical scale of the system, rather than an ambiguity associated with the regularization procedure. Consequently, this dependence is not removed by the standard renormalization of the  field strength and charge. Indeed, the expression in curly brackets should instead be interpreted as a contribution to the effective magnetic susceptibility, which retains a dependence on the physical coherence length $L_\parallel$.

The above result shows that the LLL vacuum contribution modifies the effective magnetic energy stored in the system. Moreover, it gives rise to an anisotropic Casimir-like effect. In particular, at fixed magnetic-field coherence length $L_\parallel$, the longitudinal vacuum pressure is [$V=L_x L_y L_z$]
\[
\mathpzc{P}_{\parallel}^{\rm vac}
=-\frac{1}{L_xL_y}\left.\frac{\partial\Omega_{\rm LLL}^{\rm vac}}{\partial L_z}\right|_{L_\parallel}
=-\frac{\Omega_{\rm LLL}^{\rm vac}}{V}.
\] Since $\Omega_{\rm LLL}^{\rm vac}<0$, this contribution yields a positive longitudinal pressure, favoring expansion along the magnetic-field direction. This is opposite to the longitudinal pressure associated with the classical Maxwell contribution.  Moreover, as  $\Omega_{\rm LLL}^{\rm vac}\propto-B^2$, the associated contribution to the vacuum magnetization  is $
\mathpzc{M}_{\rm LLL}^{\rm vac}=-\partial\Omega_{\rm LLL}^{\rm vac}/\partial B=-2\Omega_{\rm LLL}^{\rm vac}/B>0$. Consequently, the transverse Casimir-like pressure is negative  with $\mathpzc{P}_{\perp}^{\rm vac}=-\mathpzc{P}_{\parallel}^{\rm vac}$, favoring contraction  in the plane perpendicular to $\pmb B$, in contrast  to  the corresponding Maxwell contribution. For an intermediate-burst fireball with a magnetic field $\mathfrak{b}=10^2$, the magnetic pressure parallel to $\pmb B$  is $\vert \mathpzc{P}_{\parallel}^{\rm max}\vert=7.75\times10^{29}\,\rm{erg/cm^{3}}$, while the corresponding vacuum contribution is $\lvert\mathpzc{P}_{\parallel}^{\rm vac}\rvert=3.05\times10^{29}\,\mathrm{erg/cm^{3}}$. Thus, within the LLL  approximation, the vacuum contribution accounts for approximately $39\%$ of the magnetic pressure. By comparison, at $T=0.5\,m$, the absolute value of the statistical contributions  shown in Fig.~\ref{f5}(b), are smaller by four orders of magnitude $\mathpzc{P}_\parallel^{\rm st}\approx 5.24 \times10^{25}\,\mathrm{erg/cm^3}$ and $\vert \mathpzc{P}_\perp^{\rm st}\vert \approx2.18\times10^{25}\,\mathrm{erg/cm^3}$, respectively. 

The anisotropic response of the vacuum and the thermal photon gas is governed by the magnetization  which arises from the coupling between electromagnetic radiation and the quantum vacuum in a strong magnetic field. Vacuum polarization mediates this interaction, endowing photons with a magnetic moment $\pmb{\mu}_\lambda=-\pmb{\nabla}_{\pmb{B}} \omega_\lambda$. 
The thermal expectation value of its component parallel to $\pmb{B}$, expressed in units of the electron anomalous magnetic moment, $\mu_e^\prime=\frac{\alpha}{2\pi}\frac{e}{2m}$ \cite{Schwinger}, is shown in the inset of Fig.~\ref{f5}(d). By contrast, the perpendicular component, which would give rise to a torque on the electromagnetic radiation, vanishes upon thermal averaging because $\mu_{\perp}\propto q_\parallel$ \cite{mmps,Villalba-Chavez:2012pmx}.  The mean value of $\mu_{\parallel}$ exhibits distinct asymptotic behaviors below and above $T_*$. For $T<T_*$, it is given by
\begin{equation}
\langle\mu_\parallel\rangle\approx
\mu^\prime_e\frac{2\pi^4}{135\zeta(3)}
\frac{T}{m}
\frac{1}{1+\frac{\alpha}{3\pi}\mathfrak{b}},
\end{equation}
while for $T>T_*$, it takes the form
\begin{equation}
\langle\mu_\parallel\rangle\approx
\mu^\prime_e\frac{6\pi}{\alpha\mathfrak{b}}
\frac{T}{m}
\left[1-\exp(2m/T)\right]
\ln\left(1-e^{-2m/T}\right).
\end{equation}In both regimes, the mean photon anomalous magnetic moment decreases as the magnetic-field strength increases, consistent with the behavior shown in the inset of Fig.~\ref{f5}(d).  As shown in Fig.~\ref{f5}(d), the magnetization density $\mathcal{M}^{\rm st}(T)=\mathpzc{M}^{\rm st}/V$ remains positive throughout the temperature range considered, indicating a clear  paramagnetic response of the thermal photon ensemble.  Thus, in contrast to the matter sector---where the anomalous magnetic moment of charged fermions has been found to have a negligible impact on the equation of state \cite{EJFerrer}---the photon anomalous magnetic moment plays an important role in generating a sizable pressure anisotropy. For $T\sim0.5\, m$ and $\mathfrak{b}=10^2$---corresponding to $B=4.4\times 10^{15}\rm G$---we find that    $\mathcal{M}^{\rm st}\approx2.11\times 10^{11}\, \mathrm{G}$, whereas   $\mathcal{M}_{\rm LLL}^{\rm vac}\approx 2.05\times 10^{15}\,\rm G$.   

While in the surface of neutron stars and in pair-photon fireballs the magnetic field  is inhomogeneous,  its direction and magnitude could remain uniform over coherence domains larger than   $\lambda_e^3$ with $\lambda_e=m^{-1}$. Partitioning the space into these domains enables us to infer qualitative characteristics of the condensate that stem from the curved $\pmb{B}$-geometry.  An immediate consequence of  this sort of  ``locally constant field approximation'' is that the slow  $\gamma$ photons  gather and move along the  curved lines of force.  This process emulates the photon-capture effect predicted for curvature radiation in pulsar magnetospheres, a phenomenon central to their emission mechanism \cite{ShabadNature,ShabadAstroSpaSci,Herold,Bathia,Selym2}. However, unlike curvature radiation, the thermal quanta in the condensate experience a high $\mathpzc{n}_2$, making their escape from the strong $B$-regions improbable. These conditions promote total internal reflection of $\gamma$ radiation when it   attempts to traverse from a strong (high)   to a weak (low) field ($\mathpzc{n}_2$)  domain. This retention process is even more favorable, as the captured photons move with a velocity  $\mathpzc{v}_{\mathrm{rms}}=\sqrt{\langle\mathpzc{v}_2^2\rangle}\sim 10^{-10}$ insufficient to overcome the star's escape velocity  $v_{\mathrm{esc}}=\sqrt{2G M_\star/R_\star}\approx 0.5$   ($M_\star=1.4 M_{\odot}$ and $R_\star=10\,\rm km$) [red  dashed line in  Fig.~\ref{fig:3t}(c)].  As a result,  the condensate freezes in the  medium  while mode-3 photons propagate along straight lines and decay {in the} high environment opacity via  $\gamma_3\to\gamma_2^\prime+\gamma_2^{\prime\prime}$ \cite{ShabadAstroSpaSci,Holger,AdlerPRL1}. {It should be noted that the plasma opens the additional splitting channel $\gamma_2\to\gamma_3^\prime+\gamma_3^{\prime\prime}$, which is absent in a magnetized vacuum. However, as shown in Ref.~\cite{Chistyakov:2012ms}, the associated absorption rate is suppressed when the energy of the initial mode-2 photon is close to that at which slow-photon quasi-condensation occurs.}

\section{Conclusions \label{conclusions}}

To summarize, the quantization of nonlocal electrodynamics with anisotropy induced by a {super-critical} constant external magnetic field has been carried out within the path-integral formalism. This approach proves advantageous over canonical quantization, for which a consistent implementation is hindered by the absence of a well-defined symplectic structure in the presence of memory effects.  We further verified that Hermitian, positive-definite anisotropic optical tensors depending on the coordinate difference $x-\tilde{x}$ ensure stability, unitarity, and   causality.  {Local commutativity was shown for certain spacelike sectors, whereas in other regions  this  principle imposes further functional constraints on the polarization tensor}. The corresponding partition function has been established, and it has been shown that the thermodynamic observables that follow from it  can alternatively be obtained from a quasiparticle approximation in which the optical tensors are local in time while remaining nonlocal in space. We have argued that this treatment facilitates canonical quantization since standard Poisson brackets can be introduced despite the spatial nonlocality of the effective Lagrangian. The implemented effective thermal description  relies on the zero-temperature vacuum polarization tensor and is therefore expected to provide an accurate description of a cold or  lukewarm electron-positron plasma due to the dominance of the  cyclotron resonance that the second propagating mode experiences near the first creation threshold of a free electron-positron pair.
  
Conditions for achieving a quasi-condensation of  transparent $\gamma$-photons have been outlined.  We have argued that the constraints imposed by causality, unitarity, and transparency, together with the assumption of a monotonically increasing dispersion relation, allow the photon dispersion law for propagation transverse to the external magnetic field to flatten at large momenta, asymptotically approaching the first pair-production threshold. As argued above, this flattening gives rise to a singularity in the DOS, which in turn modifies the blackbody spectrum. Once this singularity is reached, the modified Planck distribution indicates a macroscopic enhancement of the occupation of the corresponding photon states. This behavior persists at the one-loop level. By accounting for the finite coherence length of the background magnetic field, we regularize the DOS singularity and obtain well-defined macroscopic observables. The fact that the described mechanism is a general mathematical consequence resulting from combining Bose-Einstein statistics and a divergence in the DOS  highlights its universal nature. The unveiled  photon quasi-condensation differs from that accomplished  experimentally  \cite{KlaersNatPhys,Klaers,KlaersNatComm,Weill1,Weill2,Barland,Schofield}, and from other theoretical approaches based on plasma  physics \cite{Terca1,Terca2} in that the effective mass induced on the photon excitation  is solely driven by the polarization of the quantum vacuum.  Furthermore, its sustainability is closely connected to field-induced vacuum birefringence. This phenomenon leads to a strong imbalance in photon species, thereby enabling the attainment of suitable densities, temperatures, and fields.  

A phenomenological characterization of the associated crossover through phase diagrams has been presented in the final part of our investigation. We have estimated the heat capacity of the predicted  quasi-condensate of  slow thermal  $\gamma$ photons and applied the result to magnetar fireball bursts.  Comparing this quantity  with that of a charge-symmetric electron-positron gas, we found that in certain circumstances they  become comparable,  which may affect magnetar pair-photon fireballs, subject to future transport and lifetime calculations. This novel strong-field  QED phenomenon warrants further investigation, particularly in the context of pre-Big Bang nucleosynthesis epochs [$T\gtrsim 10 m$]. During these periods, temperature and magnetic-field conditions may have favored the formation of a quasi-condensed hard-$\gamma$ radiation phase due to higher pair-production thresholds. However, pursuing research in this direction would require  tools beyond the implemented effective description, as the condition $T^2\sim \vert eB\vert$ is expected to hold in such cosmological eras, assuming simultaneous adiabatic expansion and magnetic flux freezing in the universe.

\section{ Acknowledgments}

RE acknowledges funding by the Deutsche Forschungsgemeinschaft (DFG, German Research Foundation),  under Germany's Excellence Strategy -- Cluster of Excellence Matter and Light for  Quantum Computing (ML4Q) EXC 2004/2 -- 390534769.  CM thanks DFG for funding of Grant No. 392856280 within the Research Unit FOR 2783/2 ``Probing the Quantum Vacuum at the High-Intensity Frontier''.

\bigskip

{\bf Open Access Statement} --- For the purpose of open access, the authors have applied a Creative Commons Attribution (CC BY) license  to any Author Accepted Manuscript version arising.

\bigskip
{\bf Research Data Access Statement} ---  The data generated for this manuscript and the software used to generate it will be made available on reasonable request.

 \appendix
  \section{Integration over transverse momentum\label{AppA}}
 
 We detail the functional integration over the transverse momentum in the canonical partition function [see  Eq.~\eqref{intpathrtr}]. To this end, we write
 \begin{equation}
 \begin{split}
 &\mathpzc{Z}=\oint \mathpzc{D}\pmb{a}_{\mathrm{tr}}\,\bar{\mathpzc{Z}}\,\exp\Big[-\frac{1}{2}\int_{x,\tilde{x}} \,b_{i}(x)\mu_{ij}^{-1}(x,\tilde{x})b_j(\tilde{x})\Big]\\
 &\bar{\mathpzc{Z}}=\int \mathpzc{D}\pmb{\pi}_{\mathrm{tr}}\exp\Big[-\frac{1}{2}\int_{x,\tilde{x}} \,\pi_{\mathrm{tr},i}(x)\varepsilon_{ij}^{-1}(x,\tilde{x})\pi_{\mathrm{tr},j}(\tilde{x})+i\int_x\pmb{\pi}_{\mathrm{tr}}(x)\cdot\partial_\tau\pmb{a}_{\mathrm{tr}}(x)\Big].
 \end{split}
 \end{equation}For notational simplicity, the Euclidean index of the optical tensors will be omitted in what follows. To properly account for the two-dimensional structure  of the transverse subspace on $\varepsilon^{-1}_{ij}$, we exploit the idempotent nature  of  $\mathbb{T}_{ij}(x,x^\prime)$ so that
\begin{equation*}
\begin{split}
&\bar{\mathpzc{Z}}=\int\mathpzc{D}\pmb{\pi}_{\mathrm{tr}}\exp\Big[-\int_{x,\tilde{x}}\, \Big\{\frac{1}{2}\pi_{\mathrm{tr},i}(x)[\mathbb{T}\varepsilon^{-1}\mathbb{T}^{\mathrm{T}}]_{ij}(x,\tilde{x}) \pi_{\mathrm{tr},j}(\tilde{x})-i \pi_{\mathrm{tr},i}(x)\mathbb{T}_{ij}(x,\tilde{x})\partial_\tau a_{\mathrm{tr},j}(\tilde{x}\Big\}\Big].
\end{split}
\end{equation*}In this formula
\begin{equation*}
[\mathbb{T}\varepsilon^{-1}\mathbb{T}^{\mathrm{T}}]_{ij}(x,\tilde{x})=\int_{y,\tilde{y}}\;\mathbb{T}_{ik}(x,y)\varepsilon^{-1}_{kl}(y,\tilde{y})\mathbb{T}_{lj}^{\mathrm{T}}(\tilde{y},\tilde{x})
\end{equation*} with $\mathbb{T}_{lj}^{\mathrm{T}}(\tilde{y},\tilde{x})=\mathbb{T}_{jl}(\tilde{x},\tilde{y})$. It is convenient to adopt a compact notation in which each Latin index collectively denotes both discrete and continuous variables. Repeated indices are understood to imply summation over discrete components as well as integration over the corresponding continuous variables. As a result
\begin{equation}\label{A2}
\begin{split}
\bar{\mathpzc{Z}}&=\int \mathpzc{D}\pmb{\pi}_{\mathrm{tr}}\exp\Big[-\frac{1}{2}\pi_{\mathrm{tr},i}[\mathbb{T}\varepsilon^{-1}\mathbb{T}^{\mathrm{T}}]_{ij}\pi_{\mathrm{tr},j}+i\pi_{\mathrm{tr},i}\mathbb{T}_{ij}\partial_{\tau_j} a_{\mathrm{tr},j}\Big].
\end{split}
\end{equation}After completing the square, this expression becomes
\begin{equation}\label{A3}
\begin{split}
\bar{\mathpzc{Z}}&=\exp\Big[-\frac{1}{2}(\partial_{\tau_i}a_{\mathrm{tr},i})[\mathbb{T}^{\mathrm{T}}\varepsilon\mathbb{T}]_{ij}(\partial_{\tau_j}a_{\mathrm{tr},j})\Big]\int \mathpzc{D}\pmb{\Pi}\exp\Big[-\frac{1}{2}\Pi_{i}[\mathbb{T}\varepsilon^{-1}\mathbb{T}^{\mathrm{T}}]_{ij}\Pi_{j}\Big],
\end{split}
\end{equation} where $\Pi_i=\pi_{\mathrm{tr},i}-i[\mathbb{T}^{\mathrm{T}}\varepsilon\mathbb{T}]_{ij}\mathbb{T}_{jk}\partial_{\tau_k}a_{\mathrm{tr},k}$ has been adopted as the integration variable.  Noteworthy, the functional integration over $\pmb{\Pi}$ is done completely within one of the disjoint pieces $\mathcal{T}_{\pmb{q}}$  of the transverse Hilbert space.

In verifying that Eq.~\eqref{A3} is equivalent to Eq.~\eqref{A2}, it is useful to employ the identity 
$[\mathbb{T}\varepsilon^{-1}\mathbb{T}^{\mathrm{T}}]_{il}[\mathbb{T}^{\mathrm{T}}\varepsilon\mathbb{T}]_{lj}=\mathbb{T}_{ij}$,  which  can be easily proven by using the idempotency of the transverse projector [$\mathbb{T}^2=\mathbb{T}$]  together with its self-adjointness feature [$\mathbb{T}^{\mathrm{T}}\varepsilon=\varepsilon\mathbb{T}$] with respect to the dielectric tensor.  We remark that   
\begin{equation}
\mathbb{T}\varepsilon^{-1}\mathbb{T}^{\mathrm{T}}:\mathcal{T}_{\pmb{q}}\to\mathcal{T}_{\pmb{q}},\qquad\mathbb{T}^{\mathrm{T}}\varepsilon\mathbb{T}:\mathcal{T}_{\pmb{\varepsilon q}}\to \mathcal{T}_{\pmb{\varepsilon q}},
\end{equation} and that both objects are singular in $\mathbb{R}^3$. This can  be verified by expanding the former (latter) in the  basis $\{\pmb{\mathpzc{s}}^{\mathrm{L}}\}\in\mathbb{R}^3 $ ($\{\pmb{\mathpzc{s}}^{\mathrm{R}}\}\in\mathbb{R}^3$):
\begin{equation}
\begin{split}
&[\mathbb{T}\varepsilon^{-1}\mathbb{T}^{\mathrm{T}}]_{ij}=\varepsilon^{\mathrm{L}}_{\lambda,\bar{\lambda}}\,\mathpzc{s}_{i,\lambda}^{\mathrm{R}}\mathpzc{s}_{j,\bar{\lambda}}^{\mathrm{R}},\; \;\; \varepsilon^{\mathrm{L}}_{\lambda,\bar{\lambda}}=\mathpzc{s}_{i,\lambda}^{\mathrm{L}} \varepsilon^{-1}_{ij}\mathpzc{s}_{j,\bar{\lambda}}^{\mathrm{L}}\\
&[\mathbb{T}^{\mathrm{T}}\varepsilon\mathbb{T}]_{ij}=\varepsilon^{\mathrm{R}}_{\lambda,\bar{\lambda}}\,\mathpzc{s}_{i,\lambda}^{\mathrm{L}}\mathpzc{s}_{j,\bar{\lambda}}^{\mathrm{L}},\qquad \varepsilon^{\mathrm{R}}_{\lambda,\bar{\lambda}}= \mathpzc{s}_{i,\lambda}^{\mathrm{R}}\varepsilon_{ij}\mathpzc{s}_{j,\bar{\lambda}}^{\mathrm{R}},
\end{split}
\end{equation} where summation over repeated indices is implied.  It is worth noting   that  $\mathbb{T}\mathpzc{s}^\mathrm{R}_{1}=\mathbb{T}^{\mathrm{T}}\mathpzc{s}^\mathrm{L}_{1}=0$ renders $\varepsilon^{\mathrm{L}}_{\lambda,1}=\varepsilon^{\mathrm{L}}_{1,\bar{\lambda}}=\varepsilon^{\mathrm{R}}_{\lambda,1}=\varepsilon^{\mathrm{R}}_{1,\bar{\lambda}}=0$.  As a result  
\[
\mathrm{det}[\mathbb{T}\varepsilon^{-1}\mathbb{T}^{\mathrm{T}}]_{\mathbb{R}^3}=\mathrm{det}[\mathbb{T}^{\mathrm{T}}\varepsilon\mathbb{T}]_{\mathbb{R}^3}=0.
\] By contrast, the  block-diagonal  matrices spanned by $\{\pmb{\mathpzc{s}}_2^{\mathrm{L}},\pmb{\mathpzc{s}}_3^{\mathrm{L}}\}\in\mathcal{T}_{\pmb{q}}$ and $\{\pmb{\mathpzc{s}}_2^{\mathrm{R}},\pmb{\mathpzc{s}}_3^{\mathrm{R}}\}\in\mathcal{T}_{\pmb{\varepsilon q}}$ with $\mathbb{T}\pmb{\mathpzc{s}}_{2,3}^{\mathrm{R}}=\pmb{\mathpzc{s}}_{2,3}^{\mathrm{R}}$ and $\mathbb{T}^{\mathrm{T}}\pmb{\mathpzc{s}}_{2,3}^{\mathrm{L}}=\pmb{\mathpzc{s}}_{2,3}^{\mathrm{L}}$ read 
{\begin{equation}\label{2Despilons}
\begin{split}
\varepsilon_{\lambda\bar{\lambda}}^{\mathrm{L}}(q)=\varepsilon_{\mathrm{eff}}^{-1}\delta_{\lambda\bar{\lambda}}\delta_{\bar{\lambda}2}+\varepsilon_\perp^{-1}\delta_{\lambda\bar{\lambda}}\delta_{\bar{\lambda}3},\qquad
\varepsilon^{\mathrm{R}}_{\lambda\bar{\lambda}}(q)=\varepsilon_{\mathrm{eff}}\delta_{\lambda\bar{\lambda}}\delta_{\bar{\lambda}2}+\varepsilon_\perp \delta_{\lambda\bar{\lambda}}\delta_{\bar{\lambda}3},
\end{split}
\end{equation} }and  it is verified that   $\varepsilon^{\mathrm{L}}_{\lambda \lambda^\prime}\varepsilon^{\mathrm{R}}_{\lambda^\prime\bar{\lambda}}=\delta_{\lambda\bar{\lambda}}$. 

We next integrate out $\pmb{\Pi}$ in Eq.~\eqref{A3}. The result can be formally written as 
\begin{equation*}
\begin{split}
\int \mathpzc{D}\pmb{\Pi}\exp\Big[-\frac{1}{2}\Pi_{i}[\mathbb{T}\varepsilon^{-1}\mathbb{T}^{\mathrm{T}}]_{ij}\Pi_{j}\Big]=\big(\mathrm{det}[\mathbb{T}\varepsilon \mathbb{T}^{\mathrm{T}}]_{\mathcal{T}_{\pmb{q}}}\big)^{-1/2}.
\end{split}
\end{equation*}This result makes it possible to express the canonical partition function in the form given in Eq.~\eqref{Zcanonicalwithintegrationovera}.  The actual  calculation of the integral is performed  by Fourier expanding $\pmb{\Pi}(\pmb{x},\tau)$ in the basis that diagonalizes  
$\varepsilon_{\lambda,\tilde{\lambda}}^{\mathrm{L}}$:
\begin{equation}
\pmb{\Pi}(\pmb{x},\tau)=\frac{1}{\sqrt{V}}\sum_{\lambda=2,3}\sum_{q}\Tilde{\Pi}_\lambda(q)\pmb{\mathpzc{s}}_{\lambda}^{\mathrm{L}}(q)\exp(iqx)
\end{equation}with $q_\mu=(\pmb{q},q_4)$. We note that the integration measure acquires no nontrivial Jacobian factor because the transformation is unitary.  Consequently,
\begin{equation*}
\begin{split}
\int \mathpzc{D}\pmb{\Pi}\ldots&=\int \prod_{q,\lambda}\frac{d\tilde{\Pi}_{\lambda}(q)d\tilde{\Pi}^*_{\lambda}(q)}{(2\pi)^2}\exp\Big[-\frac{1}{2}\sum_{q,\lambda,\tilde{\lambda}} \tilde{\Pi}_\lambda^*(q) \varepsilon_{\lambda\tilde{\lambda}}^{\mathrm{L}}(q)\tilde{\Pi}_{\tilde{\lambda}}(q) \Big]\\&
=\mathpzc{N}\prod_{q}\sqrt{\varepsilon_{\mathrm{eff}}(q)\varepsilon_\perp(q)}.
\end{split}
\end{equation*}This result involves  an overall  numerical factor $\mathpzc{N}$ that is physically irrelevant.

\section{Integration over transverse fields \label{AppB}}

After integrating out the transverse momentum, the canonical partition function is still given by a functional Gaussian integral over the transverse fields:
\begin{equation}\label{B1}
\begin{split}
&\mathpzc{Z}=\prod_{q,\lambda}\sqrt{\varepsilon_{\lambda}(q)}\oint \mathpzc{D}\pmb{a}_{\mathrm{tr}}\, \exp\Big[-\frac{1}{2}a_{\mathrm{tr},i}\mathbb{K}_{\mathrm{E},ij}^{\mathrm{tr}}a_{\mathrm{tr},j}\Big].
\end{split}
\end{equation}Here {$\mathbb{K}_{\mathrm{E},ij}^{\mathrm{tr}}=-\partial_{\tau_i}^2[\mathbb{T}^{\mathrm{T}}\varepsilon\mathbb{T}]_{ij}-[\mathbb{T}^{\mathrm{T}}\mathsf{m}^2\mathbb{T}]_{ij}$ is the transverse kernel  in the Euclidean space with  $\mathsf{m}^2_{ij}=\epsilon_{ilk}\partial_{l}^{x_k}\partial_{m}^{x_k}(\mu^{\mathrm{E}})_{kn}^{-1}\epsilon_{nmj}$}.   The computation of the integral in Eq.~\eqref{B1} is then  similar to the previous one, except for the fact that the nontrivial part of the kernel acting on $\mathcal{T}_{\pmb{\varepsilon q}}$ provides the relevant contribution. As a consequence, we  can write symbolically 
\begin{equation}
\oint \mathpzc{D}\pmb{a}_{\mathrm{tr}}\ldots=(\mathrm{det}[\mathbb{K}_{\mathrm{E}}^{\mathrm{tr}}]_{\mathcal{T}_{\pmb{\varepsilon q}}})^{-1/2},
\end{equation}where an unessential factor has been ignored.

 In practice,  the functional determinant is determined by  performing  a Fourier expansion of $\pmb{a}_{\mathrm{tr}}(\pmb{x},\tau)$ in which the modes are decomposed  along the second and third vectors of the $\{\mathpzc{s}^{\mathrm{R}}\}$-basis:
\begin{equation}
\pmb{a}_{\mathrm{tr}}(\pmb{x},\tau)=\sqrt{\frac{\beta}{V}}\sum_{\lambda=2,3}\sum_{q}A_\lambda(q)\pmb{\mathpzc{s}}_\lambda^{\mathrm{R}}(q)\exp(iqx).
\end{equation}As a result, one ends up with
\begin{equation*}
\begin{split}
\oint \mathpzc{D}\pmb{a}_{\mathrm{tr}}\ldots&=\int \prod_{q,\lambda}dA_{\lambda}(q)dA^*_{\lambda}(q)\exp\Big[-\frac{1}{2}\beta^2\sum_{q,\lambda,\tilde{\lambda}} A_{\lambda}^*(q)\mathsf{K}_{\lambda\tilde{\lambda}}(q) A_{\lambda}(q) \Big],
\end{split}
\end{equation*}where $\mathsf{K}_{\lambda\tilde{\lambda}}(q)=\mathpzc{s}_{i,\lambda}^{\mathrm{R}}(q)\mathbb{K}_{\mathrm{E},ij}^{\mathrm{tr}}(q)\mathpzc{s}_{j,\tilde{\lambda}}^{\mathrm{R}}(q)$. As the contribution of the kernel that  contracts  with the electric field [see Eq.~\eqref{A3}] is diagonalized by  $\{\mathpzc{s}^{\mathrm{R}}\}\in \mathcal{T}_{\pmb{\varepsilon q}}$, it can be expressed as
\begin{equation}
\mathsf{K}_{\lambda\tilde{\lambda}}(q)=q_4^2\varepsilon_{\lambda\tilde{\lambda}}^{\mathrm{R}}(q)+\mathsf{m}^2_{\lambda\tilde{\lambda}}(q),
\end{equation}where the expression for $\varepsilon_{\lambda\tilde{\lambda}}^{\rm R}$ in  Eq.~\eqref{2Despilons} has been inserted and
\begin{equation}\label{eqm}
\begin{split}
\mathsf{m}_{\lambda\bar{\lambda}}^2(q)&=-\mathpzc{s}_{i,\lambda}^{\mathrm{R}}(q)\epsilon_{ilk}q_l\mu_{kn}^{-1}(q)\epsilon_{nmj}q_m\mathpzc{s}_{j,\bar{\lambda}}^{\mathrm{R}}(q)\\
&{=\varepsilon_{\mathrm{eff}}(q)w_2^2(q)\delta_{\lambda\bar{\lambda}}\delta_{\bar{\lambda}2}+\varepsilon_\perp(q)w_3^2(q)\delta_{\lambda\bar{\lambda}}\delta_{\bar{\lambda}3}.}
\end{split}
\end{equation}The above two formulas enable us to express the integral over $\pmb{a}_{\mathrm{tr}}$ in the following form
\begin{equation}
\begin{split}
\oint \mathpzc{D}\pmb{a}_{\mathrm{tr}}\ldots&=\int \prod_{q,\lambda}dA_{\lambda}(q)d A^*_{\lambda}(q)\exp\Big[-\frac{1}{2}\beta^2\sum_{q,\lambda} \varepsilon_{\lambda}(q)(q_4^2+w_\lambda^2)\vert \tilde{A}_{\lambda}(q)\vert^2 \Big]\\
&=\prod_{q,\lambda}\frac{\mathscr{N}}{\sqrt{\beta^2\varepsilon_\lambda(q)(q_4^2+w_\lambda^2(q))}},
\end{split}
\end{equation}where $\varepsilon_2(q)\equiv \varepsilon_{\mathrm{eff}}(q)$ and $\varepsilon_3(q)\equiv \varepsilon_{\perp}(q)$, whereas $\mathscr{N}$ is a numerical factor that can be ignored. Upon substituting this result into Eq.~\eqref{B1}, the prefactor $\sqrt{\varepsilon_\lambda(q)} $ cancels, leading to the expression for $\mathpzc{Z}$  in Eq.~\eqref{canonicalZgeneral}.



\begin{thebibliography}{93}

\expandafter\ifx\csname
natexlab\endcsname\relax\def\natexlab#1{#1}\fi
\expandafter\ifx\csname bibnamefont\endcsname\relax
  \def\bibnamefont#1{#1}\fi
\expandafter\ifx\csname bibfnamefont\endcsname\relax
  \def\bibfnamefont#1{#1}\fi
\expandafter\ifx\csname citenamefont\endcsname\relax
  \def\citenamefont#1{#1}\fi
\expandafter\ifx\csname url\endcsname\relax
  \def\url#1{\texttt{#1}}\fi
\expandafter\ifx\csname urlprefix\endcsname\relax\def\urlprefix{URL
}\fi \providecommand{\bibinfo}[2]{#2}
\providecommand{\eprint}[2][]{\url{#2}}


\bibitem{Batalin}
\bibinfo{author}{\bibfnamefont{I.~A.}~\bibnamefont{Batalin}}  
\bibnamefont{and}
\bibinfo{author}{\bibfnamefont{A.~E.}~\bibnamefont{Shabad}}, 
\bibinfo{Title}{Green's function of a photon in a constant homogeneous electromagnetic field of general form},
\bibinfo{journal}{Sov. Phys. JETP} \pmb{\bibinfo{volume}{33}}, 483 (1971);  [\bibinfo{journal}{Zh. \'Eksp. Teor. Fiz.} \pmb{\bibinfo{volume}{60}}, \bibinfo{pages}{894} (\bibinfo{year}{1971})].

\bibitem{Wu}
\bibinfo{author}{\bibfnamefont{Wu~Yang}~\bibnamefont{Tsai}}, 
\bibinfo{Title}{Vacuum polarization in homogeneous magnetic fields},
\bibinfo{journal}{Phys. Rev. D} \pmb{\bibinfo{volume}{10}},
\bibinfo{pages}{2699}  (\bibinfo{year}{1974}).

\bibitem{Baier}
\bibinfo{author}{\bibfnamefont{V.~N.}~\bibnamefont{Baier}}, 
\bibinfo{author}{\bibfnamefont{V.~M.}~\bibnamefont{Katkov}}, 
\bibnamefont{and}
\bibinfo{author}{\bibfnamefont{V.~M.}~\bibnamefont{Strakhovenko}}, 
\bibinfo{Title}{Operator approach to quantum electrodynamics in an external field. Electron loops},
\bibinfo{journal}{Sov. Phys. JETP}  \pmb{\bibinfo{volume}{41}},
\bibinfo{pages}{198}  (\bibinfo{year}{1975}); [\bibinfo{journal}{Zh. \'Eksp. Teor. Fiz.} \pmb{\bibinfo{volume}{68}},
\bibinfo{pages}{198} (\bibinfo{year}{1975})].

\bibitem{Urrutia}
\bibinfo{author}{\bibfnamefont{L.~F.}~\bibnamefont{Urrutia}}, 
\bibinfo{Title}{Vacuum polarization in parallel homogeneous electric and magnetic fields},
\bibinfo{journal}{Phys. Rev. D} \pmb{\bibinfo{volume}{17}},
\bibinfo{pages}{1977}  (\bibinfo{year}{1978}).

\bibitem{Hattori1}
\bibinfo{author}{\bibfnamefont{K.}~\bibnamefont{Hattori}} ~\bibnamefont{and}~\bibinfo{author}{\bibfnamefont{K.}~\bibnamefont{Itakura}}, 
\bibinfo{Title}{Vacuum birefringence in strong magnetic fields: (I) Photon polarization tensor with all the Landau levels},
\bibinfo{journal}{Ann. Phys. (Amsterdam)} \pmb{\bibinfo{volume}{330}},
\bibinfo{pages}{23} (\bibinfo{year}{2013}).

\bibitem{Hattori2}
\bibinfo{author}{\bibfnamefont{K.}~\bibnamefont{Hattori}} ~\bibnamefont{and}~\bibinfo{author}{\bibfnamefont{K.}~\bibnamefont{Itakura}}, 
\bibinfo{Title}{Vacuum birefringence in strong magnetic fields: (II) Complex refractive index from the lowest Landau level},
\bibinfo{journal}{Ann. Phys. (Amsterdam)} \pmb{\bibinfo{volume}{334}},
\bibinfo{pages}{58} (\bibinfo{year}{2013}).

\bibitem{Felix}
\bibinfo{author}{\bibfnamefont{F.}~\bibnamefont{Karbstein}}, 
\bibinfo{Title}{The photon polarization tensor in a homogeneous magnetic or electric field},
\bibinfo{journal}{Phys. Rev. D} \pmb{\bibinfo{volume}{88}},
\bibinfo{pages}{085033} (\bibinfo{year}{2013}).

\bibitem{ShabadLett}
\bibinfo{author}{\bibfnamefont{A.~E.}~\bibnamefont{Shabad}}, 
\bibinfo{Title}{Cyclotronic resonance in the vacuum polarization},
\bibinfo{journal}{Lett. Nuovo Cimento} \pmb{\bibinfo{volume}{2}},
\bibinfo{pages}{457} (\bibinfo{year}{1972}).

\bibitem{Shabad}
\bibinfo{author}{\bibfnamefont{A.~E.}~\bibnamefont{Shabad}}, 
\bibinfo{Title}{Photon dispersion in a strong magnetic field},
\bibinfo{journal}{Ann. Phys.} \pmb{\bibinfo{volume}{90}},
\bibinfo{pages}{166} (\bibinfo{year}{1975}).

\bibitem{Witte}
\bibinfo{author}{\bibfnamefont{N.~S.}~\bibnamefont{Witte}}, 
\bibinfo{Title}{Polarization of the magnetized scalar and spinor vacua},
\bibinfo{journal}{J. Phys. A} \pmb{\bibinfo{volume}{23}},
\bibinfo{pages}{5257} (\bibinfo{year}{1990}).

\bibitem{ShabadJETP}
\bibinfo{author}{\bibfnamefont{A.~E.}~\bibnamefont{Shabad}}, 
\bibinfo{Title}{Photon propagation in a supercritical magnetic field},
\bibinfo{journal}{Sov. Phys. JETP} \pmb{\bibinfo{volume}{98}},
\bibinfo{pages}{186} (\bibinfo{year}{2004}).

\bibitem{AdlerPRL1}
\bibinfo{author}{\bibfnamefont{S.~L.}~\bibnamefont{Adler}}, 
\bibinfo{author}{\bibfnamefont{J.~N.}~\bibnamefont{Bahcall}}, 
\bibinfo{author}{\bibfnamefont{G.~G.}~\bibnamefont{Callan}}, 
\bibnamefont{and}
\bibinfo{author}{\bibfnamefont{M.~N.}~\bibnamefont{Rosenbluth}}, 
\bibinfo{Title}{Photon splitting in a strong magnetic field},
\bibinfo{journal}{Phys. Rev. Lett.} \pmb{\bibinfo{volume}{25}},
\bibinfo{pages}{1061} (\bibinfo{year}{1970}).

\bibitem{Adler:1971wn}
\bibinfo{author}{\bibfnamefont{S.~L.}~\bibnamefont{Adler}},  
\bibinfo{Title}{Photon splitting and photon dispersion in a strong magnetic field},
\bibinfo{journal}{Annals Phys.} \pmb{\bibinfo{volume}{67}},
\bibinfo{pages}{599} (\bibinfo{year}{1971}).

\bibitem{Baring}
\bibinfo{author}{\bibfnamefont{M.~G.}~\bibnamefont{Baring}}, 
\bibinfo{Title}{Photon-splitting limits to the hardness of emission in strongly magnetized soft gamma repeaters},
\bibinfo{journal}{Astrophys. J. Lett.} \pmb{\bibinfo{volume}{440}},
\bibinfo{pages}{L69}  (\bibinfo{year}{1995}).

\bibitem{Baring:2000cr}
\bibinfo{author}{\bibfnamefont{M.~G.}~\bibnamefont{Baring}} 
\bibnamefont{and}
\bibinfo{author}{\bibfnamefont{A.~K.}~\bibnamefont{Harding}}, 
\bibinfo{Title}{Photon splitting and pair creation in highly magnetized pulsars},
\bibinfo{journal}{Astrophys. J.} \pmb{\bibinfo{volume}{547}},
\bibinfo{pages}{929}  (\bibinfo{year}{2001}).

\bibitem{Usov:2002df}
\bibinfo{author}{\bibfnamefont{V.~V.}~\bibnamefont{Usov}}, 
\bibinfo{Title}{Photon splitting in the superstrong magnetic fields of pulsars},
\bibinfo{journal}{Astrophys. J. Lett.} \pmb{\bibinfo{volume}{572}},
\bibinfo{pages}{L87}  (\bibinfo{year}{2002}).

{\bibitem{Harding}
\bibinfo{author}{\bibfnamefont{A.~K.}~\bibnamefont{Harding}}   \bibnamefont{and} 
\bibinfo{author}{\bibfnamefont{D.}~\bibnamefont{Lai}}, 
\bibinfo{tilte}{Physics of strongly magnetized neutron stars}, 
\bibinfo{journal}{Rep. Prog. Phys.} \textbf{\bibinfo{volume}{69}},
\bibinfo{pages}{2631} (\bibinfo{year}{2006}).}

\bibitem{Chistyakov:2012ms}
\bibinfo{author}{\bibfnamefont{M.~V.}~\bibnamefont{Chistyakov}}, 
\bibinfo{author}{\bibfnamefont{D.~A.}~\bibnamefont{Rumyantsev}}, \bibnamefont{and}
\bibinfo{author}{\bibfnamefont{N.~S.}~\bibnamefont{Stus'}}, 
\bibinfo{Title}{Photon splitting and Compton scattering in strongly magnetized hot plasma},
\bibinfo{journal}{Phys. Rev. D} \pmb{\bibinfo{volume}{86}},
\bibinfo{pages}{043007}  (\bibinfo{year}{2012}).

\bibitem{ShabadNature}
\bibinfo{author}{\bibfnamefont{A.~E.}~\bibnamefont{Shabad}} 
\bibnamefont{and}
\bibinfo{author}{\bibfnamefont{V.~V.}~\bibnamefont{Usov}}, 
\bibinfo{Title}{$\gamma$-Quanta capture by magnetic field and pair creation suppression in pulsars},
\bibinfo{journal}{Nature} \pmb{\bibinfo{volume}{295}},
\bibinfo{pages}{215} (\bibinfo{year}{1982}).

\bibitem{ShabadAstroSpaSci}
\bibinfo{author}{\bibfnamefont{A.~E.}~\bibnamefont{Shabad}} 
\bibnamefont{and}
\bibinfo{author}{\bibfnamefont{V.~V.}~\bibnamefont{Usov}}, 
\bibinfo{Title}{Propagation of $\gamma$-radiation in strong magnetic fields of pulsars},
\bibinfo{journal}{Astrophys. Space Sci.} \pmb{\bibinfo{volume}{102}},
\bibinfo{pages}{327} (\bibinfo{year}{1984}).

\bibitem{Herold}
\bibinfo{author}{\bibfnamefont{H.}~\bibnamefont{Herold}}, 
\bibinfo{author}{\bibfnamefont{H.}~\bibnamefont{Ruder}}, 
\bibnamefont{and}
\bibinfo{author}{\bibfnamefont{G.}~\bibnamefont{Wunner}}, 
\bibinfo{Title}{Can quanta really be captured by pulsar magnetic fields?},
\bibinfo{journal}{Phys. Rev. Lett.} \pmb{\bibinfo{volume}{54}},
\bibinfo{pages}{1452} (\bibinfo{year}{1985}).

\bibitem{Bathia}
\bibinfo{author}{\bibfnamefont{V.~B.}~\bibnamefont{Bhatia}},
\bibinfo{author}{\bibfnamefont{N.}~\bibnamefont{Chopra}}, 
\bibnamefont{and}
\bibinfo{author}{\bibfnamefont{N.}~\bibnamefont{Panchapakesan}}, 
\bibinfo{Title}{Photon capture in pulsar magnetic fields},
\bibinfo{journal}{Astrophys. Space Sci.} \pmb{\bibinfo{volume}{129}},
\bibinfo{pages}{271} (\bibinfo{year}{1987}).

\bibitem{Selym2}
\bibinfo{author}{\bibfnamefont{S.}~\bibnamefont{Villalba-Ch\'avez}}, \bibinfo{author}{\bibfnamefont{A.~E.}~\bibnamefont{Shabad}} \bibnamefont{and}
\bibinfo{author}{\bibfnamefont{C.}~\bibnamefont{M\"uller}}, 
\bibinfo{Title}{Magnetic dominance of axion electrodynamics: Photon capture effect and anisotropy of Coulomb potential},
\bibinfo{journal}{Eur. Phys. J. C} \pmb{\bibinfo{volume}{81}},
\bibinfo{pages}{331} (\bibinfo{year}{2021}).

\bibitem{Manchester} 
\bibinfo{author}{\bibfnamefont{R.}~\bibfnamefont{M.}~\bibnamefont{Manchester}},
\bibinfo{author}{\bibfnamefont{G.~B.}~\bibnamefont{Hobbs}}, \bibinfo{author}{\bibfnamefont{A.}~\bibnamefont{Teoh}}
and  \bibinfo{author}{\bibfnamefont{M.}~\bibnamefont{Hobbs}},  
\bibinfo{title}{The Australia Telescope National Facility Pulsar Catalogue},
\bibinfo{journal}{Astron. J.} \textbf{\bibinfo{volume}{129}}, 
\bibinfo{pages}{1993} (\bibinfo{year}{2005}). 

\bibitem{Kouveliotou}
\bibinfo{author}{\bibfnamefont{C.}~\bibnamefont{Kouveliotou}}  \bibnamefont{\emph{et al.}}, 
\bibinfo{Title}{An X-ray pulsar with a superstrong magnetic field in the soft gamma-ray repeater SGR 1806-20},
\bibinfo{journal}{Nature} \pmb{\bibinfo{volume}{393}},
\bibinfo{pages}{235} (\bibinfo{year}{1998}).

\bibitem{Alaa}
\bibinfo{author}{\bibfnamefont{A.~I.}~\bibnamefont{Ibrahim}}  \bibnamefont{\emph{et al.}},  
\bibinfo{tilte}{New evidence for proton cyclotron resonance in a magnetar strength field from SGR 1806-20}, 
\bibinfo{journal}{Astrophys. J. Lett.} \textbf{\bibinfo{volume}{584}},
\bibinfo{pages}{L17} (\bibinfo{year}{2003}).

\bibitem{Gnedin}
\bibinfo{author}{\bibfnamefont{Y.~N.}~\bibnamefont{Gnedin} \emph{et al.}},  
\bibinfo{tilte}{Radio emission of the magnetar SGR 1806-20: Evolution of the magnetic field in the region of the radio afterglow},
\bibinfo{journal}{Astron. Rep.} \textbf{\bibinfo{volume}{51}},
\bibinfo{pages}{863} (\bibinfo{year}{2007})

\bibitem{Ibrahim}
\bibinfo{author}{\bibfnamefont{A.~I.}~\bibnamefont{Ibrahim}}  \bibnamefont{\emph{et al.}}, 
\bibinfo{tilte}{Discovery of a Transient Magnetar: XTE J1810-197}, 
\bibinfo{journal}{Astrophys. J.} \textbf{\bibinfo{volume}{609}},
\bibinfo{pages}{L17} (\bibinfo{year}{2004}).

\bibitem{McGill}
\bibinfo{author}{\bibfnamefont{S.~A.}~\bibnamefont{Olausen}}   \bibnamefont{and} 
\bibinfo{author}{\bibfnamefont{V.~M.}~\bibnamefont{Kaspi}}, 
\bibinfo{tilte}{The McGill magnetars catalog}, 
\bibinfo{journal}{Astrophys. J. Supp.} \textbf{\bibinfo{volume}{212}},
\bibinfo{pages}{6} (\bibinfo{year}{2014}); www.physics.mcgill.ca/$\sim$pulsar/magnetar/main.html.

\bibitem{Kaspi}
\bibinfo{author}{\bibfnamefont{V.~M.}~\bibnamefont{Kaspi}}   \bibnamefont{and} 
\bibinfo{author}{\bibfnamefont{A.~M.}~\bibnamefont{Beloborodov}}, 
\bibinfo{tilte}{Magnetars}, 
\bibinfo{journal}{Annu. Rev. Astron. Astrophys.} \textbf{\bibinfo{volume}{55}},
\bibinfo{pages}{261} (\bibinfo{year}{2017}).

\bibitem{Kharzeev}
\bibinfo{author}{\bibfnamefont{D.~E.}~\bibnamefont{Kharzeev}}, 
\bibinfo{author}{\bibfnamefont{L.~D.}~\bibnamefont{McLerran}},  
 \bibnamefont{and} 
\bibinfo{author}{\bibfnamefont{H.~J.}~\bibnamefont{Warringa}}, 
\bibinfo{Title}{The effects of topological charge change in heavy ion collisions: Event by event P and CP violation},
\bibinfo{journal}{Nucl. Phys.  A} \pmb{\bibinfo{volume}{803}},
\bibinfo{pages}{227} (\bibinfo{year}{2008}).

\bibitem{Skokov}
\bibinfo{author}{\bibfnamefont{V.}~\bibnamefont{Skokov}}, 
\bibinfo{author}{\bibfnamefont{A.~Y.}~\bibnamefont{Illarionov}},  
 \bibnamefont{and} 
\bibinfo{author}{\bibfnamefont{V.}~\bibnamefont{Toneev}}, 
\bibinfo{Title}{Estimate of the magnetic field strength in heavy-ion collisions},
\bibinfo{journal}{Int. J. Mod. Phys. A} \pmb{\bibinfo{volume}{24}},
\bibinfo{pages}{5925} (\bibinfo{year}{2009}).

\bibitem{Zhong}
\bibinfo{author}{\bibfnamefont{Y.}~\bibnamefont{Zhong}}, 
\bibinfo{author}{\bibfnamefont{C.-B.}~\bibnamefont{Yang}},
\bibinfo{author}{\bibfnamefont{X.}~\bibnamefont{Cai}},  
 \bibnamefont{and} 
\bibinfo{author}{\bibfnamefont{S.-Q.}~\bibnamefont{Feng}}, 
\bibinfo{Title}{A systematic study of magnetic field in relativistic heavy-ion collisions in the RHIC and LHC energy regions},
\bibinfo{journal}{Adv. High Energy Phys.} \pmb{\bibinfo{volume}{2014}},
\bibinfo{pages}{193039} (\bibinfo{year}{2014}).

\bibitem{Brandenburg}
\bibinfo{author}{\bibfnamefont{J.~D.}~\bibnamefont{Brandenburg}}, 
\bibinfo{author}{\bibfnamefont{W.}~\bibnamefont{Zha}},  
 \bibnamefont{and} 
\bibinfo{author}{\bibfnamefont{Z.}~\bibnamefont{Xu}}, 
\bibinfo{Title}{Mapping the electromagnetic fields of heavy-ion collisions with Breit-Wheeler process},
\bibinfo{journal}{Eur. Phys. J.  A} \pmb{\bibinfo{volume}{57}},
\bibinfo{pages}{299} (\bibinfo{year}{2021}).

\bibitem{Vashaspati}
\bibinfo{author}{\bibfnamefont{T.}~\bibnamefont{Vashaspati}}, 
\bibinfo{Title}{Magnetic field from cosmological phase transitions},
\bibinfo{journal}{Phys. Lett. B} \pmb{\bibinfo{volume}{265}},
\bibinfo{pages}{258} (\bibinfo{year}{1991}).

\bibitem{Vachaspati:2020blt}
\bibinfo{author}{\bibfnamefont{T.}~\bibnamefont{Vashaspati}}, 
\bibinfo{Title}{Progress on cosmological magnetic fields},
\bibinfo{journal}{Rept. Prog. Phys.} \pmb{\bibinfo{volume}{84}},
\bibinfo{pages}{074901} (\bibinfo{year}{2021}).

\bibitem{Enqvist}
\bibinfo{author}{\bibfnamefont{K.}~\bibnamefont{Enqvist}}, 
\bibinfo{author}{\bibfnamefont{P.}~\bibnamefont{Olensen}},  \bibnamefont{and} 
\bibinfo{author}{\bibfnamefont{V.}~\bibnamefont{Semikoz}}, 
\bibinfo{Title}{Galactic dynamo and nucleosynthesis limit on the Dirac Neutrino Masses},
\bibinfo{journal}{Phys. Rev. Lett.} \pmb{\bibinfo{volume}{69}},
\bibinfo{pages}{2157} (\bibinfo{year}{1992}).

\bibitem{Baym}
\bibinfo{author}{\bibfnamefont{G.}~\bibnamefont{Baym}}, 
\bibinfo{author}{\bibfnamefont{D.}~\bibnamefont{B\"odeker}},  
 \bibnamefont{and} 
\bibinfo{author}{\bibfnamefont{L.}~\bibnamefont{McLerran}}, 
\bibinfo{Title}{Magnetic fields produced by phase transition bubbles in the electroweak phase transition},
\bibinfo{journal}{Phys. Rev. D} \pmb{\bibinfo{volume}{53}},
\bibinfo{pages}{662} (\bibinfo{year}{1996}).


\bibitem{Grasso:2000wj}
\bibinfo{author}{\bibfnamefont{D.}~\bibnamefont{Grasso}},   
 \bibnamefont{and} 
\bibinfo{author}{\bibfnamefont{H.~R.}~\bibnamefont{Rubinstein}}, 
\bibinfo{Title}{Magnetic fields in the early universe},
\bibinfo{journal}{Phys. Rept.} \pmb{\bibinfo{volume}{348}},
\bibinfo{pages}{163} (\bibinfo{year}{2001}).

\bibitem{matsubara}
\bibinfo{author}{\bibfnamefont{T.~Matsubara}},  
\bibinfo{Title}{A new approach to quantum-statistical mechanics},
\bibinfo{journal}{Prog. Theor. Phys.} \pmb{\bibinfo{volume}{14}},
\bibinfo{pages}{351} (\bibinfo{year}{1955}).

\bibitem{ESfradkin}
\bibinfo{author}{\bibfnamefont{E.~S.~Fradkin}},  
\bibinfo{Title}{The Green's function method in quantum statistics},
\bibinfo{journal}{Sov. Phys. JETP} \pmb{\bibinfo{volume}{9}},
\bibinfo{pages}{912} (\bibinfo{year}{1959});  [\bibinfo{journal}{Zh. \'Eksp. Teor. Fiz.} \pmb{\bibinfo{volume}{36}}, \bibinfo{pages}{1286} (\bibinfo{year}{1959})].

\bibitem{Fradkin}
\bibinfo{author}{\bibfnamefont{E.~S.}~\bibnamefont{Fradkin}},
\bibinfo{Title}{Quantum field theory and hydrodynamics},
\bibinfo{journal}{Proceeding (Trudy) of the P. N. Lebedev Phys. Inst.} \pmb{\bibinfo{volume}{29}},
\bibinfo{journal}{Consultants Bureau, New York},  (\bibinfo{year}{1967}).

\bibitem{Abrikosov}
\bibinfo{author}{\bibfnamefont{A.~A.~Abrikosov}},  \bibinfo{author}{\bibfnamefont{L.~P.~Gor'kov}},  \bibnamefont{and} 
\bibinfo{author}{\bibfnamefont{I.~E.}~\bibnamefont{Dzyaloshinskii}}, 
\bibinfo{Title}{On the application of quantum-field theory methods to problems of quantum statistics at finite temperatures},
\bibinfo{journal}{Sov. Phys. JETP} \pmb{\bibinfo{volume}{9}},
\bibinfo{pages}{636} (\bibinfo{year}{1959});  [\bibinfo{journal}{Zh. \'Eksp. Teor. Fiz.} \pmb{\bibinfo{volume}{36}}, \bibinfo{pages}{900} (\bibinfo{year}{1959})].

\bibitem{Martin}
\bibinfo{author}{\bibfnamefont{P.~C.~Martin}}  \bibnamefont{and} 
\bibinfo{author}{\bibfnamefont{J.}~\bibnamefont{Schwinger}}, 
\bibinfo{Title}{Theory of many-particle system. I},
\bibinfo{journal}{Phys. Rev.} \pmb{\bibinfo{volume}{115}},
\bibinfo{pages}{1342} (\bibinfo{year}{1959}).

\bibitem{Bernard}
\bibinfo{author}{\bibfnamefont{C.~W.~Bernard}}, 
\bibinfo{Title}{Feynman rules for gauge theories at finite temperature},
\bibinfo{journal}{Phys. Rev. D} \pmb{\bibinfo{volume}{9}},
\bibinfo{pages}{3312} (\bibinfo{year}{1974}).

\bibitem{Kislinger}
\bibinfo{author}{\bibfnamefont{M.~B.~Kislinger}} \bibnamefont{and} 
\bibinfo{author}{\bibfnamefont{P.~D.}~\bibnamefont{Morley}}, 
\bibinfo{Title}{Collective phenomena in gauge theories. II. Renormalization in finite-temperature field theory},
\bibinfo{journal}{Phys. Rev. D} \pmb{\bibinfo{volume}{13}},
\bibinfo{pages}{2771} (\bibinfo{year}{1976}).

\bibitem{HugoPT}
\bibinfo{author}{\bibfnamefont{H.~P\'erez}~\bibnamefont{Rojas}}, 
\bibinfo{Title}{Polarization operator of electron-positron gas in a constant external magnetic field},
\bibinfo{journal}{Sov. Phys. JETP}  \pmb{\bibinfo{volume}{49}}, 
\bibinfo{pages}{1} (\bibinfo{year}{1979});  [\bibinfo{journal}{Zh. \'Eksp. Teor. Fiz.} \pmb{\bibinfo{volume}{76}}, \bibinfo{pages}{3} (\bibinfo{year}{1979})].

\bibitem{Hugo}
\bibinfo{author}{\bibfnamefont{H.~P\'erez}~\bibnamefont{Rojas}}  \bibnamefont{and}  
\bibinfo{author}{\bibfnamefont{A.~E.}~\bibnamefont{Shabad}}, 
\bibinfo{Title}{Polarization of relativistic electron and positron gas in a strong magnetic field. Propagation of electromagnetic waves},
\bibinfo{journal}{Ann. Phys.}  \pmb{\bibinfo{volume}{121}}, 
\bibinfo{pages}{432} (\bibinfo{year}{1979}).

\bibitem{Hugo1} 
\bibinfo{author}{\bibfnamefont{H.~P\'erez}~\bibnamefont{Rojas}}  \bibnamefont{and}
\bibinfo{author}{\bibfnamefont{A.~E.}~\bibnamefont{Shabad}},  
\bibinfo{Title}{Absorption and dispersion of electromagnetic eigenwaves of electron-positron plasma in a strong magnetic field}, 
\bibinfo{journal}{Ann. Phys.} \pmb{\bibinfo{volume}{138}}, 
\bibinfo{pages}{1} (\bibinfo{year}{1982}).

\bibitem{Hattori11}
\bibinfo{author}{\bibfnamefont{K.}~\bibnamefont{Hattori}} ~\bibnamefont{and}~\bibinfo{author}{\bibfnamefont{K.~}\bibnamefont{Itakura}}, 
\bibinfo{Title}{In-medium polarization tensor in strong magnetic fields (I): Magneto-birefringence at finite temperature and density},
\bibinfo{journal}{Ann. Phys. (Amsterdam)} \pmb{\bibinfo{volume}{446}},
\bibinfo{pages}{169114} (\bibinfo{year}{2022}).

\bibitem{ShabadLangrangian} 
\bibinfo{author}{\bibfnamefont{A.~E.~}\bibnamefont{Shabad}}~\bibnamefont{and}~\bibinfo{author}{\bibfnamefont{V.~V.~}\bibnamefont{Usov}}, 
\bibinfo{title}{Effective Lagrangian in nonlinear electrodynamics and its properties of causality and unitarity},
\bibinfo{journal}{Phys. Rev. D}  \pmb{\bibinfo{volume}{83}}, 
\bibinfo{pages}{105006}  (\bibinfo{year}{2011}).


{\bibitem{Faddeev:1967fc}
\bibinfo{author}{\bibfnamefont{L.~D.~}\bibnamefont{Faddeev}}~\bibnamefont{and}~\bibinfo{author}{\bibfnamefont{V.~N.~}\bibnamefont{Popov}}, 
\bibinfo{title}{Feynman Diagrams for the Yang-Mills Field},
\bibinfo{journal}{Phys. Lett. B}  \pmb{\bibinfo{volume}{25}}, 
\bibinfo{pages}{29}  (\bibinfo{year}{1967}).}


\bibitem{Weinberg}
\bibinfo{author}{\bibfnamefont{S.}~\bibnamefont{Weinberg}}, 
\bibinfo{Title}{The quantum theory of the field, Vol I},
\bibinfo{journal}{Cambridge Uni. Press}, (\bibinfo{year}{1995}).

\bibitem{Holger}
\bibinfo{author}{\bibfnamefont{W.}~\bibnamefont{Dittrich}} \bibnamefont{and} 
\bibinfo{author}{\bibfnamefont{H.}~\bibnamefont{Gies}}, 
\bibinfo{Title}{Probing the quantum vacuum: Perturbative effective action approach in quantum electrodynamics and its application},
\bibinfo{journal}{Springer Heidelberg, Band 166}, (\bibinfo{year}{2000}).

\bibitem{Landau}
\bibinfo{author}{\bibfnamefont{L.~D.}~\bibnamefont{Landau}} \bibnamefont{and}
\bibinfo{author}{\bibfnamefont{E.~M.}~\bibnamefont{Lifshitz}}, 
\bibinfo{Title}{Electrodynamics of continuous media},
\bibinfo{Title}{Course of theoretical physics; Vol. 8},
\bibinfo{journal}{Pergamon Press, Oxford},
\bibinfo{pages}{Chap. 9} (\bibinfo{year}{1984}).

\bibitem{Villalba-Chavez:2008skv}
\bibinfo{author}{\bibfnamefont{S.}~\bibnamefont{Villalba-Ch\'avez}}, \bibinfo{author}{\bibfnamefont{R.}~\bibnamefont{Alkofer}},  \bibnamefont{and}
\bibinfo{author}{\bibfnamefont{K.}~\bibnamefont{Schwenzer}}, 
\bibinfo{Title}{On the connection between Hamilton and Lagrange formalism in Quantum Field Theory},
\bibinfo{journal}{J. Phys. G} \pmb{\bibinfo{volume}{37}},
\bibinfo{pages}{085003} (\bibinfo{year}{2010}).

\bibitem{Villalba-Chavez:2012pmx}
\bibinfo{author}{\bibfnamefont{S.~}\bibnamefont{Villalba-Ch\'avez}} ~\bibnamefont{and}~ 
\bibinfo{author}{\bibfnamefont{A.~E.~}\bibnamefont{Shabad}},
 \bibinfo{title}{QED with external field: Hamiltonian treatment for anisotropic medium formed by the Lorentz-non-invariant vacuum},  \bibinfo{journal}{Phys. Rev. D}  \pmb{\bibinfo{volume}{86}}, 
\bibinfo{pages}{105040}  (\bibinfo{year}{2012}).


\bibitem{Bordag}
\bibinfo{author}{\bibfnamefont{M.}~\bibnamefont{Bordag}}, \bibinfo{author}{\bibfnamefont{K.}~\bibnamefont{Kirsten}} \bibnamefont{and}
\bibinfo{author}{\bibfnamefont{D.~V.}~\bibnamefont{Vassilevich}}, 
\bibinfo{Title}{Path-integral quantization of electrodynamics in dielectric media},
\bibinfo{journal}{J. Phys. A} \pmb{\bibinfo{volume}{31}},
\bibinfo{pages}{2381} (\bibinfo{year}{1998}).

\bibitem{LeBellac}
\bibinfo{author}{\bibfnamefont{M.}~\bibnamefont{Le~Bellac}}, 
\bibinfo{Title}{Thermal field theory},
\bibinfo{journal}{Cambridge Uni. Press},  (\bibinfo{year}{1996}).

\bibitem{Rivers}
\bibinfo{author}{\bibfnamefont{E.}~\bibnamefont{Fradkin}}, 
\bibinfo{Title}{Quantum field theory: an integrated approach},
\bibinfo{journal}{Princeton Uni. Press},  (\bibinfo{year}{2021}).

\bibitem{zwanziger}
\bibinfo{author}{\bibfnamefont{D.}~\bibnamefont{Zwanziger}}, 
\bibinfo{Title}{Renormalization in the Coulomb gauge and order parameter for confinement in QCD},
\bibinfo{journal}{Nucl. Phys. B} \pmb{\bibinfo{volume}{518}}, 237 (\bibinfo{year}{1998}).

\bibitem{Cucchieri}
\bibinfo{author}{\bibfnamefont{A.}~\bibnamefont{Cucchieri}} and \bibinfo{author}{\bibfnamefont{D.}~\bibnamefont{Zwanziger}}, 
\bibinfo{Title}{Renormalization-group calculation of color-Coulomb potential},
\bibinfo{journal}{Phys. Rev. D} \pmb{\bibinfo{volume}{65}}, 014002 (\bibinfo{year}{2001}).

\bibitem{mmph}
\bibinfo{author}{\bibfnamefont{H.~P\'erez}~\bibnamefont{Rojas}}  \bibnamefont{and}
\bibinfo{author}{\bibfnamefont{E.~Rodriguez}~\bibnamefont{Querts}}, 
\bibinfo{Title}{Is the photon paramagnetic?},
\bibinfo{journal}{Phys. Rev. D} \pmb{\bibinfo{volume}{79}},
\bibinfo{pages}{093002} (\bibinfo{year}{2009}).

\bibitem{mmps}
\bibinfo{author}{\bibfnamefont{S.~}~\bibnamefont{Villalba-Ch\'avez}},  
\bibinfo{title}{Photon magnetic moment and vacuum magnetization in an asymptotically large magnetic field}, 
\bibinfo{journal}{Phys. Rev. D} \textbf{\bibinfo{volume}{81}}, \bibinfo{pages}{105019}  (\bibinfo{year}{2010}).

\bibitem{Abbassi:2026ckm} 
\bibinfo{author}{\bibfnamefont{S.~Abbassi}}, \bibinfo{author}{\bibfnamefont{F.~A.~Chishtie}},  \bibnamefont{and}
\bibinfo{author}{\bibfnamefont{S.~R}~\bibnamefont{Valluri}}, 
\bibinfo{Title}{Finite-field QED corrections to vacuum birefringence and magnetar polarization transport},
\bibinfo{journal}{Eur. Phys. J. C} \pmb{\bibinfo{volume}{86}},
\bibinfo{pages}{998} (\bibinfo{year}{2026}).


\bibitem{Mercier}
\bibinfo{author}{\bibfnamefont{R.~P.}~\bibnamefont{Mercier}},  
\bibinfo{title}{Thermal radiation in anisotropic media}, 
\bibinfo{journal}{Proc. Phys. Soc.} \textbf{\bibinfo{volume}{83}}, \bibinfo{pages}{811}  (\bibinfo{year}{1963}).

\bibitem{Cole}
\bibinfo{author}{\bibfnamefont{K.~D.}~\bibnamefont{Cole}},  
\bibinfo{title}{Generalization of Plank's law of radiation to  anisotropic  dispersive media}, 
\bibinfo{journal}{Aust. J. Phys.} \textbf{\bibinfo{volume}{30}}, \bibinfo{pages}{671}  (\bibinfo{year}{1977}).

\bibitem{Eric}
\bibinfo{author}{\bibfnamefont{E.}~\bibnamefont{Kochems}},  
\bibinfo{author}{\bibfnamefont{G.}~\bibnamefont{Quintero} \bibnamefont{Angulo}},  
\bibinfo{author}{\bibfnamefont{R.}~\bibnamefont{Egger}}, 
\bibinfo{author}{\bibfnamefont{C.}~\bibnamefont{M\"uller}},~\bibnamefont{and}~\bibinfo{author}{\bibfnamefont{S.}~\bibnamefont{Villalba-Ch\'avez}},  
\bibinfo{title}{Magnetic-field-tunable anisotropic blackbody radiation and condensation of slow thermal light in dynamical axion insulators}, 
\bibinfo{journal}{Phys. Rev. Res.}  \textbf{\bibinfo{volume}{7}}, \bibinfo{pages}{033297}  (\bibinfo{year}{2025}).

{\bibitem{Dubovsky}
\bibinfo{author}{\bibfnamefont{S.}~\bibnamefont{Dubovsky}},  
\bibinfo{author}{\bibfnamefont{A.}~\bibnamefont{Nicolis}},  
\bibinfo{author}{\bibfnamefont{E.}~\bibnamefont{Trincherini}},~\bibnamefont{and}~\bibinfo{author}{\bibfnamefont{G.}~\bibnamefont{Villadoro}},  
\bibinfo{title}{Microcausality in curved space-time}, 
\bibinfo{journal}{Phys. Rev. D}  \textbf{\bibinfo{volume}{77}}, \bibinfo{pages}{084016}  (\bibinfo{year}{2008}).}

{\bibitem{Hartman}
\bibinfo{author}{\bibfnamefont{T.}~\bibnamefont{Hartman}},  
\bibinfo{author}{\bibfnamefont{S.}~\bibnamefont{Jain}},~\bibnamefont{and}~\bibinfo{author}{\bibfnamefont{S.}~\bibnamefont{Kundu}},  
\bibinfo{title}{Causality constraints in conformal field theory}, 
\bibinfo{journal}{JHEP}  \textbf{\bibinfo{volume}{05}}, \bibinfo{pages}{099}  (\bibinfo{year}{2016}).}

{\bibitem{Paolo1}
\bibinfo{author}{\bibfnamefont{P.}~\bibnamefont{ Creminelli}},  
\bibinfo{author}{\bibfnamefont{O.}~\bibnamefont{Janssen}},  
\bibinfo{author}{\bibfnamefont{B.}~\bibnamefont{Salehian}},~\bibnamefont{and}~\bibinfo{author}{\bibfnamefont{L.}~\bibnamefont{Senatore}},  
\bibinfo{title}{Positivity bounds on electromagnetic properties of media}, 
\bibinfo{journal}{JHEP}  \textbf{\bibinfo{volume}{08}}, \bibinfo{pages}{066}  (\bibinfo{year}{2024}).}

{\bibitem{Paolo2}
\bibinfo{author}{\bibfnamefont{P.}~\bibnamefont{ Creminelli}},  
\bibinfo{author}{\bibfnamefont{A.}~\bibnamefont{Longo}},  
\bibinfo{author}{\bibfnamefont{B.}~\bibnamefont{Salehian}},~\bibnamefont{and}~\bibinfo{author}{\bibfnamefont{A.}~\bibnamefont{Zahed}},  
\bibinfo{title}{Analyticity and positivity of Green{\textquoteright}s functions without Lorentz}, 
\bibinfo{journal}{JHEP}  \textbf{\bibinfo{volume}{06}}, \bibinfo{pages}{135}  (\bibinfo{year}{2026}).}

\bibitem{Gradshteyn}
\bibinfo{author}{\bibfnamefont{I.~S.}~\bibnamefont{Gradshteyn}},  ~\bibnamefont{and}~\bibinfo{author}{\bibfnamefont{I.~M.}~\bibnamefont{Ryzhik}},  
\bibinfo{title}{Table of integrals, series, and products}, 
\bibinfo{journal}{Elsevier Academic Press London}, (\bibinfo{year}{2007}).

\bibitem{NIST}
\bibinfo{author}{\bibfnamefont{F.~W.~J.}~\bibnamefont{Olver}},  \bibinfo{author}{\bibfnamefont{D.~W.}~\bibnamefont{Lozier}},  \bibinfo{author}{\bibfnamefont{R.~F.}~\bibnamefont{Boistvert}}, and  \bibinfo{author}{\bibfnamefont{C.~W.}~\bibnamefont{Clark}}, 
\bibinfo{Title}{NIST Handbook of Mathematical Functions},
\bibinfo{journal}{Cambridge Uni. Press},  (\bibinfo{year}{2010}).


{\bibitem{Landau9}
\bibinfo{author}{\bibfnamefont{L.~D.}~\bibnamefont{Landau}} \bibnamefont{and}
\bibinfo{author}{\bibfnamefont{E.~M.}~\bibnamefont{Lifshitz}}, 
\bibinfo{Title}{Statistical physics part 2: Theory of the condensed state},
\bibinfo{Title}{Course of theoretical physics; Vol. 9},
\bibinfo{journal}{Pergamon Press, Oxford},
\bibinfo{pages}{§22} (\bibinfo{year}{1980}).}

{\bibitem{leggett}
\bibinfo{author}{\bibfnamefont{A.~J.}~\bibnamefont{Leggett}}, 
\bibinfo{Title}{Quantum liquids}, 
\bibinfo{journal}{Oxford Uni. Press},  \bibinfo{pages}{Sec.~3.6} (\bibinfo{year}{2006}).}

{\bibitem{Glyde}
\bibinfo{author}{\bibfnamefont{H.~R.}~\bibnamefont{Glyde}}, 
\bibinfo{Title}{Excitations in the quantum liquid $^4\mathrm{He}$: A review}, 
\bibinfo{journal}{Rep. Prog. Phys.}  \pmb{\bibinfo{volume}{81}}, \bibinfo{pages}{014501} (\bibinfo{year}{2017}).}

\bibitem{vanHove} 
\bibinfo{author}{\bibfnamefont{L.~}\bibnamefont{van Hove}}, 
\bibinfo{title}{The occurrence of singularities in the elastic frequency distribution of a crystal},
\bibinfo{journal}{Phys. Rev.}  \pmb{\bibinfo{volume}{89}}, 
\bibinfo{pages}{1189}  (\bibinfo{year}{1953}).

\bibitem{Ferrer} 
\bibinfo{author}{\bibfnamefont{E.~J.~}\bibnamefont{Ferrer}}~\bibnamefont{and}~\bibinfo{author}{\bibfnamefont{A.~}\bibnamefont{Sanchez}},  
\bibinfo{title}{Magnetic field effect in the fine-structure constant and electron dynamical mass}, 
\bibinfo{journal}{Phys. Rev. D}  \pmb{\bibinfo{volume}{100}},  
\bibinfo{pages}{096006}  (\bibinfo{year}{2019}).

\bibitem{Chaichian:1999gd} 
\bibinfo{author}{\bibfnamefont{M.}~\bibnamefont{Chaichian}}, \bibinfo{author}{\bibfnamefont{S.~S.~}\bibnamefont{Masood}},   \bibinfo{author}{\bibfnamefont{C.~}\bibnamefont{Montonen}}, \bibinfo{author}{\bibfnamefont{A.~}\bibnamefont{Perez Martinez}}, and  \bibinfo{author}{\bibfnamefont{H.}~\bibnamefont{Perez Rojas}}, 
\bibinfo{Title}{Quantum magnetic and gravitational collapse}, 
\bibinfo{journal}{Phys. Rev. Lett.} \pmb{\bibinfo{volume}{84}}, 5261  (\bibinfo{year}{2000}).

\bibitem{Ferrer:2010}
\bibinfo{author}{\bibfnamefont{E.~J.~}\bibnamefont{Ferrer}}, \bibinfo{author}{\bibfnamefont{V.~de~la}\bibnamefont{Incera}}, \bibinfo{author}{\bibfnamefont{J.~P.}\bibnamefont{Keith}}, \bibinfo{author}{\bibfnamefont{I.}\bibnamefont{Portillo}}, and  \bibinfo{author}{\bibfnamefont{P.~L.}~\bibnamefont{Springsteen}},
\bibinfo{Title}{Equation of state of a dense and magnetized fermion system},
\bibinfo{journal}{Phys. Rev. D} \pmb{\bibinfo{volume}{82}},  065802  (\bibinfo{year}{2010}).

\bibitem{turola}
\bibinfo{author}{\bibfnamefont{R.}~\bibnamefont{Turola}}, \bibinfo{author}{\bibfnamefont{S.}~\bibnamefont{Zane}},~\bibnamefont{and}~
\bibinfo{author}{\bibfnamefont{A.~L.}~\bibnamefont{Watts}}, 
\bibinfo{Title}{Magnetars: the physics behind observations. A review}, 
\bibinfo{journal}{Rep. Prog. Phys.}  \pmb{\bibinfo{volume}{78}}, 
\bibinfo{pages}{116901} (\bibinfo{year}{2015}).

{\bibitem{Wada}
\bibinfo{author}{\bibfnamefont{T.}~\bibnamefont{Wada}}~\bibnamefont{and}~
\bibinfo{author}{\bibfnamefont{K.}~\bibnamefont{Asano}}, 
\bibinfo{Title}{Radiative acceleration and x-ray spectrum of outflowing pure electron-positron pair fireball in magnetar bursts}, \bibinfo{journal}{Prog. Theor.  Exp.  Phys.}  \pmb{\bibinfo{volume}{2025}}, 
\bibinfo{pages}{033E01} (\bibinfo{year}{2025}).}

\bibitem{Duncan}
\bibinfo{author}{\bibfnamefont{C.}~\bibnamefont{Thompson}}~\bibnamefont{and}~
\bibinfo{author}{\bibfnamefont{R.~B.}~\bibnamefont{Duncan}}, 
\bibinfo{Title}{The soft gamma repeaters as very strongly magnetized neutron stars -I.  Radiative mechanism for outbursts}, \bibinfo{journal}{Mon. Not. R. Astron. Soc.}  \pmb{\bibinfo{volume}{275}}, 
\bibinfo{pages}{255} (\bibinfo{year}{1995}).

\bibitem{Ioka}
\bibinfo{author}{\bibfnamefont{T.}~\bibnamefont{Wada}}~\bibnamefont{and}~
\bibinfo{author}{\bibfnamefont{K.}~\bibnamefont{Ioka}}, 
\bibinfo{Title}{Expanding fireball in magnetars bursts and fast radio bursts}, \bibinfo{journal}{Mon. Not. R. Astron. Soc.}  \pmb{\bibinfo{volume}{519}}, 
\bibinfo{pages}{4094} (\bibinfo{year}{2023}).

{\bibitem{Schwinger}
\bibinfo{author}{\bibfnamefont{J.}~\bibnamefont{Schwinger}},
\bibinfo{Title}{On gauge invariance and vacuum polarization}, 
\bibinfo{journal}{Phys. Rev.}  \pmb{\bibinfo{volume}{82}}, 
\bibinfo{pages}{664} (\bibinfo{year}{1951}).}

\bibitem{EJFerrer}
\bibinfo{author}{\bibfnamefont{E.~J.}~\bibnamefont{Ferrer}}, \bibinfo{author}{\bibfnamefont{V.~de~la}~\bibnamefont{Incera}}, \bibinfo{author}{\bibfnamefont{D.}~\bibnamefont{Mareza~Paret}}, \bibinfo{author}{\bibfnamefont{A.}~\bibnamefont{P\'erez~Mart\'inez}},  \bibnamefont{and}  
\bibinfo{author}{\bibfnamefont{A.}~\bibnamefont{Sanchez}},  
\bibinfo{Title}{Insignificance of the anomalous magnetic moment of charged fermions for the equation of state of a magnetized and dense medium}, 
\bibinfo{journal}{Phys. Rev. D}  \pmb{\bibinfo{volume}{91}},  
\bibinfo{pages}{085041} (\bibinfo{year}{2015}).



 
 













\bibitem{KlaersNatPhys} 
\bibinfo{author}{\bibfnamefont{J.~}\bibnamefont{Klaers}}, \bibinfo{author}{\bibfnamefont{F.~}\bibnamefont{Vewinger}}, and \bibinfo{author}{\bibfnamefont{M.~}\bibnamefont{Weitz}}, 
\bibinfo{title}{Thermalization of a two-dimensional photonic gas in a 'white wall' photon box},
\bibinfo{journal}{Nat. Phys.} \pmb{\bibinfo{volume}{6}}, 
\bibinfo{pages}{512}  (\bibinfo{year}{2010}).

\bibitem{Klaers} 
\bibinfo{author}{\bibfnamefont{J.~}\bibnamefont{Klaers}}, \bibinfo{author}{\bibfnamefont{J.~}\bibnamefont{Schmitt}}, \bibinfo{author}{\bibfnamefont{F.~}\bibnamefont{Vewinger}}, and \bibinfo{author}{\bibfnamefont{M.~}\bibnamefont{Weitz}}, 
\bibinfo{title}{Bose-Einstein condensation of photons in an optical microcavity},
\bibinfo{journal}{Nature (London)} \pmb{\bibinfo{volume}{468}}, 
\bibinfo{pages}{545}  (\bibinfo{year}{2010}).

\bibitem{KlaersNatComm} 
\bibinfo{author}{\bibfnamefont{T.~}\bibnamefont{Damm}}, \bibinfo{author}{\bibfnamefont{J.~}\bibnamefont{Schmitt}},  \bibinfo{author}{\bibfnamefont{Q.~}\bibnamefont{Liang}},   \bibnamefont{\emph{et al.}}, 
\bibinfo{title}{Calorimetry of a Bose-Einstein-condensed photon gas},
\bibinfo{journal}{Nat. Commun.} \pmb{\bibinfo{volume}{7}}, 
\bibinfo{pages}{11340}  (\bibinfo{year}{2016}).

\bibitem{Weill1} 
\bibinfo{author}{\bibfnamefont{R.~}\bibnamefont{Weill}}, \bibinfo{author}{\bibfnamefont{A.~}\bibnamefont{Bekker}},  \bibinfo{author}{\bibfnamefont{B.~}\bibnamefont{Levit}},  \bibnamefont{and}
\bibinfo{author}{\bibfnamefont{B.}~\bibnamefont{Fischer}}, 
\bibinfo{title}{Bose-Einstein condensation of photons in an erbium-ytterbium co-doped fiber cavity},
\bibinfo{journal}{Nat. Commun.} \pmb{\bibinfo{volume}{10}}, 
\bibinfo{pages}{747}  (\bibinfo{year}{2019}).

\bibitem{Weill2} 
\bibinfo{author}{\bibfnamefont{R.~}\bibnamefont{Weill}}, \bibinfo{author}{\bibfnamefont{A.~}\bibnamefont{Bekker}},  \bibinfo{author}{\bibfnamefont{B.~}\bibnamefont{Levit}},  \bibnamefont{and}
\bibinfo{author}{\bibfnamefont{B.}~\bibnamefont{Fischer}}, 
\bibinfo{title}{Bose-Einstein condensation of photons in a long fiber cavity},
\bibinfo{journal}{Opt. Express} \pmb{\bibinfo{volume}{29}}, 
\bibinfo{pages}{27807}  (\bibinfo{year}{2021}).

\bibitem{Barland} 
\bibinfo{author}{\bibfnamefont{S.~}\bibnamefont{Barland}}, \bibinfo{author}{\bibfnamefont{P.~}\bibnamefont{Azam}}, \bibinfo{author}{\bibfnamefont{G.~L.~}\bibnamefont{Lippi}},  \bibnamefont{\emph{et al.}}, 
\bibinfo{title}{Photon thermalization and a condensation phase transition in an electrically pumped semiconductor microresonator}, \bibinfo{journal}{Opt. Express} \pmb{\bibinfo{volume}{29}}, 
\bibinfo{pages}{8368}  (\bibinfo{year}{2021}).

\bibitem{Schofield} 
\bibinfo{author}{\bibfnamefont{R.~C.~}\bibnamefont{Schofield}}, \bibinfo{author}{\bibfnamefont{M.~}\bibnamefont{Fu}}, \bibinfo{author}{\bibfnamefont{E.~}\bibnamefont{Clarke}},  \bibnamefont{\emph{et al.}}, 
\bibinfo{title}{Bose-Einstein condensation of light in a semiconductor quantum well microcavity}, 
\bibinfo{journal}{Nat. Photon.} \pmb{\bibinfo{volume}{18}}, 
\bibinfo{pages}{1083}  (\bibinfo{year}{2024}).

\bibitem{Terca1} 
\bibinfo{author}{\bibfnamefont{J.~T.~}\bibnamefont{Mendon\c{c}a}}~\bibnamefont{and}~\bibinfo{author}{\bibfnamefont{H.~}\bibnamefont{Ter\c{c}a}}, 
\bibinfo{title}{Bose-Einstein condensation of photons in a plasma},
\bibinfo{journal}{Phys. Rev.  A} \pmb{\bibinfo{volume}{95}},  
\bibinfo{pages}{063611}  (\bibinfo{year}{2017}).

\bibitem{Terca2} 
\bibinfo{author}{\bibfnamefont{J.~L.~}\bibnamefont{Figueiredo}},  \bibinfo{author}{\bibfnamefont{J.~T.~}\bibnamefont{Mendon\c{c}a}},~\bibnamefont{and}~\bibinfo{author}{\bibfnamefont{H.~}\bibnamefont{Ter\c{c}a}}, 
\bibinfo{title}{Bose-Einstein condensation of photons in microcavity plasmas},
\bibinfo{journal}{Phys. Rev.  E} \pmb{\bibinfo{volume}{108}}, 
\bibinfo{pages}{L013201}  (\bibinfo{year}{2023}).



 
  










\end{thebibliography}
\end{document}